\documentclass{article}

\usepackage{arxiv_iclr_style,times}
\usepackage[utf8]{inputenc}
\usepackage{multirow}
\usepackage{booktabs}
\usepackage{array}

\usepackage{algorithm}
\usepackage{algorithmic}

\usepackage{mathtools}
\usepackage{enumitem}
\usepackage{tikz}
\usetikzlibrary{arrows.meta,positioning,fit,calc}
\usepackage{graphicx}
\usepackage{colortbl}
\usepackage{hyperref}
\usepackage{fontawesome5}
\usepackage{url}
\hypersetup{colorlinks=true,citecolor=magenta,filecolor=blue,linkcolor=blue,urlcolor=blue}

\usepackage{comment}
\usepackage{amsmath,amsfonts,bm,amsthm}
\usepackage{amssymb}
\usepackage{xcolor}
\usepackage{macros}

\let\hat\widehat

\DeclareMathOperator*{\essinf}{ess\,inf}
\DeclareMathOperator*{\esssup}{ess\,sup}
\newcommand{\ad}{\mathrm{ad}}
\newcommand{\Cad}{\cC^{\ad}}

\newcommand{\pftitle}[1]{{\normalfont\bfseries\color{black}#1}}

\makeatletter
\newcommand{\nomarkthanks}[1]{\protected@xdef\@thanks{\@thanks\protect\footnotetext[0]{#1}}}
\makeatother
\title{Pareto Frontier of LLM Test-Time Compute: \\ Adaptive Rollouts and Voting Under Token Budgets\nomarkthanks{Code: \faGithub~\href{https://github.com/zywang0701/PRICE}{github.com/zywang0701/PRICE}. Data: \raisebox{-0.2ex}{\includegraphics[height=1.1em]{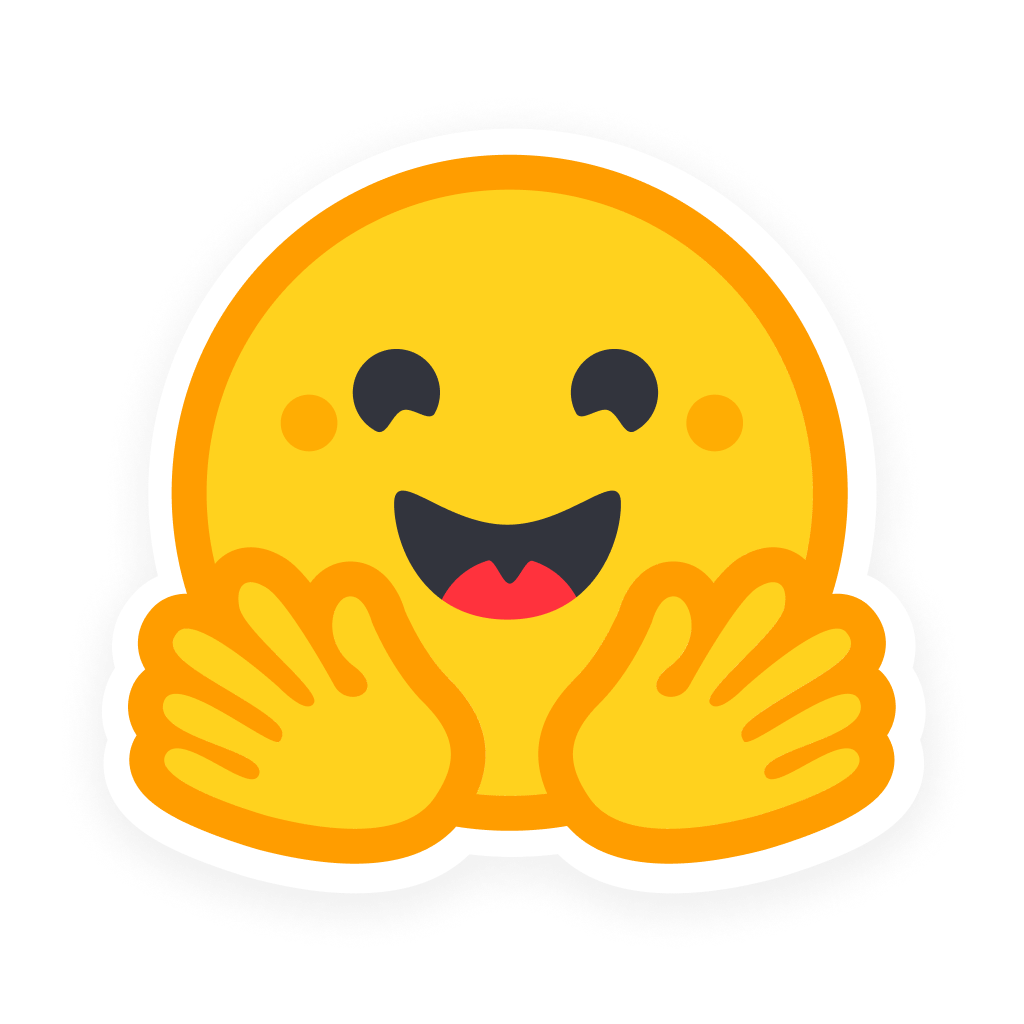}}~\href{https://huggingface.co/datasets/zach-wang/PRICE-rollouts}{huggingface.co/datasets/zach-wang/PRICE-rollouts}.}}

\author{Zhenyu Wang\\Rutgers University\\\texttt{zw425@stat.rutgers.edu} \And Xiaozhi Zhu\\Meta\\\texttt{alanzhu@meta.com} \And Yifan Hu\thanks{Corresponding author.}\\Rutgers University\\\texttt{yifan.hu@rutgers.edu}}
\date{}

\definecolor{ourshl}{RGB}{239,234,248}
\definecolor{deltagood}{RGB}{27,111,101}
\definecolor{deltabad}{RGB}{192,57,43}
\definecolor{deltaprice}{RGB}{192,57,43}

\usepackage[most]{tcolorbox}
\definecolor{takeawayframe}{RGB}{91,63,168}
\definecolor{algcmt}{RGB}{91,63,168}
\newcommand{\algcomment}[1]{{\color{algcmt}$\triangleright$ \textit{#1}}}
\definecolor{adcolor}{RGB}{91,63,168}
\definecolor{fixcolor}{RGB}{192,57,43}

\newtcolorbox{takeaway}{
  colback=ourshl, colframe=takeawayframe,
  boxrule=0.5pt, arc=1.5mm,
  left=6pt, right=6pt, top=4pt, bottom=4pt,
  before skip=8pt, after skip=8pt,
  breakable, enhanced,
  before upper={\textbf{Takeaway.}\ }
}
\newtcolorbox{problembox}{
  colback=ourshl, colframe=takeawayframe,
  boxrule=0.5pt, arc=1.5mm,
  left=8pt, right=8pt, top=5pt, bottom=5pt,
  before skip=6pt, after skip=6pt,
  enhanced
}
\newcommand{\up}[1]{${}_{\textcolor{deltagood}{+#1}}$}
\newcommand{\dn}[1]{${}_{\textcolor{deltabad}{-#1}}$}

\newtheorem*{thmrestate}{Theorem~\ref{thm:consistency} (restated)}
\begin{document}
\maketitle

\begin{abstract}
Large language models improve test-time accuracy by generating multiple rollouts and aggregating these answers. As generating additional rollouts consumes more tokens, test-time compute faces a fundamental cost accuracy trade-off, naturally raising the question: given a fixed token budget, how to allocate the budget to maximize accuracy? Existing approaches typically adapt the number of rollouts for each query while keeping the voting rule fixed, i.e., the rule used to aggregate the generated rollouts into a final answer. As different voting rules can favor different queries and induce different accuracy ceilings, we show that the voting rule itself should also adapt across queries. In particular, commonly used fixed voting rules such as self-consistency and best-of-$n$ are special cases of a unified Boltzmann-weighted vote family, parameterized by a scalar $\tau\geq0$. We therefore formulate an adaptive query dependent choice of jointly the number of rollouts and the voting rule under a token-budget constraint. We show that no fixed voting rule is uniformly optimal across budgets, whereas adaptive rollout and voting yields a cost–accuracy Pareto frontier that dominates every fixed voting rule's frontier. We further characterize the large-budget asymptotics of this Pareto frontier, identifying both its attainable accuracy ceiling with an unlimited budget, and the convergence rate to the ceiling as the token budget grows. Building on these structural results, we propose \textbf{PRICE} (\textbf{P}riced \textbf{R}ollouts and \textbf{I}nference-time voting-rule \textbf{C}hoice under a token budg\textbf{E}t), a practical algorithm that implements the adaptive, query-level joint decisions under a token budget. On MATH-500, PRICE consistently outperforms six test-time compute baselines across all evaluated budgets and achieves comparable accuracy using $2.8$--$3.5\times$ fewer tokens.

\end{abstract}

\section{Introduction}
\label{sec:intro}

Large language models improve their accuracy at test time when a deployer draws more rollouts and aggregates them with a pre-specified voting rule. Specifically, \citet{wang2023selfconsistency} introduced
\emph{self-consistency} (SC), which commits the modal answer across rollouts.
Later work considers a per-rollout score, such as a process-reward-model
output~\citep{lightman2024verify,wang2024mathshepherd} or the model's
self-assessed score~\citep{kadavath2022language,fu2025deepconf, kang2025selfcertainty}, and uses it to return the top-scored rollout (\emph{best-of-$n$}, BoN) \citep{cobbe2021gsm8k} or to weight the vote (\emph{score-weighted voting}) \citep{taubenfeld2025cisc}. All these methods empirically achieve substantial accuracy gains over a single rollout~\citep{snell2024scaling,brown2024monkeys}.

These improvements come at a cost. As more rollouts consume more tokens, a deployer must balance inference accuracy against token usage. In practice, token usage is often constrained by a fixed budget, such as a subscription limit or a company wide token allotment. This budget should cover a stream of queries over a given period. The key question is therefore not simply whether more compute improves accuracy but how to allocate a limited token budget across queries to maximize inference accuracy.

\noindent\textbf{Prior work adapting rollout allocation.}
To save tokens, recent methods adapt the number of rollouts across queries, based on the intuition that easier queries often require fewer rollouts. For example, they stop generating rollouts once the vote stabilizes \citep{aggarwal2023adaptive,li2024escape} or when the model becomes sufficiently confident \citep{fu2025deepconf}. Other methods allocate rollouts based on predicted query difficulty \citep{damani2025think}. 
However, these methods only adaptively decide how many rollouts each query receives, while fixing the voting rule used to aggregate them. 

\noindent\textbf{Adaptive voting rule.}
As the same set of rollouts can produce different answers under different voting rules, it suggests that the voting rule itself should be adapted to queries rather than fixed in advance. We unify commonly used voting rules through the \emph{Boltzmann-weighted vote}, parameterized by a voting temperature $\tau\geq 0$ that controls how strongly higher scored rollouts are favored. Choosing a voting rule then reduces to choosing $\tau$. Specifically, SC corresponds to $\tau=0$, the exponential weighting of CISC \citep{taubenfeld2025cisc} corresponds to an intermediate $\tau$, and BoN is recovered as $\tau\to\infty$.

For a given query, repeated rollouts can recover the correct answer only if that correct answer receives the largest voting weight. Under SC ($\tau=0$), this requires the correct answer to appear more frequently than any alternative. Increasing $\tau$ places more weight on highly scored rollouts, which can recover the correct answer when it is relatively rare but receives high scores. However, the same sharper weighting can fail when the correct answer is frequent but receives lower scores than an incorrect alternative. Thus, the voting rule changes which queries can ultimately be answered correctly from repeated sampling, and different queries may favor different temperatures. By adapting $\tau$ across queries, adaptive voting can correctly answer a broader set of queries than any single fixed voting rule, thereby raising the attainable accuracy ceiling of test-time compute.

This leads to our central question for test-time compute:
\begin{problembox}
\centering
\emph{How to adaptively choose \textbf{the number of rollouts to draw} and \textbf{the voting rule to apply} for each query, so that the accuracy is maximized under \textbf{a token budget}?}
\end{problembox}

\smallskip
\begin{table}[t]
\centering
\resizebox{\textwidth}{!}{%
\setlength{\tabcolsep}{5pt}\begin{tabular}{@{}lcccc@{}}
\toprule
 & adaptive & adaptive & budget & Pareto \\
Line of work & rollout count & voting rule & constraint & frontier \\
\midrule
Fixed-count methods: SC, BoN, weighted voting, CISC & -- & -- & -- & --\\
\multicolumn{5}{@{}l}{\quad\scriptsize\citep{wang2023selfconsistency,cobbe2021gsm8k,li2023diverse,kang2025selfcertainty,taubenfeld2025cisc}}\\
\addlinespace[2pt]
Adaptive-count methods: Adaptive-Consistency, ESC, DeepConf & \checkmark & -- & -- & --\\
\multicolumn{5}{@{}l}{\quad\scriptsize\citep{aggarwal2023adaptive,li2024escape,fu2025deepconf}}\\
\addlinespace[2pt]
Budget-aware allocation: PETS, OptPO, CPO & \checkmark & -- & rollouts & --\\
\multicolumn{5}{@{}l}{\quad\scriptsize\citep{liu2026pets,wang2025optpo,zhai2026cpo}}\\
\midrule
\rowcolor{ourshl} PRICE (ours) & \checkmark & \checkmark & tokens & \checkmark\\
\bottomrule
\end{tabular}}
\caption{Comparison of PRICE against existing works along four dimensions: (i) if the rollout count is adaptive; (ii) if the voting rule is adaptive; (iii) whether the method takes the budget as an explicit constraint and, if so, whether the budget is imposed at the rollout level or at the token level; and (iv) if any Pareto frontier guarantee is established. For a more detailed discussion on related literature, see \S\ref{sec:related}.}
\label{tab:related}
\end{table}

\begin{figure}[!ht]
\centering
\includegraphics[width=0.9\textwidth]{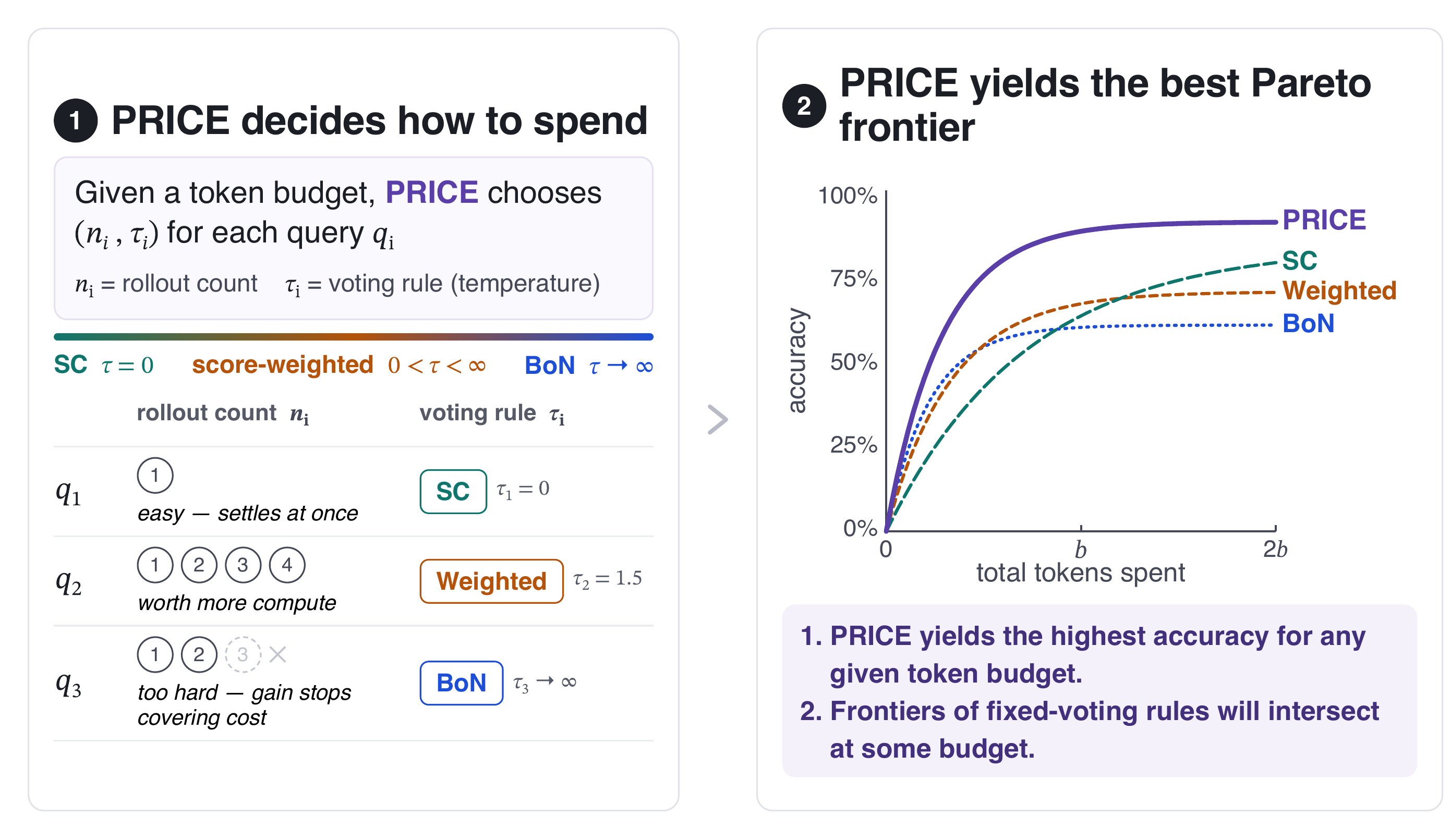}
\caption{Illustration of the proposed PRICE method.}
\label{fig:illustration}
\end{figure}

We answer this question by characterizing the cost--accuracy Pareto frontier of test-time compute. We show that the frontiers induced by different fixed voting rules can cross. One rule may perform better at small budgets by answering easy queries with fewer rollouts, yet worse at large budgets because another rule eventually answers a broader set of queries correctly. Consequently, no fixed voting rule is uniformly best across all budgets. Allowing the voting rule to adapt across queries yields an adaptive frontier that dominates every fixed-rule's frontier at every budget.

We then characterize the large-budget behavior of this adaptive frontier. Specifically, we first identify the attainable accuracy ceiling under an unlimited token budget. We then characterize how the adaptive frontier approaches this ceiling as the budget grows, showing that the gap decays exponentially with the token budget at a rate determined by the hardest solvable queries, whose error decays slowest per token among all queries. On MATH-500, this slowest decay rate is $14$--$17\times$ smaller than the error-decay rate of a typical query, explaining why additional tokens yield little improvement once typical queries have already been answered correctly.

Building on these structural results, we introduce PRICE (\textbf{P}riced \textbf{R}ollouts and \textbf{I}nference-time voting-rule \textbf{C}hoice under a token budg\textbf{E}t), the algorithm that jointly chooses how many rollouts to draw and how to vote for each query under a prespecified token budget. 
Table~\ref{tab:related} compares PRICE with existing approaches, while Figure~\ref{fig:illustration} illustrates its joint adaptation of rollout allocation and voting rules and the resulting accuracy--cost tradeoff.

To make these joint decisions for each query, PRICE requires two query-specific quantities: the accuracy curves under different voting rules and the token cost of generating rollouts. We evaluate PRICE on MATH-500 in two settings that differ in how these quantities are obtained. In the oracle setting, they are computed from labeled rollouts of each query, providing an oracle benchmark for joint rollout allocation and voting rule selection. In the deployed setting, PRICE estimates them from a labeled calibration set and refines the estimates as new rollouts are drawn. To summarize, we make the following contributions:

\begin{itemize}[leftmargin=1.5em, topsep=1.5pt, itemsep=1pt]
\item \textbf{Modeling and Structural Results.} We cast LLM test-time compute as the joint choice of the number of rollouts and the voting rule for each query under a token budget. We show that the cost--accuracy Pareto frontiers induced by fixed voting rules can cross (Theorem~\ref{prop:frontiers-cross}), while the adaptive frontier dominates every fixed-rule's frontier at all budget levels (Theorem~\ref{thm:dominance}).
\item \textbf{Pareto Frontier of LLM Test-time Compute.} We characterize the adaptive frontier in the large-budget regime asymptotically, identifying its attainable accuracy ceiling and showing that the gap to this ceiling decays exponentially with the token budget. The convergence rate is set by the slowest error decay per token among the solvable queries (Theorem~\ref{thm:pop-pareto-ad}).
\item \textbf{Deployable Algorithm.} We propose \textbf{PRICE}, the algorithm that implements adaptive and query-level joint decisions under a token budget.
PRICE outperforms six deployed baselines across all budget levels, with larger gains under tighter budgets, and achieves comparable accuracy using up to $2.8$--$3.5\times$ fewer token budgets. 

\end{itemize}

\section{Why Voting Should Adapt Across Queries}
\label{sec:framework}

\subsection{Rollouts and the Boltzmann weighted vote}
\label{sec:setup}

A deployer faces queries $q\sim\cQ$, where $\cQ$ is the distribution of queries, and pays for the tokens to answer these queries. Conditional on a query $q$, whose correct answer $a^*(q)$ is unknown, the LLM generates an independent and identically distributed (i.i.d.) sequence of rollout triples $\{(\ell_i,\phi_i,a_i)\}_i$, where each triple records the following.
\begin{itemize}[leftmargin=1.5em, topsep=1.5pt, itemsep=1pt]
\item The \emph{token cost} $\ell_i\in\NN$ is the realized length of the rollout, measured in tokens.
\item The \emph{score} $\phi_i\in[0,1]$ is a deployer-chosen signal of the rollout's quality, observed once the rollout ends, e.g., the output of a process reward model \citep{skywork2024prm}, the generator's own evaluation \citep{kadavath2022language}, its group confidence \citep{fu2025deepconf}, or its self-certainty \citep{kang2025selfcertainty}.
\item The \emph{rollout answer} $a_i\in\cA$ is extracted from the rollout, where $\cA$ is a finite answer space.
\end{itemize}
We denote $p(a\mid q):=\PP(a_i=a\mid q)$ as the answer distribution conditional on the query $q$. All per-query quantities $(\ell,\phi,a)$ above depend on $q$ and we keep $q$ implicit when working at a single query without ambiguity.
After $n$ rollouts, self-consistency (SC) returns the modal answer across rollouts, and best-of-$n$ (BoN) returns the answer of the highest-scoring rollout. Both belong to the family of voting rules below.

\begin{defn}[Boltzmann-weighted vote]
\label{def:wmv}
Fix a query $q$ and a temperature $\tau\ge0$. After $n$ rollouts, the Boltzmann-weighted vote assigns each answer $a$ the weight
\begin{equation}
W_\tau(a,n;q):=\sum_{i=1}^n e^{\tau\phi_i}\,{\bf 1}\{a_i=a\},\qquad a\in\cA,
\label{eq:wmv0}
\end{equation}
and commits to the answer of the largest weight,
\begin{equation}
\widehat a_\tau(n;q):=\arg\max_{a\in\cA}W_\tau(a,n;q).
\label{eq:wmv}
\end{equation}
Ties are resolved following the rules in Appendix~\ref{app:prep}.
\end{defn}

At $\tau=0$, every rollout carries unit weight and the vote is SC. For $0<\tau<\infty$, the weight $e^{\tau\phi_i}$ increases with the score, and $\tau$ amplifies the higher-scored rollouts, which coincides with the exponential weighting of CISC \citep{taubenfeld2025cisc}. As $\tau\to\infty$ the highest-scored rollout outweighs all others and the vote becomes BoN. Note that this voting temperature $\tau$ is unrelated to the sampling temperature of the LLM generator.

\subsection{Fixed and adaptive voting policies}
\label{sec:adaptive-class}

A recent line of work adapts the number of rollouts to each query, using fewer rollouts when the extracted answers stabilize quickly to save compute without sacrificing accuracy~\citep{aggarwal2023adaptive,brown2024monkeys}. However, these methods keep the voting rule fixed, with a fixed $\tau$ determined in advance.  We formally define the fixed and adaptive voting policies.

\begin{defn}[Fixed- and adaptive-voting policies]
\label{def:policies}
A policy is a measurable map $\pi: q\mapsto \pi_q = (\tau(q), n(q))$. That is, given a query $q$, the policy commits to a temperature $\tau(q)$ and a rollout count $n(q)$. A \emph{\textbf{fixed-voting policy}} adapts $n(q)$ to the query but uses one fixed temperature $\tau(q)\equiv \tau \in[0,\tau_{\max}]$. In contrast, an \emph{\textbf{adaptive-voting policy}} may adapt both $n(q)$ and $\tau(q)$.
We write
\[
\Pi(\tau):=\{(\tau,n):n\in\NN\},\qquad
\Pi^\ad:=\{(\tau,n):\tau\in[0,\tau_{\max}],\ n\in\NN\},
\]
for their per-query action sets.
\end{defn}

Throughout, our theoretical work focuses on a finite cutoff $\tau_{\max}<\infty$ for clarity, while the experiments include BoN ($\tau=\infty$) as one additional action. Although the policy class of Definition~\ref{def:policies} is discrete since the rollout count is an integer, we allow a policy to randomize over its actions so that the class becomes continuous for the theoretical analysis. The formal definition of the randomized policy class is deferred to Appendix~\ref{app:prep}.

\subsection{Consistency set for solvable queries}
\label{sec:consistency}

The first benefit of adapting the voting rule, or equivalently the temperature, is that adaptive voting can correctly answer a broader set of queries than any fixed voting rule. To formalize this, we define the consistency set of a voting rule, as the set of queries it answers correctly in the limit of infinitely many rollouts.

\begin{defn}[Consistency sets]
\label{def:consistency}
A temperature $\tau$ is \textbf{\emph{consistent}} for a query $q$ if the Boltzmann vote at $\tau$ eventually returns the correct answer, $\widehat a_\tau(n;q)\to a^*(q)$ almost surely as $n\to\infty$. The \textbf{\emph{consistency set}} of $\tau$ and the \textbf{\emph{adaptive consistency set}} are
\begin{equation}
\cC(\tau):=\{q:\ \tau\text{ is consistent for }q\},\qquad
\Cad:=\bigcup_{\tau\in[0,\tau_{\max}]}\cC(\tau).
\label{eq:adaptive-coverage}
\end{equation}
We call the queries in $\Cad$ \emph{solvable} by some voting rule, equivalently by some temperature.
\end{defn}

Consistency is determined by the expected voting weight. Each rollout contributes weight $e^{\tau\phi}$ to its generated answer, so the expected weight that answer $a$ receives per rollout is
\begin{equation}
\omega_\tau(a;q):=\EE\bigl[\tfrac1n W_\tau(a,n;q)\bigr]=p(a\mid q)\ \EE\bigl[e^{\tau\phi}\bigm|a,q\bigr],
\label{eq:omega}
\end{equation}
which is the probability of the answer multiplied by its mean exponentiated score. Next, we characterize the consistent sets $\cC(\tau)$ and $\cC^\ad$ through the expected voting weight.

\begin{defn}[Identifiability margin]
\label{def:margin}
For a query $q$ and a temperature $\tau\in[0,\tau_{\max}]$, the identifiability margin is
\[
\delta^*_\tau(q):=\omega_\tau\bigl(a^*(q);q\bigr)-\max_{a\ne a^*(q)}\omega_\tau(a;q).
\]
\end{defn}
It measures how much larger the correct answer's expected voting weight is than that of its strongest incorrect competitor, so $\delta^*_\tau(q)>0$ means that the correct answer is identified in the infinite-rollout limit under temperature $\tau$.
At $\tau=0$, it is the probability gap $p(a^*(q)\mid q)-\max_{a\ne a^*(q)}p(a\mid q)$ between the correct answer and incorrect ones.

\begin{thm}[Consistency criterion]
\label{thm:consistency}
Fix $\tau\in[0,\tau_{\max}]$. For every query $q$, $\widehat a_\tau(n;q)\to a^*(q)$ almost surely as $n\to\infty$ if and only if $\delta^*_\tau(q)>0$. Consequently, 
\[
\cC(\tau)=\{q:\delta^*_\tau(q)>0\}, \qquad \cC^\ad = \{q:\exists \tau\in[0,\tau_{\max}],\,\delta^*_\tau(q)>0\}.
\]
\end{thm}

Theorem~\ref{thm:consistency} characterizes exactly which queries can be answered correctly through repeated rollouts. For a fixed temperature, increasing the number of rollouts only makes the empirical voting weights concentrate around their expectations. Thus, repeated rollouts can recover the correct answer if and only if it has the largest expected voting weight, or equivalently, if $\delta^*_\tau(q)>0$.

Since $\cC(\tau)\subseteq\Cad$ for every $\tau$,
\begin{equation}
\PP_{q\sim\cQ}[\Cad]\ \ge\ \sup_{\tau\in[0,\tau_{\max}]}\PP_{q\sim\cQ}[\cC(\tau)],
\label{eq:coverage-gain}
\end{equation}
it indicates that the adaptive voting rule can answer more queries than any fixed voting rule, and the inequality is strict when different queries need different temperatures, as illustrated in the following example.

\begin{exmp}[Strict coverage gain on a heterogeneous population]
\label{ex:hetero}
Let $\cQ$ put mass $\tfrac12$ on each of two queries $q_A$ and $q_B$. On $q_A$ the correct answer is a minority among the rollouts but scores high, and on $q_B$ the correct answer is a majority but scores low. We construct an instance in which $\delta^*_\tau(q_A)>0$ if and only if $\tau>\tau_c$ and $\delta^*_\tau(q_B)>0$ if and only if $\tau<\tau_c$, for a threshold $\tau_c\in(0,\tau_{\max})$. Every fixed temperature therefore solves at most one of the two queries, $\sup_\tau\PP_q[\cC(\tau)]=\tfrac12$, while the adaptive class solves both, $\PP_q[\Cad]=1$. The detailed specification is deferred to Appendix~\ref{app:framework}.
\end{exmp}

The example reveals why adaptive voting helps. When the correct answer is rare but well scored, a larger $\tau$ amplifies its score advantage. When it is frequent but poorly scored, a smaller $\tau$ relies more on frequency. Because these cases favor different temperatures, no single fixed rule performs consistently across both.

\section{Optimal Joint Allocation under an Entropic-Risk Token Budget}
\label{sec:pareto}

We now introduce the token budget and its resulting cost--accuracy Pareto frontier, i.e., the best accuracy that the policies in Definition \ref{def:policies} can achieve at each budget level.

\subsection{Entropic-risk token budget}
\label{sec:budget}

An adaptive-voting policy assigns each query $q$ a pair $\pi_q=(\tau,n)\in\Pi^\ad$ and earns the population accuracy
\begin{equation}
\EE_{q\sim\cQ}\bigl[\EE[r^{\pi_q}\mid q]\bigr],
\quad\textrm{with}\quad
r^{\pi_q}:={\bf 1}\{\widehat a_\tau(n;q)=a^*(q)\},
\label{eq:reward}
\end{equation}
which is the probability that the produced final answer is correct. Since it draws $n$ rollouts, it also incurs the accumulated token cost $$\ell^{\pi_q}:=\sum_{i=1}^n\ell_i(q).$$

For the token budget, a natural first choice is to impose a cap on the mean cost, $\EE_{q\sim\cQ}[\EE[\ell^{\pi_q}\mid q]]\le b$ \citep{wan2026shadowprice}. However, realized costs can vary substantially across queries, since rollouts on hard queries may be several times longer than those on easy ones. A policy that satisfies only a mean-cost constraint can therefore still incur excessive cost on a substantial fraction of queries. To account for this variability, we control cost on the moment-generating function (MGF) scale using a pre-specified risk parameter $\gamma>0$,
\begin{equation}
\EE_{q\sim\cQ}\bigl[\EE[e^{\gamma\ell^{\pi_q}}\mid q]\bigr],
\label{eq:cost}
\end{equation}
which is finite whenever the rollout count is bounded, since deployments usually has capped the length of a rollout. We impose the \emph{entropic-risk} constraint at the token-budget level $b>0$,
\begin{equation}
\tfrac1\gamma\log\EE_{q\sim\cQ}\bigl[\EE[e^{\gamma\ell^{\pi_q}}\mid q]\bigr]\le b
\quad\Longleftrightarrow\quad
\EE_{q\sim\cQ}\bigl[\EE[e^{\gamma\ell^{\pi_q}}\mid q]\bigr]\le e^{\gamma b}.
\label{eq:token budget}
\end{equation}
The left-hand side is the entropic risk of the per-query cost. As $\gamma\to0_+$, it reduces to the constraint on the mean cost. By Markov's inequality, a policy satisfying \eqref{eq:token budget} obeys, for every $t>0$,
\begin{equation}
\PP\bigl[\ell^{\pi_q}>b+t\bigr]\le e^{-\gamma t},
\label{eq:tail}
\end{equation}
where the probability is taken over the query and its rollouts. Therefore, the fraction of queries overspending by more than $t$ tokens decays exponentially in $t$ at rate $\gamma$. For instance, $\gamma=\log(20)/1024\approx2.9\times10^{-3}$ keeps the fraction of queries overspending by more than $1024$ tokens below $5\%$. Appendix~\ref{app:exp-tail} reports the realized token tails under different values of $\gamma$.

\subsection{Adaptive voting dominates fixed rules, while fixed rules can cross}
\label{sec:dominance}

The best accuracy attainable at budget $b$ by adaptive-voting policies is
\begin{equation}
    R^\ad(b):=\sup_{\pi_q}\Bigl\{\EE_{q\sim\cQ}\bigl[\EE[r^{\pi_q}\mid q]\bigr],~\mathrm{s.t.}~\ \text{\eqref{eq:token budget}},\ \pi_q\in\Pi^\ad\Bigr\}.
    \label{eq:Rad-B}
\end{equation}
We call a policy that attains the supremum in \eqref{eq:Rad-B} an \textbf{\emph{optimal adaptive policy}} and write
\begin{equation}
\pi^\star(b)\in\arg\max_{\pi_q}\Bigl\{\EE_{q\sim\cQ}\bigl[\EE[r^{\pi_q}\mid q]\bigr],~\mathrm{s.t.}~\ \text{\eqref{eq:token budget}},\ \pi_q\in\Pi^\ad\Bigr\}
\label{eq:pistar},
\end{equation}
when the maximum exists. Every policy draws at least one rollout, so budgets are taken above the one-rollout threshold with $b> b_{\min}:=\tfrac1\gamma\log\EE_{q\sim\cQ}[\EE[e^{\gamma\ell_1(q)}\mid q]]$. The \textbf{\emph{adaptive frontier}} is defined as 
$$\cP^\ad=\textrm{Upper Envelope}\Bigl\{(b,R^\ad(b)):b>b_{\min}\Bigr\}.$$ 

Similarly, we denote the best accuracy attainable at budget $b$ by the fixed-voting policies at temperature $\tau$ as
\begin{equation}
    R(b;\tau):=\sup_{\pi_q}\Bigl\{\EE_{q\sim\cQ}\bigl[\EE[r^{\pi_q}\mid q]\bigr],~\mathrm{s.t.}~\ \text{\eqref{eq:token budget}},\ \pi_q\in\Pi(\tau)\Bigr\}.
    \label{eq:Reta-B}
\end{equation}
and $\cP(\tau)$ is the fixed voting rule's frontier traced by $R(b;\tau)$:
$$
\cP(\tau)=\textrm{Upper Envelope}\Bigl\{(b,R(b;\tau)):b>b_{\min}\Bigr\}.
$$

Next, we present the central benefits of adaptive voting through two complementary theorems: (i) no fixed voting rule is universally best over all budgets, while (ii) the adaptive class dominates them all. We start with the first result, showing that any two fixed-$\tau$ frontiers can cross.
\begin{thm}[Fixed-temperature frontiers can cross]
\label{prop:frontiers-cross}
Fix any two temperatures $\tau_1\ne\tau_2$ in $[0,\tau_{\max}]$. There exist a query distribution $\cQ$ and a score $\phi$ on which the frontiers $\cP(\tau_1)$ and $\cP(\tau_2)$ cross: there are budgets $b_1<b_2$ with $R(b_1;\tau_1)>R(b_1;\tau_2)$ and $R(b_2;\tau_1)<R(b_2;\tau_2)$.
\end{thm}

The theorem states that for every pair of temperatures, there is a query population on which their frontiers cross, so no fixed temperature is optimal across all populations and budgets. The proof in Appendix~\ref{app:pop-dominance} constructs such a query population, on which the accuracy of the smaller temperature rises faster but toward a lower ceiling, while the larger one rises more slowly but toward a higher ceiling, and the two frontiers cross.

Next, we show that the adaptive frontier dominates any fixed voting rule's frontier.
\begin{thm}[Adaptivity dominates]
\label{thm:dominance}
For every $\tau\in[0,\tau_{\max}]$ and every $b>b_{\min}$, $R^\ad(b)\ge R(b;\tau)$.
\end{thm}

Figure~\ref{fig:frontiers} illustrates both results on MATH-500 for two LLM generators, following the protocol in Appendix~\ref{app:exp-protocol}.
In both panels, the best fixed temperature changes at the red markers, showing that no single temperature is optimal across all token budgets. In contrast, the adaptive frontier lies above every fixed-temperature frontier at every budget.

\begin{figure}[!ht]
\centering
\includegraphics[width=0.85\textwidth]{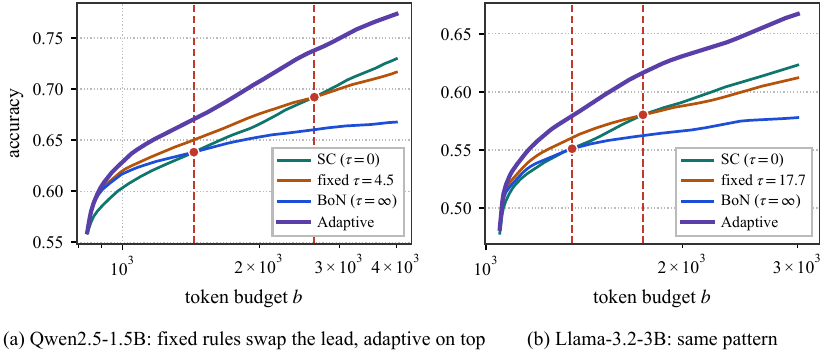}
\caption{Fixed-voting frontiers cross, while the adaptive frontier dominates ((a) Qwen2.5-1.5B, (b) Llama-3.2-3B; MATH-500; protocol in Appendix~\ref{app:exp-protocol}). Each panel shows four frontiers: SC ($\tau=0$), BoN ($\tau=\infty$), the intermediate fixed temperature, and the adaptive voting policy. Red dots with dashed guides mark the budgets where the accuracy lead between two fixed-voting rules swaps}   
\label{fig:frontiers}
\end{figure}

\subsection{Solving the token budgeted problem with one dual price}
\label{sec:solving}

We now solve the token-budgeted problem \eqref{eq:Rad-B}. With a dual multiplier $\lambda\geq 0$ on the budget constraint, the Lagrangian is
\[
\cL(\pi,\lambda)=\EE_{q\sim\cQ}\Bigl[\EE[r^{\pi_q}\mid q]-\lambda\,\EE[e^{\gamma\ell^{\pi_q}}\mid q]\Bigr]+\lambda e^{\gamma b}.
\]
To make the Lagrangian more explicit in terms of the decision variables $\tau$ and $n$, we represent the per-query accuracy as 
\begin{equation}
V_\tau(n;q):=\EE[r^{\pi_q}\mid q]=\PP\bigl[\widehat a_\tau(n;q)=a^*(q)\bigm|q\bigr].
\label{eq:Vdef}
\end{equation}
It is the probability of the vote at temperature $\tau$ that correctly solves the query $q$ after $n$ rollouts. As the rollout length is i.i.d. given $q$, the cost of $n$ rollouts is $$\EE[e^{\gamma\ell^{\pi_q}}\mid q]=M(q)^n\qquad \textrm{with} \qquad
M(q):=\EE[e^{\gamma\ell_1(q)}\mid q],$$
where $M(q)\in(1,\infty)$ is single-rollout cost MGF.

\begin{prop}[Strong duality and query-level decomposition]
\label{prop:pareto-lagrangian-ad}
For $b>b_{\min}$, under the regularity conditions of Appendix~\ref{app:prep}, strong duality holds and the problem decouples across queries:
\[
R^\ad(b)=\inf_{\lambda\geq0}\sup_\pi\cL(\pi,\lambda)
=\inf_{\lambda\geq 0}\Bigl\{\EE_{q\sim\cQ}\Bigl[\sup_{\tau,n}\bigl\{V_\tau(n;q)-\lambda M(q)^n\bigr\}\Bigr]+\lambda e^{\gamma b}\Bigr\}.
\]
\end{prop}
Strong duality holds since we show that the optimal value $R^{\ad}$ is concave in the MGF-scale budget $e^{\gamma b}$, by applying randomization to the original discrete rollout counts.
In the rightmost expression, the supremum is taken \emph{inside} the
expectation, because the Lagrangian is separable across queries and the policy acts on each query independently. Then, the inner problem can be solved for each query at the common dual price $\lambda$. Therefore, to solve $R^{\ad}(b)$, it suffices to find the optimal per-query policy $\pi_q=(\tau(q),n(q))\in \Pi^\ad$ at each dual price $\lambda$, and then take the infimum over $\lambda$.

For $\lambda>0$, we now solve the inner problem $\sup_{\tau,n}\{V_\tau(n;q)-\lambda M(q)^n\}$. Because the cost $M(q)^n$ depends on the count alone,
\begin{equation}
\sup_{\tau,n}\bigl\{V_\tau(n;q)-\lambda M(q)^n\bigr\}
=\max_{n\in\NN}\bigl\{V^\star(n;q)-\lambda M(q)^n\bigr\},
\qquad
V^\star(n;q):=\max_{\tau\in[0,\tau_{\max}]}V_\tau(n;q),
\label{eq:decouple}
\end{equation}
and both maxima are attained (Lemma~\ref{lm:attain} in Appendix~\ref{app:attain}). The decomposition in \eqref{eq:decouple} implies that the optimal count is chosen against the best vote $\tau\in [0,\tau_{\rm max}]$ for each query.
Therefore, at the supporting price $\lambda^*_b$ of the outer infimum, with $\lambda^*_b$ depending on the budget level $b$
, the optimal adaptive policy selects a maximizer for each query as follows:
\begin{equation}
(\tau^*_b(q), n^*_b(q))\in \arg\max_{\tau,n} \bigl\{V_\tau(n;q) - \lambda^*_b M(q)^n\bigr\}.
\label{eq:oracle-policy}
\end{equation}

\subsection{What sets the plateau of LLM test-time compute and the speed approaching it}
\label{sec:closed-form}

A natural question is how the best achievable accuracy $R^\ad(b)$ evolves as the token budget $b$ increases. In this subsection, we derive the large-budget asymptotics of $R^\ad(b)$. Specifically, we identify its attainable accuracy ceiling as $b\to\infty$, characterize the rate at which $R^\ad(b)$ approaches this ceiling, and construct an explicit policy that achieves this rate.

\paragraph{The accuracy ceiling under unlimited budget.}
The best population accuracy with unlimited rollouts is
\begin{equation}
R^{\infty,\ad}:=\EE_{q\sim\cQ}\Bigl[\sup_{\tau\in[0,\tau_{\max}],\,n\in\NN}V_\tau(n;q)\Bigr].
\label{eq:R-infinity}
\end{equation}
For a query $q\in\Cad$, the supremum equals $1$ by Definition~\ref{def:consistency}. For a query $q\notin\Cad$, no temperature achieves perfect accuracy in the infinite-rollout limit, although a suitable temperature and finite rollout count may still answer it correctly with positive probability. The ceiling therefore decomposes into the probability mass of queries that adaptive voting can answer correctly with a probability approaching one and the residual accuracy on the remaining queries:
\begin{equation}
R^{\infty,\ad}=\PP_{q\sim\cQ}[\Cad]+\EE_{q\sim\cQ}\Bigl[{\bf 1}\{q\notin\Cad\}\sup_{\tau,n}V_\tau(n;q)\Bigr].
\label{eq:ceiling-decomp}
\end{equation}
The first term is the consistency coverage of adaptive voting, which is at least as large as that of any fixed voting rule by \eqref{eq:coverage-gain}. Since adaptive voting optimizes the temperature separately for each query, its ceiling is at least as high as that of every fixed voting rule. The inequality is strict when different queries require different temperatures, as in Example \ref{ex:hetero}, and adaptive voting consequently has strictly greater consistency coverage.

\paragraph{The convergence rate to the accuracy ceiling.}
Given the ceiling, we ask how fast $R^\ad(b)$ approaches it as the budget grows. We show in Appendix~\ref{app:rates} that if a temperature $\tau$ is consistent for $q$, each additional rollout reduces the error $1-V_\tau(n;q)$ exponentially in $n$. For a solvable query $q\in\Cad$, we therefore define the per-rollout error-decay rate at a consistent temperature, and its best value over the consistent temperatures.
\[
I_\tau(q):=\lim_{n\to\infty}-\tfrac1n\log\bigl(1-V_\tau(n;q)\bigr)\ \ \text{for }q\in\cC(\tau),
\qquad
I^\ad(q):=\sup_{\tau:\,q\in\cC(\tau)}I_\tau(q).
\]
Note that $I^\ad(q)$ is large when the error on query $q$ decays quickly, i.e., a certain voting rule rapidly separates the correct answer from the incorrect ones. On the cost side, $\tfrac1\gamma\log M(q)=\tfrac1\gamma \log \EE[e^{\gamma\ell_1(q)}|q]$ is the number of tokens that one rollout consumes in the entropic-risk measure. Their ratio is the query's \textbf{\emph{exchange rate}},
\begin{equation}
\frac{I^\ad(q)}{\tfrac1\gamma\log M(q)}=\frac{\text{per-rollout error decay}}{\text{per-rollout token cost}}=\text{error decay per token}.
\label{eq:exchange-rate}
\end{equation}
When the budget is large, the easy queries and unsolvable queries have saturated, and the remaining budget flows to the hardest but still solvable queries. Thus, the rate at which the population approaches its ceiling is determined by the worst exchange rate on the hardest solvable queries.

\begin{thm}[Large-budget law of Pareto frontier]
\label{thm:pop-pareto-ad}
Assume $\PP_{q\sim\cQ}[\Cad]>0$ and the regularity conditions in Appendix~\ref{app:pop-closed-form}. Then, with the worst-case exchange rate
\[
r^\ad:=\essinf_{q\in\Cad}\ \frac{I^\ad(q)}{\tfrac1\gamma\log M(q)}\in(0,\infty),
\]
as the token budget $b\to\infty$,
\begin{equation}
R^{\infty,\ad}-R^\ad(b)=e^{-\,r^\ad\,b\,(1+o(1))},
\qquad\text{i.e.,}\qquad
\lim_{b\to\infty}-\tfrac1b\log\bigl(R^{\infty,\ad}-R^\ad(b)\bigr)=r^\ad.
\label{eq:pop-pareto-ad}
\end{equation}
\end{thm}

The proof in Appendix~\ref{app:pop-closed-form} proceeds in two steps. First, we construct a policy that achieves the claimed exponential rate. Using large-deviation theory, we characterize how the error probability of each solvable query decays with the number of rollouts. We then identify, for each query, the optimal voting rule that maximizes its error-decay rate, and choose the number of rollouts to balance the remaining error against token cost. These per-query decisions are coordinated through a common token price $\lambda$, which is chosen so that the resulting policy satisfies the population token budget. This construction yields an upper bound on the gap $R^{\infty,\ad}-R^\ad(b)$. Second, using a dual argument, we derive a matching lower bound showing that no feasible policy can make this gap decay at a faster exponential rate. Together, the two bounds establish the claimed large-budget asymptotics.

Theorem \ref{thm:pop-pareto-ad} implies that accuracy saturates exponentially in the budget, where it rises toward the ceiling $R^{\infty,\ad}$, and the gap closes at the rate $r^\ad$. We now summarize again what sets both numbers apart:
\begin{itemize}[leftmargin=1.5em, topsep=1.5pt, itemsep=1pt]
\item For the ceiling $R^{\infty,\ad}$, the first term of \eqref{eq:ceiling-decomp} is the fraction of queries that voting can answer correctly at some temperature given unlimited rollouts, and the second term is the partial accuracy on the remaining queries, which no weighted vote can fully solve.
\item For the rate $r^\ad$, it is the smallest exchange rate \eqref{eq:exchange-rate} over the solvable queries. When the budget is large, the accuracy for easy queries and unsolvable queries has already saturated, and the remaining gap lies in the hardest solvable queries, which alone decide $r^\ad$. Figure \ref{fig:rate-validation} in later \S\ref{sec:exp-oracle} validates this convergence rate empirically on MATH-500, which is $14$--$17\times$ below the median exchange rate of the queries. 
\end{itemize}
Because $r^\ad$ is set by a small mass of the hardest solvable queries, it suggests a tradeoff between the two numbers of Theorem~\ref{thm:pop-pareto-ad}. A policy that gives up on the slowest $\epsilon$ fraction of the solvable queries lowers the ceiling by at most $\epsilon$, while its rate rises from the smallest exchange rate to the $\epsilon$-quantile of the exchange rates.

\paragraph{An asymptotically optimal policy at large budgets.} Now that we have established the asymptotics of the adaptive frontier at large budgets, we give an explicit policy that attains it. At finite budgets, the optimal policy \eqref{eq:oracle-policy} is only implicitly defined. As $b\to\infty$, however, the explicit policy below is budget-feasible and closes the gap to the ceiling at the optimal rate of Theorem~\ref{thm:pop-pareto-ad}, so it is optimal to leading exponential order.

\begin{prop}[An asymptotically optimal adaptive policy]
\label{prop:asymptotic-policy}
Under the assumptions of Theorem~\ref{thm:pop-pareto-ad}, let $\pi^\dagger_b$ be the adaptive policy that, for each query, commits the following pair.
\begin{itemize}[leftmargin=1.5em, topsep=1.5pt, itemsep=1pt]
\item For a solvable query $q\in\Cad$ with $p(a^*\mid q)<1$,
\begin{equation}
\tau^\dagger(q)\in\arg\max_{\tau:\,q\in\cC(\tau)}I_\tau(q),
\qquad
n^\dagger_b(q)=\frac{(\gamma+r^\ad)\,b}{I^\ad(q)+\log M(q)}\,(1+o(1)).
\label{eq:budget-allocation-main}
\end{equation}
\item For a perfect query $q\in\Cad$ with $p(a^*\mid q)=1$, any temperature and $n^\dagger_b(q)=1$.
\item For an unsolvable query $q\notin\Cad$, the finite-count action that attains its ceiling $\sup_{\tau,n}V_\tau(n;q)$, which does not depend on the budget.
\end{itemize}
Then, as $b\to\infty$, $\pi^\dagger_b$ is budget-feasible and attains the law of Theorem~\ref{thm:pop-pareto-ad},
\begin{equation}
R^{\infty,\ad}-R(\pi^\dagger_b)=e^{-\,r^\ad\,b\,(1+o(1))}.
\label{eq:policy-gap}
\end{equation}
\end{prop}

Note that the maximizer of \eqref{eq:oracle-policy} at a finite budget need not coincide with $(\tau^\dagger, n_b^\dagger)$ defined in the above proposition.
For the solvable queries, the decisions can separate at large budgets. The temperature $\tau^\dagger(q)$ depends only on the query, specifically the one at which its error decays fastest, which is independent of the budget. In contrast, the rollout count $n^\dagger_b(q)$ grows in proportion to the budget $b$, with the rate depending on the query's error decay rate $I^\ad(q)$ and token cost $\log M(q)$.

\section{Algorithmic Design: PRICE, oracle and deployed}
\label{sec:deploy}

We now introduce PRICE (\textbf{P}riced \textbf{R}ollouts and \textbf{I}nference-time voting-rule \textbf{C}hoice under a token budg\textbf{E}t), a family of algorithms motivated by the optimal policy in \S\ref{sec:solving}. The optimal adaptive policy in \eqref{eq:oracle-policy} requires two query-specific primitives, the accuracy curves $V_\tau(\cdot;q)$ and the cost MGF $M(q)$. We therefore develop two versions of PRICE that differ in how these primitives are obtained. PRICE-oracle estimates them from a labeled pool of the query's own rollouts and solves the resulting constrained problem. It provides an oracle benchmark for joint rollout allocation and voting rule selection, but it is not yet ready for deployment as the labeled rollouts needed to estimate the accuracy curves are unavailable for a new query. PRICE-deployed instead estimates both primitives from a labeled calibration corpus and updates the estimates as the rollouts of the new query are generated. Both versions take a token budget $b$ as input and convert it into a dual price $\lambda$ that governs how many rollouts each query receives. We evaluate both algorithms on MATH-500 in \S\ref{sec:experiments}.

Throughout this section, $\gamma>0$ is the risk parameter in \eqref{eq:token budget}, $\mathcal{T}=\{\tau_1,\ldots,\tau_K\}$ is a grid of $K$ voting temperatures, and $\Lambda\subset(0,\infty)$ is a finite grid of candidate dual prices.

\subsection{PRICE-oracle}
\label{sec:price-oracle}
\label{sec:deploy-gap}

In the oracle setup, the two primitives of every query are computed from the query's own rollouts. 
Suppose we have $Q$ queries $q_1,\ldots,q_Q$, each with a known correct answer $a^*(q)$ and a pool of $m$ rollouts $\{(\ell_i,\phi_i,a_i)\}_{i\le m}$, which record the token cost, the score, and the answer of each rollout.
Recall that the per-query accuracy curve $V_\tau(n;q)$ is the probability that the vote returns the correct answer at temperature $\tau$ over $n$ i.i.d.\ rollouts, so we estimate it by resampling the pool. Specifically, we draw $S$ uniformly random orderings $\sigma_1,\ldots,\sigma_S$ of the pool, and for each ordering $\sigma_s$ we run the vote at temperature $\tau$ on its first $n$ rollouts, whose winner we denote by $\widehat a_\tau(n;\sigma_s)$. 

We estimate the per-query accuracy by the fraction of orderings on which the vote is correct,
\begin{equation}
\widehat V_\tau(n;q):=\frac1S\sum_{s=1}^S\mathbf 1\bigl\{\widehat a_\tau(n;\sigma_s)=a^*(q)\bigr\},
\label{eq:Vhat-oracle}
\end{equation}
for every $\tau\in\mathcal{T}$ and $n\le m$. The cost MGF is estimated by its empirical mean over the pool,
\begin{equation}
\widehat M(q):=\frac1m\sum_{i=1}^m e^{\gamma\ell_i}.
\label{eq:Mhat-oracle}
\end{equation}
At a fixed price $\lambda\in \Lambda$, PRICE-oracle substitutes these estimates into the per-query problem \eqref{eq:decouple} and selects
\begin{equation}
\bigl(\widehat\tau_\lambda(q),\widehat n_\lambda(q)\bigr)\in\arg\max_{\tau\in \mathcal{T},\ n\le m}\bigl\{\widehat V_\tau(n;q)-\lambda\,\widehat M(q)^{\,n}\bigr\}.
\label{eq:oracle-commit}
\end{equation}

For a prespecified budget level $b$, Proposition~\ref{prop:pareto-lagrangian-ad} shows that there is a corresponding supporting price $\lambda^*_b$. Next, we describe how to find its empirical counterpart $\widehat\lambda_b$ on the grid $\Lambda$. Note that at each trial price $\lambda$, \eqref{eq:oracle-commit} selects a count $\widehat{n}_\lambda(q_i)$ for each query $q_i$. For each ordering $\sigma_s$ of the query's pool, we sum the token costs of the first $\widehat{n}_\lambda(q_i)$ rollouts and denote this total token cost by $\widehat{c}_\lambda(q_i; \sigma_s)$. Aggregating over the $Q$ queries and the $S$ orderings as in \eqref{eq:token budget}, we define the realized entropic-risk token cost $\widehat{C}(\lambda)$ and select the smallest grid price that meets the budget level $b$,
\begin{equation}
\widehat C(\lambda):=\frac1\gamma\log\!\left(\frac1{QS}\sum_{i=1}^Q\sum_{s=1}^S e^{\gamma \widehat{c}_{\lambda}(q_i;\sigma_s)}\right),
\qquad
\widehat\lambda_b:=\min\bigl\{\lambda\in\Lambda:\widehat C(\lambda)\le b\bigr\}.
\label{eq:budget-price-search}
\end{equation}
Here, we consider that the price grid $\Lambda$ is wide enough that its largest price meets the budget.

We use bisection search to find $\widehat\lambda_b$, because $\widehat{C}(\lambda)$ is non-increasing in $\lambda$. Specifically, fix a query $q$, and let $(\tau,n)$ and $(\tau',n')$ be its selected pairs at two prices $\lambda<\lambda'$. By \eqref{eq:oracle-commit}, it holds that
\[
\begin{aligned}
    \widehat{V}_{\tau}(n;q) - \lambda\, \widehat{M}(q)^{n}&\geq \widehat{V}_{\tau'}(n';q) - \lambda\, \widehat{M}(q)^{n'},\\
    \widehat{V}_{\tau'}(n';q) - \lambda' \widehat{M}(q)^{n'}&\geq \widehat{V}_{\tau}(n;q) - \lambda' \widehat{M}(q)^{n}.
\end{aligned}
\]
Adding these two inequalities cancels the accuracy terms and yields
\[
(\lambda' -\lambda) \bigl(\widehat{M}(q)^{n'} - \widehat{M}(q)^{n} \bigr)\leq 0.
\]
Since rollout lengths are positive, we have $\widehat{M}(q)>1$, and hence $n'\leq n$ whenever $\lambda < \lambda'$. Consequently, the selected rollout count $\widehat{n}_\lambda(q_i)$ is non-increasing in $\lambda$ for each $q_i$. On a fixed ordering, a shorter prefix spends no more tokens, so every $\widehat{c}_\lambda(q_i;\sigma_s)$, and therefore $\widehat{C}(\lambda)$, is non-increasing in $\lambda$.

After $\widehat\lambda_b$ is selected, PRICE-oracle commits the pair in \eqref{eq:oracle-commit} at this price and returns the corresponding vote, as summarized in Algorithm~\ref{alg:oracle-main}.

\begin{algorithm}[!ht]
\caption{PRICE-oracle}
\label{alg:oracle-main}
\begin{algorithmic}[1]
\REQUIRE queries $q_1,\ldots,q_Q$ with their rollout pools and correct answers; budget $b$; risk $\gamma$; grids $\mathcal T$ and $\Lambda$
\STATE \algcomment{Phase 1: estimation of the primitives and bisection search of $\widehat\lambda_b$}
\FOR{each query $q$}
  \STATE Estimate $\widehat V_\tau(n;q)$ and $\widehat M(q)$ using \eqref{eq:Vhat-oracle} and \eqref{eq:Mhat-oracle}
\ENDFOR
\STATE Bisection search for $\widehat\lambda_b$ using \eqref{eq:budget-price-search}
\STATE \algcomment{Phase 2: commit}
\FOR{each query $q$}
  \STATE Commit the pair in \eqref{eq:oracle-commit} at $\lambda=\widehat\lambda_b$ and return the corresponding vote
\ENDFOR
\end{algorithmic}
\end{algorithm}

Given a specified budget level $b$, Algorithm~\ref{alg:oracle-main} yields an estimate of the point on the Pareto frontier $\cP^\ad$ associated with $b$. And the entire frontier is traced by varying the budget level $b$. By the Lagrangian form in Proposition~\ref{prop:pareto-lagrangian-ad}, each budget $b$ corresponds to a supporting price $\lambda_b^*$, so sweeping the budget is equivalent to sweeping the price $\lambda$. Therefore, to display the entire Pareto frontier in later \S\ref{sec:experiments}, we directly sweep $\lambda\in \Lambda$ for Algorithm \ref{alg:oracle-main}. 

We emphasize that PRICE-oracle uses each query's own rollouts to estimate its accuracy curves and cost MGF, which is not implementable for a new query. However, it can be interpreted as follows. When the primitives are given on the queries' own labeled rollouts, it tells us how much gain the optimal adaptive policy can offer over the baseline methods; see \S\ref{sec:exp-oracle}.

\subsection{PRICE-deployed}
\label{sec:price-deployed}
\label{sec:deploy-calib}
\label{sec:deploy-rule}

In the deployed setting, we have neither a rollout pool nor the correct answer of a new query. We thus predict its accuracy curves and cost MGF from previously observed queries. Specifically, we construct a labeled calibration corpus and compute both primitives for each calibration query by \eqref{eq:Vhat-oracle} and \eqref{eq:Mhat-oracle}. We split the corpus into fitting queries, on which we fit two predictors, and held-out queries, which are reserved for the price search below. The first predicts the accuracy curves across temperatures and rollout counts using the query embedding and label-free statistics from the rollouts generated so far, including answer agreement, score distributions, and rollout lengths. The second predicts the cost MGF from the query embedding and updates this prediction using the observed rollout lengths. As new rollouts arrive, both predictions are refreshed, allowing the estimates to improve online. With a slight abuse of notation, we keep writing $\widehat V_\tau(n;q)$ and $\widehat M(q)$ for the current predictions. Appendix~\ref{app:deploy-calib} details the calibration corpus and fitting procedure.

Another major difference from PRICE-oracle is in how the rollout count is chosen. Instead of committing the count that maximizes the net value in \eqref{eq:oracle-commit}, PRICE-deployed uses a sequential stopping rule. After each rollout $n$, it evaluates the predicted accuracy at the best temperature,
$\widehat V^\star(n';q)=\max_{\tau\in\mathcal{T}}\widehat V_\tau(n';q)$, at the current count and the next few counts $n'>n$, and records the accumulated token cost $L_n=\sum_{i\le n}\ell_i$. At a price $\lambda$, it stops when the largest predicted average accuracy gain over the next $w$ rollouts no longer exceeds the priced marginal cost of another rollout,
\begin{equation}
\max_{1\le j\le w}\ \frac{\widehat V^\star(n{+}j;q)-\widehat V^\star(n;q)}{j}\ \le\ \lambda\,e^{\gamma L_n}\bigl(\widehat M(q)-1\bigr).
    \label{eq:deployed-stop}
\end{equation}
On the right-hand side, one more rollout is predicted to raise the MGF cost from $e^{\gamma L_n}$ to $e^{\gamma L_n}\widehat M(q)$. 
The look-ahead window $w$ prevents premature stopping when the next rollout alone offers little gain but several additional rollouts may offer more. We use $w=4$ in our experiments. After stopping, PRICE-deployed aggregates the $n$ observed rollouts using the estimated best temperature $\widehat\tau(q)\in\arg\max_{\tau\in\mathcal{T}}\widehat V_\tau(n;q)$.

We adopt the sequential stopping rule rather than the net value maximization in \eqref{eq:oracle-commit} for three reasons. First, the accuracy curve estimates improve as more rollouts are observed, so deciding after each rollout uses a better estimate than deciding once at the start. Second, $L_n$ records the tokens already consumed, allowing the rule to stop a query whose rollouts have already run long. Third, the deployed adaptive-count baselines also use sequential stopping, so the comparison in \S\ref{sec:exp-deployed} places all methods under the same decision protocol. This sequential heuristic differs from the adaptive policies analyzed in \S\ref{sec:pareto}, which commit to the rollout count and temperature before generating any rollouts. Therefore, the theoretical guarantees for the committed policies do not directly apply to PRICE-deployed. We evaluate its performance empirically in \S\ref{sec:exp-deployed}, and leave a formal analysis of its sequential behavior to future work.

Given a specified budget level $b$, it remains to find the estimate of its corresponding supporting price $\lambda^*_b$. We initialize the price with $\widehat\lambda_b$, found by the same bisection search as in Algorithm~\ref{alg:oracle-main}, now run on the held-out calibration queries. We then update the price across the online query stream. Specifically, let $q_t$ be the $t$-th arriving query and $\lambda_t$ its price, initialized at $\lambda_1=\widehat\lambda_b$. This price stays fixed throughout the query's rollouts. After the query finishes with total token cost $L^{(t)}$, we update the price using a positive step size $\eta_t$ via stochastic gradient ascent,
\begin{equation}
\lambda_{t+1}=\lambda_t\exp\!\left\{\eta_t\left[e^{\gamma(L^{(t)}-b)}-1\right]\right\}.
\label{eq:online-price-update}
\end{equation}
The term in square brackets is the realized MGF cost divided by its target $e^{\gamma b}$, minus one. Thus overspending raises the price for subsequent queries, while underspending lowers it. Algorithm~\ref{alg:policy} combines the calibration, sequential stopping, and online price update.

As with PRICE-oracle, Algorithm~\ref{alg:policy} gives the adaptive policy at one specified token budget level $b$. To display the frontier across budget levels, it suffices to sweep each price $\lambda\in \Lambda$, and we present the resulting frontier in \S\ref{sec:exp-deployed}. Appendix~\ref{app:exp-prospective} further examines how closely a price calibrated in advance on held-out queries meets the requested budget for the new incoming queries.

\begin{algorithm}[t]
\caption{PRICE-deployed}
\label{alg:policy}
\begin{algorithmic}[1]
\REQUIRE labeled calibration corpus with pooled rollouts, split into fitting and held-out queries; budget $b$; risk $\gamma$; grids $\mathcal T$ and $\Lambda$; window $w$; step sizes $\eta_t$; query stream $q_1,q_2,\ldots$
\STATE \algcomment{Phase 1: calibration and bisection search of $\widehat\lambda_b$}
\STATE Fit the accuracy and cost predictors on the fitting queries, using targets from \eqref{eq:Vhat-oracle} and \eqref{eq:Mhat-oracle}
\STATE Bisection search for $\widehat\lambda_b\in \Lambda$ using \eqref{eq:budget-price-search} on the held-out calibration queries
\STATE Initialize $\lambda_1\gets\widehat\lambda_b$
\STATE \algcomment{Phase 2: sequential rollouts and online price updates}
\FOR{$t=1,2,\ldots$}
  \STATE Set $q\gets q_t$, $\lambda\gets\lambda_t$, and $L_0\gets0$
  \FOR{$n=1,2,\ldots$}
    \STATE Draw rollout $(\ell_n,\phi_n,a_n)$; set $L_n\gets L_{n-1}+\ell_n$
    \STATE Obtain the current predictions $\widehat V_\tau(k;q)$, for $\tau\in \mathcal{T}$ and $n\leq k\leq n+w$, and $\widehat M(q)$
    \STATE \textbf{Break} if \eqref{eq:deployed-stop} holds
  \ENDFOR
  \STATE \algcomment{Commit}
  \STATE Select $\widehat\tau(q)\in\arg\max_{\tau\in\mathcal T}\widehat V_\tau(n;q)$
  \STATE Output the vote over the $n$ observed rollouts at $\widehat{\tau}(q)$
  \STATE \algcomment{Price update}
  \STATE Set $L^{(t)}\gets L_n$ and update $\lambda_{t+1}$ using \eqref{eq:online-price-update}
\ENDFOR
\end{algorithmic}
\end{algorithm}

\section{Experiments}
\label{sec:experiments}
\label{sec:exp-setup}

We evaluate both PRICE-oracle and PRICE-deployed on MATH-500~\citep{hendrycks2021math,lightman2024verify} with two LLM generators, Qwen2.5-1.5B-Instruct and Llama-3.2-3B-Instruct. The vote score $\phi$ is the generator's self-evaluation~\citep{kadavath2022language}, the probability it assigns to the answer being correct, and the vote runs on a grid of $13$ temperatures that includes SC ($\tau=0$) and BoN ($\tau=\infty$). 
The risk parameter is $\gamma=\log(20)/1024\approx2.9\times10^{-3}$ for both generators, which by \eqref{eq:tail} keeps the fraction of queries overspending by more than $1024$ tokens below $5\%$, and a budget $b$ is the realized entropic-risk budget of \eqref{eq:token budget}. Appendix~\ref{app:exps} provides the configurations and additional experimental results, including evaluations with alternative scores.

\subsection{PRICE-oracle: Oracle benchmark for Joint Allocation}
\label{sec:exp-oracle}

\begin{figure}[!ht]
\centering
\includegraphics[width=0.85\textwidth]{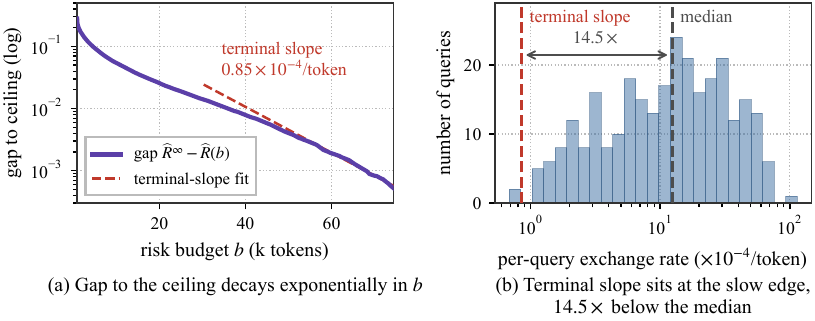}
\caption{The large-budget law against the data (PRICE-oracle, Qwen2.5-1.5B). (a) The gap to the accuracy ceiling decays almost linearly on the log scale when the budget is large, and the red dashed line is the terminal-slope fit over the upper quarter of the budget range. (b) The terminal slope sits at the slow edge of the per-query exchange rates \eqref{eq:exchange-rate} fitted on the solvable queries.}

\label{fig:rate-validation}
\end{figure}

\paragraph{The large-budget law against the data.}
Figure~\ref{fig:rate-validation} examines how the gap to the ceiling closes as the budget $b$ grows on Qwen2.5-1.5B. Recall that Theorem~\ref{thm:pop-pareto-ad} states that at large budgets, the gap closes exponentially with respect to the budget, at the worst-case exchange rate $r^\ad$. The left panel plots the reward gap of PRICE-oracle to its ceiling on a log scale, where it decays almost linearly at large budgets with a terminal slope of $0.85\times10^{-4}$ per risk-adjusted token. The right panel places this slope within the distribution of the per-query exchange rates \eqref{eq:exchange-rate} fitted on the solvable queries. The slope sits at the extreme left edge of the distribution, $14.5\times$ below the median rate. The gap therefore closes at the pace of the slowest solvable queries rather than the typical ones, as Theorem~\ref{thm:pop-pareto-ad} predicts. Llama-3.2-3B replicates the pattern with a terminal slope $17.1\times$ below its median in Appendix~\ref{app:exp-rate-llama}, where we also explain how the rates and the slope are fitted from the finite pools.

\paragraph{Adaptive voting against the best fixed voting rule.}
Table~\ref{tab:oracle-vs-fixed} separates the two decisions, adapting the rollout count and adapting the voting rule. We first measure the benefit of adapting the rollout count with the voting rule held fixed, for SC ($\tau=0$), BoN ($\tau=\infty$) and the \emph{hindsight-best} fixed temperature. The hindsight-best fixed temperature is the single temperature chosen after seeing the results that maximizes accuracy at each budget, so that no fixed voting rule can do better than this row at that budget. As shown by the green numbers in Table~\ref{tab:oracle-vs-fixed}, adapting the count alone improves every voting rule at every budget.

We then compare PRICE-oracle, which further adapts the voting rule, against the hindsight-best fixed rule. PRICE-oracle is above it at every budget on both LLM generators, with the gain highlighted in red colors. This is the gain of adaptive voting rather than fixing one in advance, and it comes on top of the gain from adaptive count alone.

\begin{table}[!ht]
\centering
\resizebox{\textwidth}{!}{%
\setlength{\tabcolsep}{3.5pt}\begin{tabular}{@{}lcccccc@{\hspace{12pt}}cccccc@{}}
\toprule
 & \multicolumn{6}{c}{Qwen2.5-1.5B} & \multicolumn{6}{c}{Llama-3.2-3B} \\
\cmidrule(lr){2-7}\cmidrule(lr){8-13}
Method\hfill budget $b$ $\rightarrow$ & 2k & 5k & 8k & 12k & 20k & 30k & 2k & 5k & 8k & 12k & 20k & 30k \\
\midrule
\multicolumn{13}{@{}l}{\emph{SC ($\tau=0$)}}\\[1pt]
\quad fixed count & 48.4 & 55.8 & 59.6 & 62.6 & 65.3 & 66.6 & 40.9 & 47.4 & 51.7 & 54.5 & 57.3 & 59.0 \\
\quad adaptive count & 56.3 & 61.6 & 64.0 & 65.8 & 67.5 & 68.4 & 49.7 & 54.6 & 57.0 & 58.5 & 60.4 & 61.5 \\[-1.5pt]
 & {\scriptsize\textcolor{deltagood}{(+7.9)}} & {\scriptsize\textcolor{deltagood}{(+5.7)}} & {\scriptsize\textcolor{deltagood}{(+4.4)}} & {\scriptsize\textcolor{deltagood}{(+3.2)}} & {\scriptsize\textcolor{deltagood}{(+2.3)}} & {\scriptsize\textcolor{deltagood}{(+1.7)}} & {\scriptsize\textcolor{deltagood}{(+8.8)}} & {\scriptsize\textcolor{deltagood}{(+7.2)}} & {\scriptsize\textcolor{deltagood}{(+5.4)}} & {\scriptsize\textcolor{deltagood}{(+4.0)}} & {\scriptsize\textcolor{deltagood}{(+3.1)}} & {\scriptsize\textcolor{deltagood}{(+2.5)}} \\
\addlinespace[3pt]
\multicolumn{13}{@{}l}{\emph{BoN ($\tau=\infty$)}}\\[1pt]
\quad fixed count & 49.3 & 48.8 & 45.6 & 41.4 & 35.7 & 31.1 & 40.9 & 42.2 & 39.6 & 36.8 & 33.0 & 29.7 \\
\quad adaptive count & 53.8 & 55.1 & 55.4 & 55.5 & 55.6 & 55.6 & 46.9 & 48.0 & 48.2 & 48.4 & 48.5 & 48.5 \\[-1.5pt]
 & {\scriptsize\textcolor{deltagood}{(+4.5)}} & {\scriptsize\textcolor{deltagood}{(+6.3)}} & {\scriptsize\textcolor{deltagood}{(+9.8)}} & {\scriptsize\textcolor{deltagood}{(+14.1)}} & {\scriptsize\textcolor{deltagood}{(+19.8)}} & {\scriptsize\textcolor{deltagood}{(+24.5)}} & {\scriptsize\textcolor{deltagood}{(+6.0)}} & {\scriptsize\textcolor{deltagood}{(+5.7)}} & {\scriptsize\textcolor{deltagood}{(+8.6)}} & {\scriptsize\textcolor{deltagood}{(+11.6)}} & {\scriptsize\textcolor{deltagood}{(+15.6)}} & {\scriptsize\textcolor{deltagood}{(+18.8)}} \\
\addlinespace[3pt]
\multicolumn{13}{@{}l}{\emph{Best fixed $\tau$ (hindsight)}}\\[1pt]
\quad fixed count & 49.3 & 56.9 & 60.4 & 63.2 & 65.6 & 66.8 & 40.9 & 47.4 & 51.7 & 54.5 & 57.3 & 59.0 \\
\quad adaptive count & 56.9 & 62.2 & 64.5 & 66.2 & 67.8 & 68.5 & 49.8 & 54.6 & 57.0 & 58.5 & 60.4 & 61.5 \\[-1.5pt]
 & {\scriptsize\textcolor{deltagood}{(+7.6)}} & {\scriptsize\textcolor{deltagood}{(+5.3)}} & {\scriptsize\textcolor{deltagood}{(+4.0)}} & {\scriptsize\textcolor{deltagood}{(+3.0)}} & {\scriptsize\textcolor{deltagood}{(+2.2)}} & {\scriptsize\textcolor{deltagood}{(+1.7)}} & {\scriptsize\textcolor{deltagood}{(+8.9)}} & {\scriptsize\textcolor{deltagood}{(+7.2)}} & {\scriptsize\textcolor{deltagood}{(+5.4)}} & {\scriptsize\textcolor{deltagood}{(+4.0)}} & {\scriptsize\textcolor{deltagood}{(+3.1)}} & {\scriptsize\textcolor{deltagood}{(+2.5)}} \\
\midrule
\rowcolor{ourshl} PRICE-oracle & \textbf{58.9} & \textbf{64.8} & \textbf{67.4} & \textbf{69.1} & \textbf{70.9} & \textbf{71.7} & \textbf{51.5} & \textbf{56.6} & \textbf{58.7} & \textbf{60.3} & \textbf{62.3} & \textbf{63.5} \\[-1.5pt]
\rowcolor{ourshl} \quad adaptive count \& vote & {\scriptsize\textcolor{deltaprice}{(+2.0)}} & {\scriptsize\textcolor{deltaprice}{(+2.6)}} & {\scriptsize\textcolor{deltaprice}{(+2.9)}} & {\scriptsize\textcolor{deltaprice}{(+2.9)}} & {\scriptsize\textcolor{deltaprice}{(+3.1)}} & {\scriptsize\textcolor{deltaprice}{(+3.2)}} & {\scriptsize\textcolor{deltaprice}{(+1.7)}} & {\scriptsize\textcolor{deltaprice}{(+2.0)}} & {\scriptsize\textcolor{deltaprice}{(+1.7)}} & {\scriptsize\textcolor{deltaprice}{(+1.8)}} & {\scriptsize\textcolor{deltaprice}{(+1.9)}} & {\scriptsize\textcolor{deltaprice}{(+2.0)}} \\
\bottomrule
\end{tabular}}
\caption{PRICE-oracle against fixed voting rules on MATH-500 (accuracy in \%, at matched realized budget). Green numbers are the gains of the adaptive count over the fixed count with the same voting rule, and red numbers are the gains of PRICE-oracle over the best fixed $\tau$ with adaptive count.}
\label{tab:oracle-vs-fixed}
\end{table}

\subsection{PRICE-deployed against baselines}
\label{sec:exp-deployed}
\label{sec:exp-baselines}
\label{sec:exp-deployed-baselines}

We compare PRICE-deployed against six deployed test-time-compute methods, in two families.
\begin{itemize}[leftmargin=1.5em, topsep=1pt, itemsep=1pt]
    \item \emph{Fixed-count} methods commit a pre-fixed rollout count $n$
    on every query: fixed-$n$ SC, fixed-$n$ BoN, and CISC
    \citep{taubenfeld2025cisc}, a fixed-temperature member of the Boltzmann family of Definition~\ref{def:wmv}.
    \item \emph{Adaptive-count} methods stop sampling per query but pin the
    voting rule: Adaptive-Consistency \citep{aggarwal2023adaptive}, ESC
    \citep{li2024escape}, and DeepConf \citep{fu2025deepconf}.
\end{itemize}

Table~\ref{tab:deployed} reports the accuracy attained at matched token budget, and makes two points.
\begin{enumerate}[leftmargin=1.5em, topsep=1pt, itemsep=1pt]
\item \textbf{PRICE-deployed wins uniformly.} It beats every baseline at every budget on both LLM generators. The baselines themselves are hard to separate, since SC, CISC, ESC and DeepConf track one another to within a few points at matched budgets. 
\item \textbf{The lead widens as the budget shrinks.} PRICE-deployed beats the best baseline by $+6.4$\,pp at $b=3.7$k versus $+0.5$\,pp at $b=32.0$k on Qwen2.5-1.5B, and by $+7.3$\,pp at $b=4.4$k versus $+1.0$\,pp at $b=40.4$k on Llama-3.2-3B. 
\end{enumerate}

\begin{table}[!ht]
\centering
\resizebox{\textwidth}{!}{%
\setlength{\tabcolsep}{3.5pt}\begin{tabular}{@{}lcccccc@{\hspace{12pt}}cccccc@{}}
\toprule
 & \multicolumn{6}{c}{Qwen2.5-1.5B} & \multicolumn{6}{c}{Llama-3.2-3B} \\
\cmidrule(lr){2-7}\cmidrule(lr){8-13}
Method\hfill budget $b$ $\rightarrow$ & 3.7k & 5.3k & 6.7k & 11.6k & 14.5k & 32.0k & 4.4k & 6.2k & 8.1k & 13.8k & 17.4k & 40.4k \\
\midrule
\multicolumn{13}{@{}l}{\emph{Fixed-count}}\\[1pt]
\quad Self-consistency & 54.9 & 58.0 & 59.8 & 63.2 & 64.2 & 67.1 & 47.3 & 49.7 & 51.7 & 55.2 & 56.5 & 59.9 \\
\quad Best-of-$n$ & 49.8 & 48.1 & 46.0 & 41.2 & 38.9 & 30.4 & 42.7 & 41.3 & 39.8 & 35.9 & 33.9 & 27.1 \\
\quad CISC & 54.9 & 55.0 & 59.8 & 62.3 & 64.3 & 66.8 & 47.3 & 47.3 & 51.8 & 54.3 & 56.5 & 59.7 \\
\addlinespace[3pt]
\multicolumn{13}{@{}l}{\emph{Adaptive-count}}\\[1pt]
\quad Adaptive-Consistency & 46.9 & 47.3 & 48.9 & 48.9 & 48.9 & 48.9 & 40.7 & 40.7 & 40.7 & 40.7 & 44.4 & 44.4 \\
\quad ESC & 53.9 & 56.7 & 56.7 & 62.6 & 63.7 & 65.9 & 47.4 & 50.2 & 50.2 & 55.5 & 56.9 & 59.2 \\
\quad DeepConf (offline) & 52.2 & 58.4 & 58.4 & 63.9 & 63.9 & 66.9 & 43.9 & 50.2 & 50.2 & 55.8 & 55.8 & 59.5 \\
\midrule
\rowcolor{ourshl} PRICE-deployed & \textbf{61.3} & \textbf{63.3} & \textbf{64.3} & \textbf{66.2} & \textbf{66.6} & \textbf{67.6} & \textbf{54.6} & \textbf{56.3} & \textbf{57.5} & \textbf{59.2} & \textbf{59.7} & \textbf{61.0} \\[-1.5pt]
\rowcolor{ourshl}  & {\scriptsize\textcolor{deltaprice}{(+6.4)}} & {\scriptsize\textcolor{deltaprice}{(+4.9)}} & {\scriptsize\textcolor{deltaprice}{(+4.5)}} & {\scriptsize\textcolor{deltaprice}{(+2.2)}} & {\scriptsize\textcolor{deltaprice}{(+2.2)}} & {\scriptsize\textcolor{deltaprice}{(+0.5)}} & {\scriptsize\textcolor{deltaprice}{(+7.3)}} & {\scriptsize\textcolor{deltaprice}{(+6.1)}} & {\scriptsize\textcolor{deltaprice}{(+5.7)}} & {\scriptsize\textcolor{deltaprice}{(+3.3)}} & {\scriptsize\textcolor{deltaprice}{(+2.8)}} & {\scriptsize\textcolor{deltaprice}{(+1.0)}} \\
\bottomrule
\end{tabular}}
\caption{Accuracy (\%) at matched realized budget $b$ on MATH-500. The red numbers are PRICE-deployed minus the best baseline in the column.}
\label{tab:deployed}
\end{table}

\begin{figure}[!ht]
\centering
\includegraphics[width=0.9\textwidth]{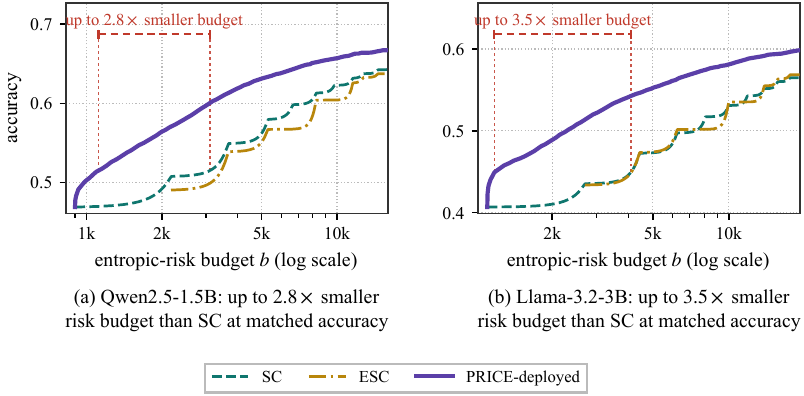}
\caption{The frontier of PRICE-deployed against SC and ESC.  
The red dimension lines mark the accuracy at which the budget saving against SC is largest.}
\label{fig:pareto-deployed}
\end{figure}

Figure~\ref{fig:pareto-deployed} traces the frontier of PRICE-deployed against SC and ESC on the same realized cost axis. The frontier of PRICE-deployed lies above both at every budget on both LLM generators.
At matched accuracy, PRICE-deployed requires a smaller token budget than both baselines, using up to $2.8\times$ and $3.5\times$ fewer tokens against SC on Qwen2.5-1.5B and Llama-3.2-3B, respectively.

\subsection{Where are the token budget used}
\label{sec:exp-mechanism}

\begin{figure}[!ht]
\centering
\includegraphics[width=\textwidth]{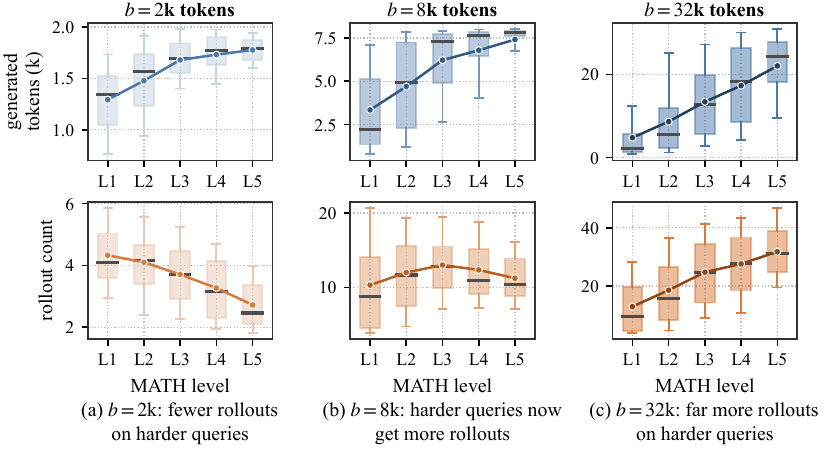}
\caption{Allocation by MATH level of PRICE-deployed (Qwen2.5-1.5B; boxes = IQR with p10--p90 whiskers, dark-gray median, mean dot-line).}
\label{fig:alloc}
\end{figure}

As PRICE-deployed outperforms the baselines, we try to open the blackbox and understand why. MATH-500 is stratified by difficulty into levels 1--5, which lets us investigate how different difficulty levels consume the budget. We fix a small, a medium, and a large budget ($b=2$k, $8$k, and $32$k tokens) and read Figure~\ref{fig:alloc} row by row.

The top row shows the generated tokens per level. At every budget, the token spend rises with difficulty, but the rising speed changes with the budget. When the budget is scarce ($b=2$k), Levels~3 to~5 use almost the same amount of tokens. When the budget is ample ($b=32$k), Level~5 receives $4.6\times$ tokens from Level~1 because the easy queries have already saturated, and the additional budget flows to the harder ones.

The bottom row shows the rollout counts that PRICE picks. At the small budget, the count decreases with the level. This does not contradict the top row, since harder queries typically generate longer rollouts, so fewer rollouts still cost more tokens. When tokens are scarce ($b=2$k), PRICE protects the rollout counts of the easy queries and trims the rollouts of the hard ones, whose draws cost more. As the budget grows to $b=32$k, the hardest level receives about three times the rollouts of the easiest because, with sufficient budget, the harder the query, the more rollouts it needs. Llama-3.2-3B replicates the pattern in Appendix~\ref{app:exp-mech-detail}.

\section{Related Work}
\label{sec:related}

\paragraph{Adaptive rollouts and answer selection.}
Methods of test-time compute involving drawing multiple rollouts are classified by whether they adapt the rollout count. \emph{Fixed-count} methods use a prespecified rollout count across queries and then apply a voting rule to select an answer. For example, self-consistency takes the modal answer \citep{wang2023selfconsistency}, best-of-$n$ returns the highest-scored rollout \citep{cobbe2021gsm8k,kang2025selfcertainty}, and weighted voting aggregates answers using verifier scores or confidence \citep{li2023diverse,lightman2024verify,taubenfeld2025cisc}. Within our Boltzmann vote family indexed by the temperature $\tau$, SC uses $\tau=0$, CISC \citep{taubenfeld2025cisc} uses a fixed finite $\tau$, and BoN corresponds to $\tau=\infty$. Further work studies non-monotone accuracy as the sample count grows and calibrates aggregation weights using generator and verifier signals \citep{chen2024more,kuang2026aggregation}. The latter also considers negative weights, which lie outside our Boltzmann vote family.

\emph{Adaptive-count} methods instead adjust the rollout count for each query, stopping once the vote or its confidence stabilizes, as in Adaptive-Consistency, ESC, and DeepConf \citep{aggarwal2023adaptive,li2024escape,fu2025deepconf}. Related approaches predict whether additional generation is worthwhile or use answer agreement to approximate the infinite-sample majority vote \citep{manvi2024adaptive,komiyama2026infinity}. All these methods use a prespecified aggregation mechanism, whereas PRICE jointly chooses the rollout count and voting rule for each query.

\paragraph{Other LLM test-time compute.}
Apart from the multiple rollout regime this work focuses on, LLM test-time compute can improve accuracy by extending an individual reasoning trajectory or searching over intermediate reasoning states. Chain-of-thought generates intermediate steps before answering, while Tree of Thoughts explores alternative reasoning paths \citep{wei2022chainofthought,yao2023tree}. More recently, s1 uses budget forcing to control how long a model reasons \citep{muennighoff2025s1}. These approaches complement the methods that generate multiple rollouts and then select an answer from them.

\paragraph{Budget-aware constrained formulations.}
Another line of work studies the tradeoff between inference cost and accuracy. Repeated-sampling studies characterize how coverage and selection performance scale with inference compute \citep{brown2024monkeys}. Compute-optimal \citep{snell2024scaling} and learned allocators \citep{damani2025think} select generation strategies or sample counts under a compute budget . Related studies examine compute-optimal combinations of model size and inference strategy \citep{wu2025inference}, or control reasoning length through token budgets \citep{han2025tale}. PETS allocates trajectories to maximize agreement with the infinite-budget majority vote under a rollout-based budget \citep{liu2026pets}. OptPO uses Bayesian sequential testing to stop rollouts and conducts test-time policy optimization \citep{wang2025optpo}. CPO allocates rollout counts under an average-compute constraint via Lagrangian relaxation \citep{zhai2026cpo}. Our focus is the joint optimization of rollout count and a continuously tunable voting rule under an entropic-risk token constraint. More recently, CLEAR \citep{wan2026shadowprice} allocates tokens across queries via a global shadow price over a parametric per-query utility model. Its core allocation variable is a per-query generation-length limit in a single-rollout regime. In contrast, our work focuses on the multiple-rollout regime, where we decide how many rollouts to allocate to each query and how to aggregate the resulting answers across rollouts.

\paragraph{Connections to constrained optimization.}
Deciding how to spend a token budget across queries to maximize accuracy is a resource-allocation problem. A common formulation constrains expected cost \citep{lan2020expectation}, which controls the average token cost but still allows individual queries to overspend tokens severely. Chance constraints instead limit the probability that costs exceed a given threshold \citep{charnes1959chance}. Our entropic-risk budget considers the constraint on the exponential scale, which bounds the probability of large budget overspending \citep{whittle1990risk,follmer2011stochastic}.
To solve the budget constrained problem, we adopt Lagrangian relaxation, which assigns a common shallow price to token usage across queries \citep{boyd2004convex,kelly1998rate}. Each query then independently decides its rollout count and voting rule by trading off expected accuracy against this priced token cost. When queries arrive sequentially, we adopt the standard online allocation method to adjust the shadow price through exponential updates \citep{balseiro2020dual}.

\section{Conclusion}
\label{sec:conclusion}

We cast LLM test-time compute as a constrained policy optimization problem that jointly selects, for each query, the number of rollouts and the voting rule under an entropic-risk token budget. The voting rule determines which queries repeated rollouts can solve, and adapting it across queries enlarges the solvable set. We show that the adaptive frontier dominates the frontier of every fixed voting rule at matched budgets, whereas the frontiers of fixed voting rules can cross. We further establish the large-budget asymptotics of the adaptive frontier. Building on these results, we introduce PRICE, the deployable algorithm that outperforms six deployed baselines at every evaluated budget and matches baseline accuracy with up to $2.8$--$3.5\times$ smaller token budgets.

The gap between this theoretical frontier and deployable baselines points to further opportunities for more efficient LLM test-time compute. The main practical limitation of PRICE is its reliance on estimated reward curves and costs, which currently require a labeled calibration corpus. We may use online algorithms to reduce this calibration burden by refining these estimates as new feedback becomes available, a direction we leave to future work. More broadly, extending this framework to LLM agents offers another promising direction. Their multi-turn trajectories interleave reasoning, tool calls, and environment feedback. Both levers of PRICE remain meaningful in this setting, including how many trajectories to launch and how to aggregate their outcomes. Characterizing the cost–accuracy frontier in such an agentic setting remains an open problem.

\subsection*{Acknowledgment}
The authors extend their gratitude to Bingcong Li from ETH Z\"urich and Jiashuo Jiang from HKUST for their valuable discussions and insights.

\subsection*{AI use statement}

The authors identified and formulated the research problem, developed the core ideas and methodology, established the theoretical framework and mathematical results, devised the main proof strategies, and designed the experiments and evaluation protocol. Generative AI tools were used for auxiliary support, including checking intermediate proof steps, improving the presentation of proofs, assisting with coding, and refining the manuscript for readability.

All AI-assisted outputs were reviewed, verified, and revised by the authors before inclusion in the manuscript. The authors take full responsibility for the theoretical arguments, proofs, experimental results, code, figures, and all other content in the final manuscript.

\newpage

\bibliographystyle{arxiv_iclr_style}
\bibliography{ref}

\newpage
\appendix

\section{Experiment Details}
\label{app:exps}

We distinguish three experimental settings. The deployed comparison evaluates a controller fitted on separate calibration queries. The split-pool oracle estimates each query's primitives on one half of its rollout pool and evaluates the resulting actions on the other half. The in-sample diagnostics estimate and evaluate reward curves on the same pool to illustrate the theoretical mechanisms. These settings use different score fits and cost readouts, specified below.

\subsection{Data, scores and replay}
\label{app:config}
\label{app:exp-replay}

\paragraph{Rollout pools and grading.}
Every experiment replays a fixed pool of 128 rollouts per MATH-500 query, generated once per generator at a sampling temperature $0.8$, top-$p$ $1.0$, and at most 2048 new tokens per rollout. Queries whose reference answer coincides with the abstention cluster are excluded. 
A voted answer is graded correct when it belongs to the verified set of correct answers of the query, so equivalent correct answers are not forced into a single string. Abstentions cast no vote, and a vote with no valid answer is counted as incorrect.

\paragraph{Calibration corpus.}
PRICE-deployed learns from MATH-train queries with 64 rollouts each, split into fit, tune, and audit queries. Repeated question texts stay in the same split, and no question text overlaps MATH-500. Fit queries determine the score CDF, the embedding projection and the predictors, tune queries select hyperparameters, and audit queries determine prospective prices after every other choice is frozen.

\paragraph{Self-evaluation score.}
For each question and extracted candidate answer, the generator is asked whether the answer is correct, and the raw score is the probability it assigns to the True token variants after normalizing over the True and False variants~\citep{kadavath2022language}. The vote uses the rank transform
\[
 \phi(p)=\frac{\sum_{x\in\mathcal P_{\rm fit}}\mathbf 1\{x\le p\}}{|\mathcal P_{\rm fit}|+1},
\]
fit once on the rollouts of the fit queries and applied unchanged everywhere else. In the split-pool oracle of \S\ref{sec:exp-oracle}, the transform is instead fit on the pool half A of each split direction and applied to both halves, so B scores never enter the fit. Llama's deployed scores were recomputed with a pinned implementation of the verification prompt, whereas its oracle experiment uses an earlier score cache, so the oracle and deployed Llama results are not compared with each other.

\paragraph{Voting grids and ties.}
The inverse-temperature grids are
\begin{align*}
 \mathcal T_{\rm Qwen}&=\{0,0.1853,0.3705,0.7411,1.4821,2.5937,3.7053,\\[-2pt]
 &\hspace{2em}5.558,8.1517,11.857,15.4141,21.5279,\infty\},\\
 \mathcal T_{\rm Llama}&=\{0,0.2345,0.469,0.938,1.876,3.283,4.69,\\[-2pt]
 &\hspace{2em}7.035,10.318,15.008,19.5104,27.2489,\infty\},
\end{align*}
coefficients in $e^{\tau\phi}$. Equal vote totals at a finite temperature are broken in favor of the answer holding the highest single score, and equal scores by a fixed enumeration of the answers. The split-pool oracle breaks ties by the enumeration alone. External baselines keep their own conventions.

\paragraph{Replay and budget readouts.}
Each test query is replayed along 64 fixed orderings of its pool. A reported budget is the entropic risk of the realized token sums, $b=\tfrac1\gamma\log\EE[e^{\gamma L}]$, averaged over queries, orderings and any randomization between two policies, and accuracy is averaged the same way. Every method is swept, and its sweep is read at a column budget by mixing the two adjacent policies on the MGF scale $e^{\gamma b}$, so that the mixture spends the budget exactly. Fixed-count methods are read at the count that spends the budget, and the other methods at the best feasible point of their sweep, which can leave budget unused once accuracy saturates. Token counts cover generation only and exclude scoring, embeddings, prediction and calibration.

\subsection{Calibration of PRICE-deployed}
\label{app:deploy}
\label{app:price}
\label{app:deploy-calib}
\label{app:deploy-policy}

The reward-curve predictor outputs the full temperature-by-count array $\widehat V_\tau(m;q)$ for the 13 temperatures and counts $m\le64$. Its inputs are a 32-dimensional projection of the normalized query embedding and label-free statistics of the rollouts drawn so far, namely how much the answers agree, the mean, spread and extremes of the raw self-evaluation scores, the rollout lengths, summaries of the answer favored at each temperature and the current count. The predictor is a ridge regression whose penalty is selected on the tune queries by the error of the predicted curves, and its targets are the reward curves of the calibration queries computed as in Algorithm~\ref{alg:oracle-main}. Predictions are clipped to $[0,1]$. The array is recomputed at counts $1,2,4,8,16,32,48$ and $64$ and reused in between, while the stopping test of Algorithm~\ref{alg:policy} runs at every count.

The cost predictor is a ridge regression of $\log\widehat M(q)$ on the same embedding features. After each rollout it is blended with the empirical MGF of the lengths observed so far, with a weight on the prior that decays as more rollouts arrive. The window of the stopping rule, $w=4$, was selected over $w=1$ by the accuracy of the resulting frontier on the tune queries. The main tables read the price of each column budget retrospectively on the test sweep, and Appendix~\ref{app:exp-prospective} applies prices chosen in advance on the audit queries. No test label enters any of these choices.

\subsection{Baselines and budget matching}
\label{app:exp-baselines-impl}

All six baselines are replayed on the same pools, orderings and horizon with their original voting and stopping conventions. SC and BoN use the same self-evaluation replay as PRICE. CISC weights each rollout by $e^{p/T}$ with the raw self-evaluation probability $p$, and its divisor temperature $T$ is selected on the tune queries from 80 geometrically spaced values by the average accuracy at five and ten rollouts, giving $T=1.12$ for Qwen and $T=0.89$ for Llama. SC sweeps the counts $\{1,2,3,4,5,6,7,8,9,10,12,14,16,19,22,27,32,39,48,56,64\}$, BoN sweeps $\{1,2,4,8,16,32,48,64\}$ and CISC sweeps $\{1,2,3,5,7,10,15,20,30\}$. Adaptive-Consistency uses its beta-stability stopping statistic with thresholds $\{0.5,0.7,0.75,0.8,0.85,0.9,0.95,0.99,0.995,0.999\}$ at a cap of 64 rollouts. ESC stops at the first unanimous window and sweeps the window and the cap, with windows $2$ to $10$ and caps $2$ to $64$. Offline DeepConf keeps its lowest-group, bottom-ten-percent and tail confidence statistics, sweeps the retained fractions $0.1$ and $0.9$ and the counts $\{2,4,8,16,24,32,48,64\}$, and weights the retained answers by confidence.

An operating point of any method records its population accuracy and its realized MGF cost $C=\EE[e^{\gamma L}]$. Reading a sweep at a budget $b$ with $C_0\le e^{\gamma b}\le C_1$ for two adjacent points mixes them with weight
\[
 \theta=\frac{e^{\gamma b}-C_0}{C_1-C_0},\qquad R_b=(1-\theta)R_0+\theta R_1,
\]
where the choice between the two policies is made independently of the query's rollouts. The six column budgets of Table~\ref{tab:deployed} are the realized budgets of SC and BoN at $n=3,4,5,8,10$ and $22$ rollouts, so their entries are exact operating points, and BoN's row follows its decline with $n$ rather than its best count.

\subsection{Split-pool oracle}
\label{app:exp-split-pool}

The oracle experiment of \S\ref{sec:exp-oracle} splits each 128-rollout pool into two disjoint halves A and B, in four random partitions evaluated in both directions. Each half supplies 256 orderings, on which the reward curves at counts $1,\ldots,64$ and all 13 temperatures and the cost MGF are computed as in Algorithm~\ref{alg:oracle-main}. The A primitives determine the actions at $\lambda=0$ and at 16,385 geometrically spaced prices from $10^{-180}$ to $10^{6}$, separately for the joint policy and for each fixed temperature with its own per-query counts. The chosen actions are executed on B, whose labels and token sums give the accuracy and the realized budget of every price. The hindsight-best fixed temperature is read on B at each column budget. The fixed-count SC and BoN rows use one common count for all queries, averaged over the eight split directions, and are read at the column budget by mixing the two adjacent counts.

\begin{figure}[!ht]
\centering
\includegraphics[width=0.96\textwidth]{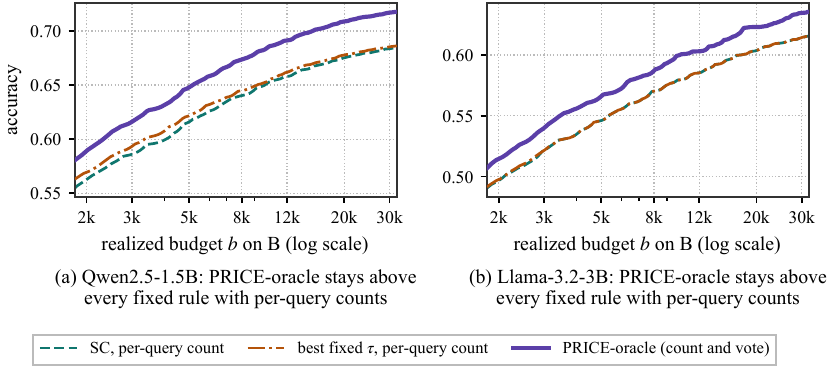}
\caption{Split-pool frontiers of PRICE-oracle with the self-evaluation score ((a) Qwen2.5-1.5B, (b) Llama-3.2-3B). PRICE-oracle, the best global temperature and SC all choose per-query counts from the A primitives and are evaluated with the actual B token sums. The best global temperature is selected at each budget after seeing the results, so the orange curve is an envelope over fixed rules rather than a single policy.}
\label{fig:oracle-split-lambda}
\end{figure}

Figure~\ref{fig:oracle-split-lambda} shows the resulting frontiers.

\subsection{In-sample frontiers of Figure~\ref{fig:frontiers}}
\label{app:exp-protocol}

Figure~\ref{fig:frontiers} uses the in-sample protocol of Algorithm~\ref{alg:oracle-main} on each query's full pool, with the self-evaluation score rank-normalized on that pool. The reward curves at every temperature and count are estimated from random orderings of the pool, the cost of $n$ rollouts is $\widehat M(q)^n$ with $\widehat M(q)$ the mean of $e^{\gamma\ell}$ over the pool, and every frontier is the exact solution of the priced problem on these estimates, swept over the price. The panels show the Level-3 queries of MATH-500, the difficulty band on which the fixed rules separate most. The intermediate fixed temperature is one interior grid value, the same in both panels. A red dot marks a budget at which the lead between two fixed rules swaps. Appendix~\ref{app:exp-crossing-all} repeats the figure on the full population with two further scores.

\subsection{Full-population crossing frontiers}
\label{app:exp-crossing-all}

\begin{figure}[!ht]
\centering
\includegraphics[width=\textwidth]{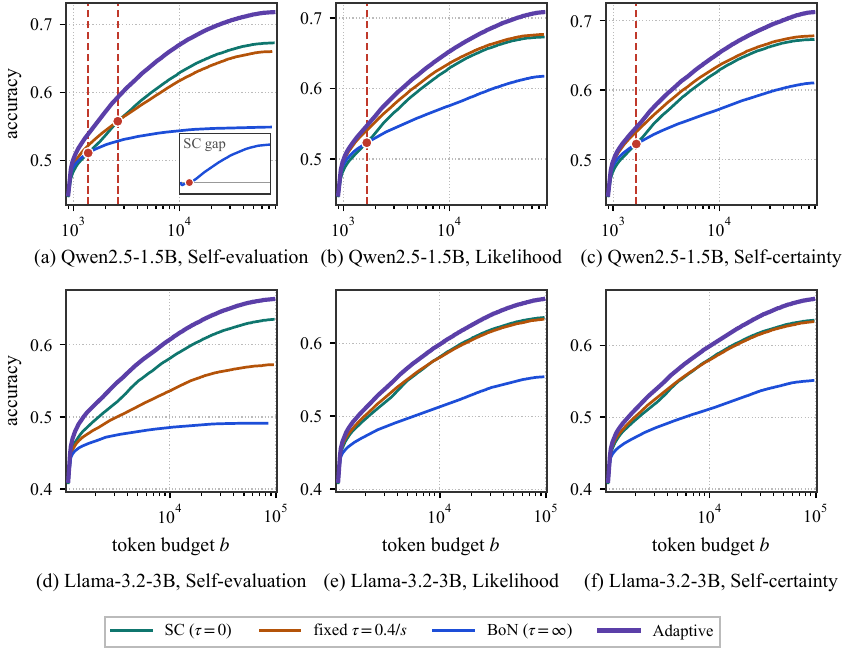}
\caption{Figure~\ref{fig:frontiers} on the full MATH-500 population, with the Likelihood and Self-certainty scores added; panels (a)--(c) Qwen2.5-1.5B, (d)--(f) Llama-3.2-3B. Red dots mark the budgets at which the lead among the fixed rules swaps, and the inset in panel (a) shows the pairwise gap of SC over each competitor crossing zero. On the full Llama-3.2-3B population BoN leads SC only marginally at the smallest budgets, so panels (d)--(f) carry no markers.}
\label{fig:frontiers-all}
\end{figure}

Figure~\ref{fig:frontiers} in the main text shows the Level-3 queries of MATH-500 under the self-evaluation score, the band where the frontiers separate most. Figure~\ref{fig:frontiers-all} repeats it on the full population and the full budget range, adding the Likelihood and Self-certainty scores. The three Qwen2.5-1.5B panels each show a lead swap among the fixed rules (red dots), and where the swap hugs the low-budget edge the inset plots SC's accuracy gap to each competitor, whose sign flip through zero is the crossing. On the full Llama-3.2-3B population, BoN leads SC only at the smallest feasible budgets and by about $0.2$ points, so the bottom row carries no markers, and the Level-3 band of Figure~\ref{fig:frontiers} is where the swap is visible on both generators. In every panel the adaptive frontier stays above all three fixed rules.

\textbf{Temperature grid and $\gamma$.} The temperature grid of this in-sample protocol is expressed in units of a per-generator, per-score spread $s$, so that the pinned intermediate rule $\tau=0.4/s$ sits at the same relative position in every panel. The spreads $s$ and per-generator values $\gamma^{*}$ are estimated on a held-out calibration split of 100 queries, and all frontiers are then replayed on the full 500 queries. The per-generator values are $\gamma^{*}=1.5\times10^{-3}$ for Llama-3.1-8B and $2.9\times10^{-3}$ for Llama-3.2-3B and Qwen2.5-1.5B, and the shared headline value $\gamma=2.9262\times10^{-3}$ is their median. At each price, the replay solves the per-query problem \eqref{eq:oracle-commit} on the finite temperature and count grid by enumeration and commits the resulting pair, as in Algorithm~\ref{alg:oracle-main}. Plotted frontiers are the upper concave hull of $100$ sampled population policies in $B=e^{\gamma b}$.

\subsection{Adaptive voting across scores}
\label{app:exp-grid-robust}

The main text uses the self-evaluation score. To see how the choice of score moves the picture, we repeat the in-sample oracle comparison of Appendix~\ref{app:exp-protocol} with five commonly deployed per-rollout scores on the same rollouts, adding a third generator, Llama-3.1-8B. Self-evaluation~\citep{kadavath2022language} is the probability the generator assigns to its answer being correct when asked, as in the main text. Self-certainty~\citep{kang2025selfcertainty} measures how far the generator's next-token distributions along the rollout are from uniform, averaged over the rollout. Likelihood is the length-normalized log-probability of the rollout under the generator. DeepConf~\citep{fu2025deepconf} is the lowest group confidence, the minimum over sliding windows of the mean token confidence. The Skywork process reward model (PRM)~\citep{skywork2024prm} is a separate model trained to judge reasoning steps, and we use its score for the final step. The first four are self-assessments computed from the generator's own outputs, whereas the PRM queries a second model. Each score is rank-normalized by its empirical CDF over the pool before entering the vote. For every score column we run SC, BoN and the full 13-temperature grid, and report the column's hindsight-best fixed temperature, the single temperature that maximizes accuracy separately at every budget. Skywork PRM is included so that the full score-quality axis is visible, but it stands apart, since its per-rollout scoring cost is a forward pass of a separate model and lies outside the token accounting (Table~\ref{tab:track2}, dagger), which is why the main-text comparison is verifier-free.

\begin{table}[!ht]
\centering
\caption{\textbf{Score-grid robustness readout} (MATH-500; accuracy \% at
budgets $b\in\{2,5,30\}$k; subscripts = difference from the SC anchor).
``Best fixed $\tau$'' is the hindsight oracle chosen per (column, budget).
$^{\dagger}$PRM queries a separate verifier whose scoring cost is outside
the token budget.}
\label{tab:track2}
\resizebox{\textwidth}{!}{%
\begin{tabular}{@{}l*{9}{c}@{}}
\toprule
 & \multicolumn{3}{c}{Qwen2.5-1.5B} & \multicolumn{3}{c}{Llama-3.2-3B} & \multicolumn{3}{c}{Llama-3.1-8B} \\
\cmidrule(lr){2-4}\cmidrule(lr){5-7}\cmidrule(lr){8-10}
Method & $b$=2k & $b$=5k & $b$=30k & $b$=2k & $b$=5k & $b$=30k & $b$=2k & $b$=5k & $b$=30k \\
\midrule
SC ($\tau{=}0$) & 53.7 & 59.6 & 66.3 & 49.6 & 54.9 & 61.8 & 47.8 & 54.0 & 62.3 \\
\midrule
\multicolumn{10}{@{}l}{\emph{Self-evaluation}}\\
BoN ($\tau{=}\infty$) & 52.3\dn{1.4} & 53.8\dn{5.8} & 54.8\dn{11.5} & 46.7\dn{3.0} & 48.0\dn{6.9} & 49.1\dn{12.8} & 45.4\dn{2.4} & 48.1\dn{5.9} & 50.3\dn{12.0} \\
best fixed $\tau$ (hindsight) & 55.5\up{1.8} & 60.6\up{1.0} & 66.5\up{0.3} & 50.1\up{0.5} & 54.9 & 61.8 & 48.7\up{0.9} & 54.8\up{0.9} & 62.5\up{0.2} \\
\rowcolor{ourshl} PRICE-oracle & \textbf{57.2}\up{3.5} & \textbf{63.5}\up{3.9} & \textbf{70.6}\up{4.3} & \textbf{51.8}\up{2.2} & \textbf{57.4}\up{2.5} & \textbf{64.6}\up{2.8} & \textbf{50.2}\up{2.4} & \textbf{57.2}\up{3.3} & \textbf{66.3}\up{4.0} \\
\midrule
\multicolumn{10}{@{}l}{\emph{Self-certainty}}\\
BoN ($\tau{=}\infty$) & 53.0\dn{0.7} & 55.6\dn{4.0} & 59.8\dn{6.5} & 47.2\dn{2.4} & 49.7\dn{5.2} & 53.7\dn{8.1} & 46.5\dn{1.3} & 49.9\dn{4.0} & 54.4\dn{7.9} \\
best fixed $\tau$ (hindsight) & 55.2\up{1.6} & 60.5\up{0.9} & 67.0\up{0.8} & 50.2\up{0.5} & 55.2\up{0.2} & 61.8 & 48.8\up{1.0} & 54.5\up{0.5} & 62.3 \\
\rowcolor{ourshl} PRICE-oracle & \textbf{56.1}\up{2.4} & \textbf{61.9}\up{2.4} & \textbf{69.3}\up{3.1} & \textbf{51.1}\up{1.5} & \textbf{56.7}\up{1.8} & \textbf{64.1}\up{2.3} & \textbf{49.7}\up{1.9} & \textbf{56.0}\up{2.0} & \textbf{64.4}\up{2.1} \\
\midrule
\multicolumn{10}{@{}l}{\emph{Likelihood}}\\
BoN ($\tau{=}\infty$) & 53.0\dn{0.7} & 55.8\dn{3.7} & 60.3\dn{5.9} & 47.3\dn{2.4} & 49.7\dn{5.2} & 53.9\dn{7.9} & 46.4\dn{1.4} & 49.8\dn{4.1} & 54.4\dn{7.9} \\
best fixed $\tau$ (hindsight) & 55.3\up{1.6} & 60.5\up{0.9} & 66.9\up{0.6} & 50.2\up{0.5} & 55.2\up{0.3} & 61.8 & 48.8\up{1.0} & 54.5\up{0.6} & 62.3 \\
\rowcolor{ourshl} PRICE-oracle & \textbf{56.1}\up{2.4} & \textbf{61.9}\up{2.3} & \textbf{69.1}\up{2.9} & \textbf{51.1}\up{1.5} & \textbf{56.6}\up{1.7} & \textbf{63.8}\up{2.0} & \textbf{49.7}\up{1.9} & \textbf{55.9}\up{1.9} & \textbf{64.2}\up{1.9} \\
\midrule
\multicolumn{10}{@{}l}{\emph{DeepConf}}\\
BoN ($\tau{=}\infty$) & 53.0\dn{0.7} & 55.8\dn{3.8} & 60.4\dn{5.9} & 48.0\dn{1.7} & 50.8\dn{4.1} & 55.5\dn{6.3} & 47.1\dn{0.7} & 50.8\dn{3.2} & 56.4\dn{5.9} \\
best fixed $\tau$ (hindsight) & 55.2\up{1.5} & 60.4\up{0.8} & 66.6\up{0.4} & 50.4\up{0.8} & 55.4\up{0.5} & 61.8 & 49.0\up{1.2} & 54.6\up{0.7} & 62.3 \\
\rowcolor{ourshl} PRICE-oracle & \textbf{56.0}\up{2.4} & \textbf{61.8}\up{2.2} & \textbf{68.9}\up{2.7} & \textbf{51.3}\up{1.7} & \textbf{56.8}\up{1.9} & \textbf{63.8}\up{2.0} & \textbf{49.8}\up{2.1} & \textbf{55.9}\up{1.9} & \textbf{64.3}\up{2.1} \\
\midrule
\multicolumn{10}{@{}l}{\emph{Skywork PRM$^{\dagger}$}}\\
BoN ($\tau{=}\infty$) & 60.8\up{7.1} & 67.3\up{7.7} & 74.3\up{8.0} & 55.4\up{5.7} & 61.6\up{6.6} & 68.9\up{7.0} & 53.0\up{5.2} & 59.6\up{5.7} & 67.1\up{4.8} \\
best fixed $\tau$ (hindsight) & 60.8\up{7.1} & 67.5\up{7.9} & 74.8\up{8.5} & 55.4\up{5.7} & 61.6\up{6.7} & 69.1\up{7.2} & 53.0\up{5.2} & 59.8\up{5.8} & 67.9\up{5.6} \\
\rowcolor{ourshl} PRICE-oracle & \textbf{61.1}\up{7.4} & \textbf{68.3}\up{8.7} & \textbf{76.7}\up{10.5} & \textbf{55.8}\up{6.2} & \textbf{62.8}\up{7.8} & \textbf{72.0}\up{10.2} & \textbf{53.5}\up{5.8} & \textbf{61.1}\up{7.1} & \textbf{70.6}\up{8.3} \\
\bottomrule
\end{tabular}
}
\end{table}

In Table~\ref{tab:track2}, adaptive voting is the best rule in every cell. Over all $45$ (generator, score, budget) cells it beats the SC anchor and the hindsight-best fixed temperature. Fixed score-based rules fall below SC exactly on the weaker scores, where the value of adapting the rule is largest, and the gap contracts as the score becomes more informative.

\subsection{The realized cost tail under different risk parameters}
\label{app:exp-tail}

\begin{figure}[!ht]
\centering
\includegraphics[width=\textwidth]{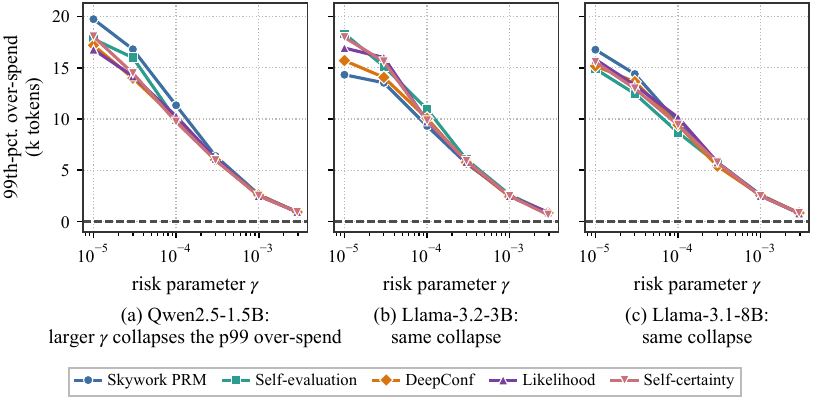}
\caption{\textbf{Empirical overspend relative to the risk budget} ((a) Qwen2.5-1.5B, (b) Llama-3.2-3B, (c) Llama-3.1-8B; shared $y$ range): p99 over-spend beyond $b$ vs.\ $\gamma$ at matched
work ($\bar n\approx 8$ per $\gamma$), five scores. $99\%$ of queries
spend at most $b$ plus the value shown; the dashed gray line marks zero over-spend, and the collapse is uniform across
scores and generators.}
\label{fig:tail-all}
\end{figure}

Figure~\ref{fig:tail-all} shows how the risk parameter shapes the realized cost tail of PRICE-oracle under the in-sample protocol of Appendix~\ref{app:exp-protocol}. Sweeping
$\gamma\in\{10^{-5},\,\allowbreak 3{\times}10^{-5},\,\allowbreak 10^{-4},\,\allowbreak 3{\times}10^{-4},\,\allowbreak 10^{-3},\,\allowbreak 2.9{\times}10^{-3}\}$ at matched work ($\bar n\approx8$ at every $\gamma$, using at each $\gamma$ the policy whose mean count is closest to $8$), it reports the 99th-percentile over-spend: the smallest $t$ such
that $99\%$ of queries cost at most $b+t$ tokens.
\textbf{Raising $\gamma$ collapses this over-spend from $14$--$20$k
tokens to under $1$k on every generator and score, while the mean cost stays
essentially flat} ($4{,}647\to4{,}258$ tokens on Qwen--PRM). At the largest swept $\gamma$, the value used in the main text, fewer than $1\%$ of replayed costs exceed their risk budget by $1024$ tokens. Accuracy is not held fixed across $\gamma$ in this sweep, and the over-spend is measured relative to $b_\gamma$, which itself grows with $\gamma$.

\subsection{The large-budget law on Llama-3.2-3B and horizon sensitivity}
\label{app:exp-rate-llama}

\paragraph{Population gap.}
For the rate diagnostic of Figure~\ref{fig:rate-validation} we rebuild the reward curves of every query with the deployed self-evaluation scores from 512 orderings of its pool, truncated to $n\le64$, and solve the priced problem exactly over all counts and temperatures at 400 log-prices. The budget axis is $\tfrac1\gamma\log\EE_q[\widehat M(q)^{n_q}]$ for the chosen counts $n_q$, with $\widehat M(q)$ the mean of $e^{\gamma\ell}$ over all 128 lengths of the query's pool, as in Algorithm~\ref{alg:oracle-main}. The population gap is the distance to the finite-horizon ceiling $\EE_q\max_{n\le N,\tau}\widehat V_\tau(n;q)$, retained where it exceeds $5\times10^{-4}$, and the terminal slope is fitted to the log gap over the upper quarter of the retained budget range. The fits use 73 points at $56$k--$74$k tokens on Qwen and 94 points at $74$k--$97$k on Llama, with $R^2=0.993$ on both.

\begin{figure}[!ht]
\centering
\includegraphics[width=0.85\textwidth]{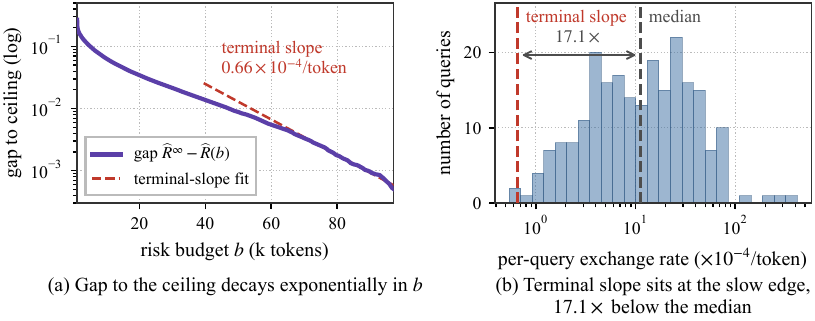}
\caption{The large-budget law against the data on Llama-3.2-3B, with the protocol of Figure~\ref{fig:rate-validation}. The terminal slope is $0.66\times10^{-4}$ per risk-adjusted token, $17.1\times$ below the median of the fitted exchange rates.}
\label{fig:rate-validation-llama}
\end{figure}

\paragraph{Per-query exchange rates.}
A query enters the solvable set when some temperature reaches $\widehat V_\tau(N;q)\ge0.999$. At each such temperature we fit $\log(1-\widehat V_\tau(n;q))$ against $n$ over the counts with positive empirical error, requiring at least three of them, take the steepest fitted decay, and divide it by $\log\widehat M(q)/\gamma$ to obtain the exchange rate \eqref{eq:exchange-rate}. On Llama-3.2-3B the terminal slope is $0.66\times10^{-4}$ per risk-adjusted token against a median exchange rate of $11.26\times10^{-4}$, a $17.1\times$ separation at the $0.4$th percentile of the fitted rates (Figure~\ref{fig:rate-validation-llama}). Table~\ref{tab:rate-sens} repeats the fits at horizons $32$ and $48$, where the slope stays at the slow edge of the query rates.

\begin{table}[!ht]
\centering\small
\begin{tabular}{@{}lrrrrrr@{}}
\toprule
Generator & $N$ & proxy & fitted & slope & slowest rate & slope percentile \\
\midrule
Qwen2.5-1.5B & 32 & 271 & 247 & 2.10 & 1.53 & 2.02 \\
 & 48 & 296 & 272 & 1.21 & 1.08 & 0.37 \\
 & 64 & 309 & 285 & 0.85 & 0.81 & 0.70 \\
\midrule
Llama-3.2-3B & 32 & 215 & 179 & 1.66 & 0.64 & 1.12 \\
 & 48 & 248 & 212 & 1.06 & 0.64 & 1.89 \\
 & 64 & 265 & 229 & 0.66 & 0.64 & 0.44 \\
\bottomrule
\end{tabular}
\caption{Horizon sensitivity of the rate diagnostic, with consistency threshold $0.999$. Slope and slowest fitted rate are in units of $10^{-4}$ per risk-adjusted token. The final column is the percentage of fitted query rates at or below the population terminal slope.}
\label{tab:rate-sens}
\end{table}

\subsection{Budget allocation by difficulty on Llama-3.2-3B}
\label{app:exp-mech-detail}

\begin{figure}[!ht]
\centering
\includegraphics[width=0.95\textwidth]{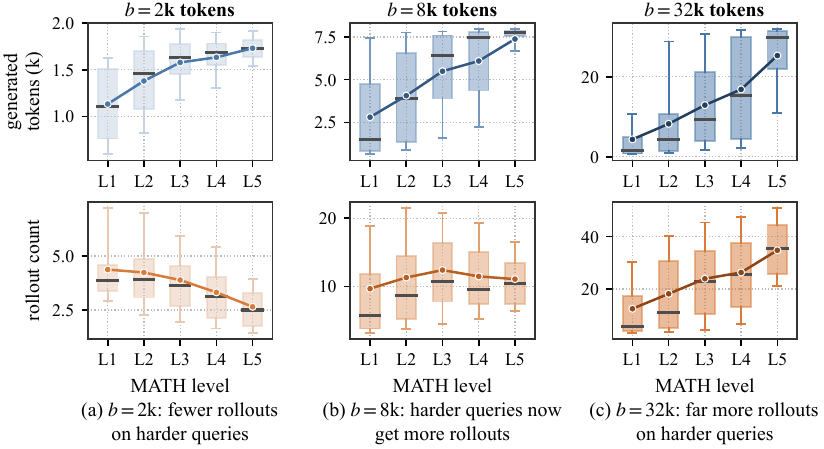}
\caption{Allocation by MATH level on Llama-3.2-3B (PRICE-deployed with the self-evaluation score), with the same budgets and summaries as Figure~\ref{fig:alloc}. Token spending increases with difficulty at every budget, while the rollout count contrast between Level~1 and Level~5 reverses between $2$k and $8$k.}
\label{fig:alloc-llama}
\end{figure}

Figure~\ref{fig:alloc-llama} repeats Figure~\ref{fig:alloc} on Llama-3.2-3B with the same budgets $2$k, $8$k and $32$k, read from the retrospective frontier of PRICE-deployed. Each observation is a query's mean generated tokens or rollout count over its 64 orderings, and the boxes summarize the queries of one MATH level. The difficulty level is never an input of the controller. At the three budgets the population mean generated tokens are 1,651, 6,181 and 15,168 on Qwen and 1,559, 5,664 and 15,673 on Llama. On Llama the Level~1 and Level~5 mean tokens at $32$k are 4,353 and 25,299, a $5.8\times$ ratio, and as on Qwen the hardest level receives fewer rollouts than the easiest at $2$k but more at $8$k and $32$k.

\subsection{Prices chosen in advance}
\label{app:exp-prospective}
\label{app:exp-accounting}
\label{app:exp-tokens}

The main tables read the price of each budget retrospectively on the test sweep, which treats PRICE-deployed like the baselines but leaves open whether a deployer can meet a budget fixed in advance. To test this, we select the two adjacent prices and their mixture weight on the 1,113 audit queries of the calibration corpus, with the controller frozen, and apply them unchanged to MATH-500. Table~\ref{tab:prospective} reports the requested and the achieved risk budgets together with the accuracy. The achieved budget exceeds the request by $0.1$--$0.9\%$ on Qwen and by $0.5$--$3.8\%$ on Llama, and the accuracy is within $0.2$ points of the retrospective readout, so a price calibrated on independent queries transfers with a small overspend.

\begin{table}[!ht]
\centering
\resizebox{0.95\textwidth}{!}{%
\setlength{\tabcolsep}{3.5pt}\begin{tabular}{@{}lcccccc@{\hspace{12pt}}cccccc@{}}
\toprule
 & \multicolumn{6}{c}{Qwen2.5-1.5B} & \multicolumn{6}{c}{Llama-3.2-3B} \\
\cmidrule(lr){2-7}\cmidrule(lr){8-13}
\hfill budget $b$ $\rightarrow$ & 3.7k & 5.3k & 6.7k & 11.6k & 14.5k & 32.0k & 4.4k & 6.2k & 8.1k & 13.8k & 17.4k & 40.4k \\
\midrule
Requested budget (tokens) & 3,680 & 5,291 & 6,658 & 11,553 & 14,516 & 31,983 & 4,426 & 6,235 & 8,072 & 13,784 & 17,426 & 40,399 \\
Achieved budget (tokens) & 3,713 & 5,305 & 6,663 & 11,574 & 14,545 & 32,040 & 4,593 & 6,380 & 8,251 & 13,999 & 17,613 & 40,600 \\
\quad overspend (\%) & +0.9 & +0.3 & +0.1 & +0.2 & +0.2 & +0.2 & +3.8 & +2.3 & +2.2 & +1.6 & +1.1 & +0.5 \\
Accuracy (\%), price chosen in advance & 61.4 & 63.3 & 64.3 & 66.2 & 66.6 & 67.6 & 54.8 & 56.5 & 57.6 & 59.2 & 59.7 & 60.9 \\
Accuracy (\%), price read retrospectively & 61.3 & 63.3 & 64.3 & 66.2 & 66.6 & 67.6 & 54.6 & 56.3 & 57.5 & 59.2 & 59.7 & 61.0 \\
\bottomrule
\end{tabular}}
\caption{Prices chosen in advance. For each budget of Table~\ref{tab:deployed}, the price of PRICE-deployed is selected on the audit queries of the calibration corpus and applied unchanged to MATH-500. The achieved entropic-risk budget overshoots the request by at most $0.9\%$ on Qwen2.5-1.5B and $3.8\%$ on Llama-3.2-3B, and the accuracy matches the retrospective readout of Table~\ref{tab:deployed}.}
\label{tab:prospective}
\end{table}

\section{Proofs}
\label{app:proofs}

\subsection{Preliminaries: weighted voting as competing random walks}
\label{app:prep}

The appendices prove every result of the main text, and they open with this preliminary
section, which develops once the analytic backbone all later proofs share: the Boltzmann
weighted vote reduces to a family of \emph{competing random walks}, one per wrong answer, and
each question the paper asks about the vote becomes a question about those walks at a
progressively finer resolution. \S\ref{app:walk-decomp} records the decomposition, the
equivalence between winning the vote and keeping every walk positive, and an elementary error
floor that needs no asymptotics. \S\ref{app:framework} settles the law-of-large-numbers
regime, where drifts decide the race, and proves the consistency results of
\S\ref{sec:framework}. \S\ref{app:rates} carries out the large-$n$ error analysis: on a
consistent query the error is a lower large deviation of positive-drift walks, with exact
exponential rate given by Cram\'er's theorem and constant-prefactor refinement by the
Bahadur--Rao theorem. \S\ref{app:uniform} makes those estimates uniform in the temperature,
the form the temperature-optimization proofs consume. \S\ref{app:concavity-floor} converts the
rates into the fact about the reward curve $V_\tau(\cdot;q)$ quoted repeatedly
downstream: its constant error floor at inconsistent temperatures.
The remaining subsections are organized by main-text section and consume this toolkit;
Table~\ref{tab:proof-map} records where each main-text result is proved.

\begin{table}[!ht]
\centering
\begin{tabular}{ll}
\toprule
\textbf{Result} & \textbf{Proved in} \\
\midrule
Theorem~\ref{thm:consistency} (consistency criterion) & Appendix~\ref{app:framework} \\
Theorems~\ref{prop:frontiers-cross} and~\ref{thm:dominance} & Appendix~\ref{app:pop-dominance} \\
Proposition~\ref{prop:pareto-lagrangian-ad} (strong duality) & Appendix~\ref{app:duality} \\
Lemma~\ref{lm:attain} (attainment of the per-query maximum) & Appendix~\ref{app:duality} \\
Proposition~\ref{prop:single-temp} (per-query large-budget optimum, stated in the appendix) & Appendix~\ref{sec:choose-eta} \\
Proposition~\ref{prop:asymptotic-policy} (asymptotically optimal policy at large budgets) & Appendix~\ref{app:budget-policy} \\
Theorem~\ref{thm:pop-pareto-ad} (asymptotic frontier) & Appendix~\ref{app:pop-closed-form} \\
\bottomrule
\end{tabular}
\caption{Where each result is proved.}
\label{tab:proof-map}
\end{table}

\paragraph{Formal policy convention.}
Definition~\ref{def:policies} is formalized as follows. A randomized committed policy is a measurable
probability kernel $q\mapsto\mu_q$ on $\Pi^\ad$ (or on $\Pi(\tau)$ for a
fixed-voting policy). Conditional on $q$, the action $(\tau,n)\sim\mu_q$ is
drawn independently of the rollouts; reward and cost average over this
auxiliary draw as well. A point-mass kernel is called \emph{pure} and is
identified with its pair $\pi_q=(\tau(q),n(q))$. In constraints such as
$\pi_q\in\Pi$, the notation means
$\operatorname{supp}(\mu_q)\subseteq\Pi$. Randomization convexifies the
population budget problem, while Lemma~\ref{lm:lagrangian} shows that each
per-query Lagrangian optimizer can be chosen pure.

Two standing conventions are in force throughout the appendices. First, ties at the
weighted-vote argmax \eqref{eq:wmv} are resolved as in Definition~\ref{def:wmv}: at $\tau>0$ by
the fixed deterministic rule (a null event under the regularity below,
Lemma~\ref{lm:attain}), and at $\tau=0$, where count ties have positive probability, first by
the total score $\sum_{i\le n}\phi_i{\bf 1}\{a_i=a\}$ of the tied answers, then by the
deterministic rule. The $\tau=0$ clause is the $\tau\downarrow0$ limit of the vote
($e^{\tau\phi}=1+\tau\phi+O(\tau^2)$, so a small temperature compares counts first and total
scores second); it is what makes $\tau\mapsto V_\tau(n;q)$ continuous at $0$ and hence the
maximum over $\tau$ in \eqref{eq:decouple} attained (Lemma~\ref{lm:attain}). It changes
$V_0(n;q)$ only on count-tie events at finite $n$, which are exponentially rare on any query
where $\tau=0$ is consistent, so the consistency and leading exponential-rate conclusions are unchanged. Finite-budget reward values and frontiers can depend on the tie convention.
Second, the following mild regularity condition holds; it is a modeling condition on the underlying score law. Empirical-CDF scores take finitely many values and need not satisfy it; the finite-grid empirical search attains its maximum without a continuity argument. The only exceptions are the two explicit
counterexample constructions (the instance of Example~\ref{ex:hetero} and the two-query
population built for Theorem~\ref{prop:frontiers-cross}), which use discrete scores and
invoke only estimates that do not require the condition.

We also impose the standard measurability needed for population optimization:
$q\mapsto M(q)$ and $(q,\tau)\mapsto V_\tau(n;q)$ are measurable for every
$n$, and the pointwise suprema below admit measurable $\epsilon$-maximizing
selectors. Under these conditions the displayed expectations are well defined
and the interchange of pointwise optimization and integration in
Proposition~\ref{prop:pareto-lagrangian-ad} is valid. This condition is automatic,
for example, for a standard Borel query space with a measurable rollout kernel
and the Carath\'eodory integrands supplied by Assumption~\ref{ass:score-reg}.

\begin{assume}[Score regularity]
\label{ass:score-reg}
For every $q$ and every $a$ with $p(a\mid q)>0$, the class-conditional score law
$p(\phi\in\cdot\mid a,q)$ is atomless.
\end{assume}

\subsubsection{The pairwise decomposition and the win event}
\label{app:walk-decomp}

Fix a query $q$ with correct answer $a^*=a^*(q)$, and collect the wrong answers the LLM
actually produces,
\[
\cA_q:=\bigl\{a\in\cA:\ a\ne a^*,\ p(a\mid q)>0\bigr\},
\]
the \emph{support competitors}. Whether the vote returns $a^*$ is a pairwise comparison
against each of them, and each comparison is a random walk: for $a\in\cA_q$ and
$\tau\in[0,\tau_{\max}]$, define the per-rollout \textbf{lead increment} and the \textbf{lead
walk}:
\begin{equation}
    \begin{aligned}
        X_i^{(a)}(\tau)&:=e^{\tau\phi_i}\bigl({\bf1}\{a_i=a^*\}-{\bf1}\{a_i=a\}\bigr),
        \\
        S_n^{(a)}(\tau)&:=\sum_{i\le n}X_i^{(a)}(\tau)=W_\tau(a^*,n;q)-W_\tau(a,n;q),
    \end{aligned}
\label{eq:Ya-def}
\end{equation}
the accumulated Boltzmann weight by which $a^*$ leads $a$ after $n$ rollouts. Conditional on
$q$ the increments are i.i.d.\ and bounded, $|X_i^{(a)}(\tau)|\le e^{\tau_{\max}}$. For clarity, we
suppress the dependence of $S_n^{(a)}$ on $\tau$ and $q$, without ambiguity. When $|\cA|=2$ there is a single
walk and the picture is a plain race: the vote returns the correct answer exactly when its
lead is positive. With several competitors the same statement holds walk by walk.

\begin{lm}[Win event]
\label{lm:win-event}
Fix $q$, $\tau\in[0,\tau_{\max}]$, and $n\ge1$. Then
\[
\Bigl\{\min_{a\in\cA_q}S_n^{(a)}>0\Bigr\}\subseteq\bigl\{\hat a_\tau(n;q)=a^*\bigr\},
\qquad
\Bigl\{\min_{a\in\cA_q}S_n^{(a)}<0\Bigr\}\subseteq\bigl\{\hat a_\tau(n;q)\ne a^*\bigr\},
\]
and the error event is sandwiched between the strict and non-strict lead losses:
\begin{equation}
\bigcup_{a\in\cA_q}\bigl\{S_n^{(a)}<0\bigr\}
\ \subseteq\ \bigl\{\hat a_\tau(n;q)\ne a^*\bigr\}
\ \subseteq\ \bigcup_{a\in\cA_q}\bigl\{S_n^{(a)}\le0\bigr\}.
\label{eq:error-events}
\end{equation}
\end{lm}
The proof of this lemma is elementary and omitted; it is a direct consequence of the definitions \eqref{eq:Ya-def}.

\begin{rem}[Ties and leading-rate bounds]
\label{rem:ties}
The two inclusions in \eqref{eq:error-events} differ only on the tie events
$\{S_n^{(a)}=0\}$, which the fixed rule resolves. Throughout the appendices we use
\eqref{eq:error-events} one-sidedly, upper-bounding the error by the non-strict union and
lower-bounding it by the strict one, so every stated bound is valid regardless of the tie
rule. Moreover, ties are quantitatively negligible: for $\tau>0$,
Assumption~\ref{ass:score-reg} makes a tie at equal \emph{positive} weights a null event, so
$\PP(S_n^{(a)}=0)=\bigl(1-p(a^*\mid q)-p(a\mid q)\bigr)^n$, the probability that no rollout
hits $a^*$ or $a$.
\end{rem}

Next, we record an error floor for Boltzmann weighted voting that requires no drift information at all.
If all $n$ rollouts return the same support competitor $a\neq a^*$, every lead $\{X_i^{(a)}(\tau)\}_{i=1}^n$ is non-positive and the vote errs by
Lemma~\ref{lm:win-event}, so whenever $p(a^*\mid q)<1$,
\begin{equation}
    1-V_\tau(n;q) = \PP(\hat a_\tau(n;q)\ne a^*\mid q)
    \ge \PP(a_1=\cdots=a_n=a\mid q) = p(a\mid q)^n \ge p_{\min}^n,
    \label{eq:st-unanimity}
\end{equation}
for every $\tau$ and every $n$, where
\begin{equation*}
p_{\min}:=\min\{p(a'\mid q):\,p(a'\mid q)>0\};
\end{equation*}
we call \eqref{eq:st-unanimity} the \emph{unanimity floor}.

\subsubsection{The long-run regime: consistency}
\label{app:framework}

We use the expected per-rollout Boltzmann weight
$\omega_\tau(a;q)=\EE[\tfrac1n W_\tau(a,n;q)]=p(a\mid q)\,\EE[e^{\tau\phi}\mid a,q]$ of
\eqref{eq:omega} and the identifiability margin $\delta^*_\tau(q)$ of
Definition~\ref{def:margin} in the main text.

On the law-of-large-numbers scale the race is decided by drifts. Taking expectations in
\eqref{eq:Ya-def} and recalling the expected per-rollout weight $\omega_\tau(a;q)$ of
Definition~\ref{def:margin},
\begin{equation}
\EE\bigl[X_1^{(a)}(\tau)\bigm|q\bigr]
=\omega_\tau(a^*;q)-\omega_\tau(a;q)\ge \omega_\tau(a^*;q)-\max_{a'\ne a^*}\omega_\tau(a';q) = \delta^*_\tau(q),
\qquad a\in\cA_q,
\label{eq:drift-neg}
\end{equation}
with equality for any competitor attaining the maximum in Definition~\ref{def:margin}. The
identifiability margin $\delta^*_\tau(q)$ is thus the worst-case drift of the lead walks: it is positive exactly
when every lead drifts upward, for all $a\in\cA_q$. Theorem~\ref{thm:consistency} is the law-of-large-numbers
consequence of this picture.
\begin{thmrestate}
Fix $\tau\in[0,\tau_{\max}]$. For a query $q$, $\widehat a_\tau(n;q)\to a^*(q)$ almost
surely as $n\to\infty$ if and only if $\delta^*_\tau(q)>0$; equivalently,
$\cC(\tau)=\{q:\delta^*_\tau(q)>0\}$.
\end{thmrestate}

\begin{proof}[\pftitle{Proof of Theorem~\ref{thm:consistency}}]
By the strong law of large numbers, simultaneously for the finitely many $a\in\cA_q$,
\[
\tfrac1n S_n^{(a)}\ \xlongrightarrow{a.s.}\ \EE\bigl[X_1^{(a)}(\tau)\bigm|q\bigr].
\]

\emph{Sufficiency.} If $\delta^*_\tau(q)>0$, then by \eqref{eq:drift-neg} every limit is at
least $\delta^*_\tau(q)$, so almost surely
$\min_{a\in\cA_q}S_n^{(a)}\ge n\,\delta^*_\tau(q)/2>0$ for all large $n$, and
Lemma~\ref{lm:win-event} gives $\hat a_\tau(n;q)=a^*$ for all large $n$, that is
$\hat a_\tau(n;q)\to a^*(q)$ a.s.

\emph{Necessity.} Pick a competitor $a^\flat$ attaining the maximum in
Definition~\ref{def:margin}, so that $\tfrac1nS_n^{(a^\flat)}\to\delta^*_\tau(q)$ a.s.\ by
\eqref{eq:drift-neg}. If $\delta^*_\tau(q)<0$ then $S_n^{(a^\flat)}\to-\infty$ a.s., so by
Lemma~\ref{lm:win-event} $\hat a_\tau(n;q)\ne a^*$ for all large $n$ (no uniqueness among
competitors is needed). If $\delta^*_\tau(q)=0$ then
$\omega_\tau(a^*;q)=\omega_\tau(a^\flat;q)>0$, so $p(a^*\mid q)$ and $p(a^\flat\mid q)$ are
both positive and the increment $X_1^{(a^\flat)}(\tau)$ takes a positive and a negative value
with positive probability: $S_n^{(a^\flat)}$ is a non-degenerate centred random walk. By
Chung--Fuchs recurrence $\liminf_nS_n^{(a^\flat)}=-\infty$ a.s., so $S_n^{(a^\flat)}<0$
infinitely often, and on those $n$ Lemma~\ref{lm:win-event} gives $\hat a_\tau(n;q)\ne a^*$;
hence $\hat a_\tau(n;q)\not\to a^*$ a.s.
\end{proof}

\paragraph{Details of Example~\ref{ex:hetero}.}
Set $\tau_{\max}=1$ and let $\cQ$ put mass $\tfrac12$ on each of two queries $q_A,q_B$. On both, the LLM produces only the correct answer $a^*$ and one wrong answer $a$, and the score is deterministic given the answer, $\phi\in\{0.1,0.9\}$.
\begin{itemize}[leftmargin=2em]
\item On $q_A$ the correct answer is a minority with the high score, $p(a^*\mid q_A)=0.4$ with $\phi=0.9$ and $p(a\mid q_A)=0.6$ with $\phi=0.1$, so
$\delta^*_\tau(q_A)=0.4\,e^{0.9\tau}-0.6\,e^{0.1\tau}>0$ if and only if $\tau>\tau_c:=\log(3/2)/0.8\approx0.51$.
\item On $q_B$ the roles are reversed, $p(a^*\mid q_B)=0.6$ with $\phi=0.1$ and $p(a\mid q_B)=0.4$ with $\phi=0.9$, so
$\delta^*_\tau(q_B)=0.6\,e^{0.1\tau}-0.4\,e^{0.9\tau}>0$ if and only if $\tau<\tau_c$.
\end{itemize}
By Theorem~\ref{thm:consistency}, $\cC(\tau)=\{q_A\}$ for $\tau>\tau_c$, $\cC(\tau)=\{q_B\}$ for $\tau<\tau_c$, and $\cC(\tau_c)=\emptyset$. Hence $\sup_\tau\PP_q[\cC(\tau)]=\tfrac12$, while $\Cad$ contains both queries and $\PP_q[\Cad]=1$.

\subsubsection{Large-\texorpdfstring{$n$}{n} error decay: Cram\'er and Bahadur--Rao rates}
\label{app:rates}

On a consistent query every lead drifts upward, so an error at large $n$ is a \emph{lower
large deviation} of positive-drift walks, an exponentially rare event. This subsection fixes
$q$ with $0<p(a^*\mid q)<1$ (if $p(a^*\mid q)=1$ then $V_\tau(\cdot;q)\equiv1$ and there is
nothing to prove) and develops the exact rate. For every $a\in\cA_q$, it satisfies
$p(a\mid q)>0$, so the increment $X_1^{(a)}(\tau)=e^{\tau\phi}\mathbf{1}\{a_i=a^*\}-e^{\tau\phi}\mathbf{1}\{a_i=a\}$ 
takes a positive value ($e^{\tau\phi}\ge1$ on $\{a_i=a^*\}$) and a negative value ($-e^{\tau\phi}\le-1$ on
$\{a_i=a\}$), each with positive probability. Its log-moment-generating function
\[
\Lambda_a(\theta;\tau):=\log\EE\bigl[e^{\theta X_1^{(a)}(\tau)}\bigm|q\bigr]
\]
is everywhere finite (the increments are bounded) and has three standard properties the proofs
use. 
\begin{itemize}[leftmargin=1.8em]
    \item First, it is smooth and convex, with derivatives the tilted mean and variance: writing
$\EE^\theta$ for expectation under the tilted law
$d\PP^\theta/d\PP\propto e^{\theta X_1^{(a)}(\tau)}$,
\begin{equation}
\Lambda_a'(\theta;\tau)=\EE^\theta\bigl[X_1^{(a)}(\tau)\mid q\bigr],
\qquad
\Lambda_a''(\theta;\tau)=\Var^\theta\bigl(X_1^{(a)}(\tau)\mid q\bigr)>0,
\label{eq:lambda-derivs}
\end{equation}
the strict positivity because the increment takes both signs with positive probability, so it
is non-constant under every equivalent tilt; hence $\Lambda_a(\cdot;\tau)$ is strictly convex
and $\Lambda_a'$ strictly increasing. 
    \item Second, its slope at the origin is the drift
\eqref{eq:drift-neg}:
\[
\Lambda_a'(0;\tau) = \EE[X_1^{(a)}(\tau)\mid q].
\]
    \item Third, since $X_1^{(a)}\le-1$ on $\{a_i=a\}$, every $\theta\le0$ has
$\EE[e^{\theta X_1^{(a)}}]\ge p(a\mid q)\,e^{|\theta|}$, so
\begin{equation}
\Lambda_a(\theta;\tau)\ \ge\ \log p(a\mid q)+|\theta|
\qquad\text{for every }\theta\le0,
\label{eq:st-tilt-cap}
\end{equation}
and in particular $\Lambda_a(\theta;\tau)\to+\infty$ as $\theta\to-\infty$.
\end{itemize}

An error is a lower deviation of the lead, so the relevant tilts are non-positive, and the
\textbf{per-competitor rate} is
\begin{equation}
I_a(\tau):=-\inf_{\theta\le0}\Lambda_a(\theta;\tau)\ \in\ [0,\infty),
\label{eq:Ia-pos}
\end{equation}
non-negative because the infimum is at most $\Lambda_a(0;\tau)=0$. The next lemma records when
the rate is positive, where the minimizing tilt sits, and that both vary continuously in the
temperature.

\begin{lm}[Rate--drift dichotomy, tilt cap, and continuity]
\label{lm:rate-dichotomy}
Fix $q$ with $0<p(a^*\mid q)<1$ and $a\in\cA_q$.
\begin{enumerate}[label=\rm(\roman*),leftmargin=2.2em]
\item If $\EE[X_1^{(a)}(\tau)\mid q]>0$, then $\Lambda_a(\cdot;\tau)$ attains its minimum over
$\RR$ at a unique $\theta_a(\tau)\in(-\infty,0)$, characterized by
$\Lambda_a'(\theta_a(\tau);\tau)=0$; the rate is
$I_a(\tau)=-\Lambda_a(\theta_a(\tau);\tau)>0$, and the tilt is capped:
$|\theta_a(\tau)|\le-\log p(a\mid q)\le\theta_+:=-\log p_{\min}$.
\item If $\EE[X_1^{(a)}(\tau)\mid q]\le0$, then $I_a(\tau)=0$.
\item $\tau\mapsto I_a(\tau)$ is continuous on $[0,\tau_{\max}]$.
\end{enumerate}
In particular, $I_a(\tau)>0$ if and only if the lead over $a$ drifts strictly upward.
\end{lm}

\begin{proof}[\pftitle{Proof of Lemma~\ref{lm:rate-dichotomy}}]
\textbf{\emph{Part (i).}} The slope $\Lambda_a'(\cdot;\tau)$ is continuous and strictly increasing with
$\Lambda_a'(0;\tau)=\EE[X_1^{(a)}(\tau)\mid q]>0$, and as $\theta\to-\infty$ the tilted mean tends to
$\essinf X_1^{(a)}\le-1<0$. Rising from a negative limit to a positive value at the origin, it
has a unique zero $\theta_a(\tau)\in(-\infty,0)$, the unique minimizer of
$\Lambda_a(\cdot;\tau)$ over $\RR$ by convexity; since the minimizer is negative, restricting
the infimum in \eqref{eq:Ia-pos} to $\theta\le0$ loses nothing. As $\theta_a(\tau)$ is a
strict minimizer and $\Lambda_a(0;\tau)=0$, the minimum value is strictly negative, so
$I_a(\tau)>0$. For the cap, evaluate \eqref{eq:st-tilt-cap} at $\theta_a(\tau)$:
$\log p(a\mid q)+|\theta_a(\tau)|\le\Lambda_a(\theta_a(\tau);\tau)\le\Lambda_a(0;\tau)=0$.

\textbf{\emph{Part (ii).}} By convexity,
$$\Lambda_a(\theta;\tau)\ge\Lambda_a(0;\tau)+\theta\,\Lambda_a'(0;\tau)=\theta\,\EE[X_1^{(a)}(\tau)\mid q]\ge 0$$ 
for every $\theta\le0$ when the drift is non-positive, so the
infimum in \eqref{eq:Ia-pos} is attained at $\theta=0$ and $I_a(\tau)=0$.

\textbf{\emph{Part (iii).}} For bounded $\phi$ the map $(\theta,\tau)\mapsto\Lambda_a(\theta;\tau)$ is
jointly continuous. By \eqref{eq:st-tilt-cap}, any $\theta<\log p(a\mid q)$ has
$\Lambda_a(\theta;\tau)>0\ge\inf_{\theta'\le0}\Lambda_a(\theta';\tau)$, so for every $\tau$
\[
I_a(\tau)=-\min_{\theta\in[\log p(a\mid q),\,0]}\Lambda_a(\theta;\tau),
\]
a minimum of a jointly continuous function over a fixed compact interval, hence continuous in
$\tau$.
\end{proof}

The slowest competitor sets the rate of the vote. Define
\begin{equation}
I_\tau(q):=\min_{a\in\cA_q}I_a(\tau),
\qquad
a^\circ\in\arg\min_{a\in\cA_q}I_a(\tau),
\label{eq:min-rate}
\end{equation}
fixing any one minimizer as $a^\circ$ if several tie (for a perfect query, $p(a^*\mid q)=1$,
the competitor set is empty and we use the convention $I_\tau(q):=\infty$). By Lemma~\ref{lm:rate-dichotomy} and
\eqref{eq:drift-neg}, $I_\tau(q)>0$ if and only if $\delta^*_\tau(q)>0$, and
$\tau\mapsto I_\tau(q)$ is continuous on $[0,\tau_{\max}]$. When $\delta^*_\tau(q)>0$, write
$\theta^\circ:=\theta_{a^\circ}(\tau)<0$ for the slowest tilt and
\begin{equation}
\sigma_\circ^2:=\Lambda_{a^\circ}''(\theta^\circ;\tau)
=\Var^{\theta^\circ}\bigl(X_1^{(a^\circ)}(\tau)\mid q\bigr)>0
\label{eq:sigma}
\end{equation}
for the tilted variance, positive by \eqref{eq:lambda-derivs}.

Two bounds now read the error \eqref{eq:error-events} off the walks, one in each direction,
and both are quoted throughout the appendices. In one direction, for any $\theta\le0$,
$\{S_n^{(a)}\le0\}\subseteq\{e^{\theta S_n^{(a)}}\ge1\}$, so Markov's inequality and independence give
$\PP(S_n^{(a)}\le0)\le\EE[e^{\theta X_1^{(a)}}]^n=e^{n\Lambda_a(\theta;\tau)}$; minimizing
over $\theta\le0$ and applying the non-strict side of \eqref{eq:error-events} with a union
bound yields the Chernoff bound, valid for every $\tau$ and every $n$:
\begin{equation}
\PP\bigl(S_n^{(a)}\le0\bigr)\ \le\ e^{-nI_a(\tau)}
\qquad\text{and}\qquad
1-V_\tau(n;q)\ \le\ \PP\!\left(\bigcup_{a\in\cA_q}\{S_n^{(a)}\le0\}\right)
\ \le\ |\cA|\,e^{-nI_\tau(q)} .
\label{eq:chernoff-ub}
\end{equation}
In the other direction, an exponential change of measure localizes the slowest walk just below
the origin.

\begin{lm}[Tilted lower bound]
\label{lm:tilted-lb}
Fix $q$ with $0<p(a^*\mid q)<1$ and $\tau\in[0,\tau_{\max}]$ with $\delta^*_\tau(q)>0$. With
$a^\circ,\theta^\circ,\sigma_\circ^2$ as in \eqref{eq:min-rate}--\eqref{eq:sigma} and
$\PP^{\theta^\circ}$ the law tilting each increment $X_1^{(a^\circ)}(\tau)$ of the slowest walk by
$e^{\theta^\circ X_1^{(a^\circ)}(\tau)}$, for every $n\ge1$
\begin{equation}
1-V_\tau(n;q)\ \ge\ \PP\bigl(S_n^{(a^\circ)}<0\bigr)
\ \ge\ e^{-nI_\tau(q)}\,e^{-|\theta^\circ|\sqrt n}\,
\PP^{\theta^\circ}\!\bigl(-\sqrt n\le S_n^{(a^\circ)}<0\bigr),
\label{eq:tilted-lb}
\end{equation}
and under $\PP^{\theta^\circ}$ the increments are i.i.d.\ with mean $0$ and variance
$\sigma_\circ^2$.
\end{lm}

\begin{proof}[\pftitle{Proof of Lemma~\ref{lm:tilted-lb}}]
The first inequality is the strict side of \eqref{eq:error-events}. Under the tilted law the
increments remain i.i.d., with mean $\Lambda_{a^\circ}'(\theta^\circ;\tau)=0$ (the defining
property of the tilt) and variance $\sigma_\circ^2$, by \eqref{eq:lambda-derivs}. Undoing the
tilt via $d\PP/d\PP^{\theta^\circ}
=e^{-\theta^\circ S_n^{(a^\circ)}+n\Lambda_{a^\circ}(\theta^\circ;\tau)}$ and keeping only the
window $\{-\sqrt n\le S_n^{(a^\circ)}<0\}$, on which
$e^{-\theta^\circ S_n^{(a^\circ)}}=e^{|\theta^\circ|S_n^{(a^\circ)}}\ge e^{-|\theta^\circ|\sqrt n}$,
\[
\begin{aligned}
    \PP\bigl(S_n^{(a^\circ)}<0\bigr)
\ &\ge\ \EE^{\theta^\circ}\Bigl[{\bf1}\bigl\{-\sqrt n\le S_n^{(a^\circ)}<0\bigr\}\,
e^{-\theta^\circ S_n^{(a^\circ)}+n\Lambda_{a^\circ}(\theta^\circ;\tau)}\Bigr]\\
\ &\ge\ e^{-nI_\tau(q)}\,e^{-|\theta^\circ|\sqrt n}\,
\PP^{\theta^\circ}\!\bigl(-\sqrt n\le S_n^{(a^\circ)}<0\bigr),
\end{aligned}
\]
using $\Lambda_{a^\circ}(\theta^\circ;\tau)=-I_{a^\circ}(\tau)=-I_\tau(q)$.
\end{proof}

The two bounds already sandwich the error's exponential order; the crude rate below needs
nothing further. The sharp, constant-prefactor form needs the slowest walk to be
non-degenerate, which we isolate now.

\begin{assume}[Unique, non-lattice slowest competitor]
\label{ass:bahadur}
At the pair $(q,\tau)$ the slowest increment $X_1^{(a^\circ)}(\tau)$ is non-lattice, and the
minimum rate \eqref{eq:min-rate} is attained at a single competitor $a^\circ$ (no other
competitor shares the slowest rate $I_\tau(q)$).
\end{assume}

\begin{lm}[Error rate of the vote]
\label{lm:crude-rate}
Fix $q$ with $p(a^*\mid q)<1$ and $\tau\in[0,\tau_{\max}]$ with $\delta^*_\tau(q)>0$.
\begin{enumerate}[label=\rm(\roman*),leftmargin=2.2em]
\item \emph{Crude rate.} $-\tfrac1n\log(1-V_\tau(n;q))\to I_\tau(q)$, equivalently
$1-V_\tau(n;q)=e^{-nI_\tau(q)(1+o(1))}$.
\item \emph{Sharp rate.} If in addition Assumption~\ref{ass:bahadur} holds, then
\begin{equation}
1-V_\tau(n;q)=\frac{c^\circ}{\sqrt n}\,e^{-nI_\tau(q)}\,(1+o(1)),
\qquad
c^\circ:=\frac{1}{|\theta^\circ|\,\sigma_\circ\sqrt{2\pi}}>0 .
\label{eq:sharp-rate}
\end{equation}
\end{enumerate}
\end{lm}

\begin{proof}[\pftitle{Proof of Lemma~\ref{lm:crude-rate}}]
\textbf{\emph{Part (i): crude rate.}} The Chernoff bound \eqref{eq:chernoff-ub} gives
$-\tfrac1n\log(1-V_\tau(n;q))\ge I_\tau(q)-\tfrac1n\log|\cA|$. For the reverse direction, the
tilted walk of Lemma~\ref{lm:tilted-lb} is a mean-zero i.i.d.\ sum with variance
$\sigma_\circ^2$, so the central limit theorem applied to $-S_n^{(a^\circ)}/(\sigma_\circ\sqrt n)$
gives
\[
\PP^{\theta^\circ}\!\bigl(-\sqrt n\le S_n^{(a^\circ)}<0\bigr)
=\PP^{\theta^\circ}\!\bigl(0<-S_n^{(a^\circ)}\le\sqrt n\bigr)
\ \longrightarrow\ \Phi(1/\sigma_\circ)-\Phi(0)\ >\ 0,
\]
so \eqref{eq:tilted-lb} yields
$-\tfrac1n\log(1-V_\tau(n;q))\le I_\tau(q)+|\theta^\circ|\,n^{-1/2}+o(1)$, sandwiching the
rate at $I_\tau(q)$. (This limit is Cram\'er's theorem for the lower tail
\citep{dembo2010ldp}; we keep the self-contained tilting argument because
\S\ref{app:uniform} reuses its constants.)

\medskip
\textbf{\emph{Part (ii): sharp rate.}} The walk $-S_n^{(a^\circ)}$ has i.i.d.\ non-lattice
increments with strictly negative mean, log-MGF $\theta\mapsto\Lambda_{a^\circ}(-\theta;\tau)$
minimized at $|\theta^\circ|>0$ with minimum value $-I_\tau(q)$ and second derivative
$\sigma_\circ^2$ there, so the Bahadur--Rao theorem \citep{bahadur1960,dembo2010ldp} gives
\begin{equation}
\PP\bigl(S_n^{(a^\circ)}\le0\bigr)=\PP\bigl(-S_n^{(a^\circ)}\ge0\bigr)
=\frac{c^\circ}{\sqrt n}\,e^{-nI_\tau(q)}\,(1+o(1)),
\qquad c^\circ=\frac{1}{|\theta^\circ|\,\sigma_\circ\sqrt{2\pi}} .
\label{eq:BR}
\end{equation}
For the upper bound on the error, the non-strict side of \eqref{eq:error-events} and the union
bound isolating the slowest walk give
\[
1-V_\tau(n;q)\ \le\ \PP\bigl(S_n^{(a^\circ)}\le0\bigr)
+\sum_{a\in\cA_q,\,a\ne a^\circ}\PP\bigl(S_n^{(a)}\le0\bigr),
\]
and by the uniqueness clause of Assumption~\ref{ass:bahadur} the second-slowest rate
$I_2:=\min_{a\in\cA_q,\,a\ne a^\circ}I_a(\tau)$ strictly exceeds $I_\tau(q)$ (with
$I_2=\infty$ if $a^\circ$ is the only competitor), so \eqref{eq:chernoff-ub} bounds the sum by
$|\cA|\,e^{-nI_2}=o(n^{-1/2}e^{-nI_\tau(q)})$, negligible against \eqref{eq:BR}. For the lower
bound, the strict side of \eqref{eq:error-events} gives
$1-V_\tau(n;q)\ge\PP(S_n^{(a^\circ)}<0)=\PP(S_n^{(a^\circ)}\le0)-\PP(S_n^{(a^\circ)}=0)$, and
the tie probability is negligible as well: Assumption~\ref{ass:bahadur} rules out the lattice
case $\tau=0$, and for $\tau>0$ Remark~\ref{rem:ties} gives
$\PP(S_n^{(a^\circ)}=0)=(1-p(a^*\mid q)-p(a^\circ\mid q))^n$ (zero if
$p(a^*\mid q)+p(a^\circ\mid q)=1$), while
$\EE[e^{\theta X_1^{(a^\circ)}}]\ge(1-p(a^*\mid q)-p(a^\circ\mid q))+p(a^\circ\mid q)e^{|\theta|}$
for $\theta\le0$ shows
$I_\tau(q)=-\Lambda_{a^\circ}(\theta^\circ;\tau)<-\log(1-p(a^*\mid q)-p(a^\circ\mid q))$, so
the tie term is $o(n^{-1/2}e^{-nI_\tau(q)})$. The error thus matches
$\PP(S_n^{(a^\circ)}\le0)$ to first order on both sides, giving \eqref{eq:sharp-rate}.
\end{proof}

\subsubsection{Uniform bounds in the temperature}
\label{app:uniform}

Optimizing the temperature requires the rate estimates of \S\ref{app:rates} to hold uniformly
in $\tau$, and the obstacle is the constants: the tilt $\theta^\circ$ and the tilted variance
$\sigma_\circ^2$ vary with $\tau$, and near the consistency boundary the rate $I_\tau(q)$
vanishes. The resolution is that the two $\tau$-dependent factors in \eqref{eq:tilted-lb}
admit bounds whose constants depend only on $(p_{\min},\tau_{\max})$: the tilt is capped by
$\theta_+=-\log p_{\min}$ (Lemma~\ref{lm:rate-dichotomy}(i)), and the window probability is
floored as follows.

\begin{lm}[Uniform window floor]
\label{lm:window-floor}
Fix $q$ with $0<p(a^*\mid q)<1$. There are $\kappa_1>0$ and $n_3\in\NN$, depending only on
$(p_{\min},\tau_{\max})$, such that for every $\tau\in[0,\tau_{\max}]$ with
$\delta^*_\tau(q)>0$ and every $n\ge n_3$,
\[
\PP^{\theta^\circ}\!\bigl(-\sqrt n\le S_n^{(a^\circ)}<0\bigr)\ \ge\ \kappa_1 .
\]
\end{lm}

\begin{proof}[\pftitle{Proof of Lemma~\ref{lm:window-floor}}]
Under $\PP^{\theta^\circ}$ the walk has mean zero and increments bounded by $e^{\tau_{\max}}$.
Since $e^{\theta^\circ y}$ is non-increasing in $y$ (as $\theta^\circ<0$), the tilt only
raises the mass of the lower values, so
$\PP^{\theta^\circ}(X_1^{(a^\circ)}\le-1)\ge\PP(X_1^{(a^\circ)}\le-1)=p(a^\circ\mid q)\ge p_{\min}$.
The tilted variance and third absolute moment are therefore pinned to $\tau$-free ranges,
\begin{equation}
\sigma_\circ^2=\EE^{\theta^\circ}\bigl[(X_1^{(a^\circ)})^2 \mid q\bigr]\in[p_{\min},\,e^{2\tau_{\max}}],
\qquad
\EE^{\theta^\circ}\bigl[\bigl|X_1^{(a^\circ)}\bigr|^3 \mid q\bigr]\le e^{3\tau_{\max}} .
\label{eq:st-tilt-moments}
\end{equation}
Writing the window in terms of the negated walk,
$\PP^{\theta^\circ}(-\sqrt n\le S_n^{(a^\circ)}<0)
=\PP^{\theta^\circ}(-S_n^{(a^\circ)}\le\sqrt n)-\PP^{\theta^\circ}(-S_n^{(a^\circ)}\le0)$, and
applying the Berry--Esseen theorem (universal constant $C_0$) to the standardized sum
$-S_n^{(a^\circ)}/(\sigma_\circ\sqrt n)$ at the two endpoints $1/\sigma_\circ$ and $0$, with
$1/\sigma_\circ\ge e^{-\tau_{\max}}$ and \eqref{eq:st-tilt-moments},
\[
\PP^{\theta^\circ}\!\bigl(-\sqrt n\le S_n^{(a^\circ)}<0\bigr)
\ \ge\ \bigl(\Phi(e^{-\tau_{\max}})-\Phi(0)\bigr)-\frac{2C_0\,e^{3\tau_{\max}}}{p_{\min}^{3/2}\sqrt n}
\ \ge\ \kappa_1>0
\]
for all $n\ge n_3$, with $\kappa_1$ and $n_3$ depending only on $(p_{\min},\tau_{\max})$.
\end{proof}

\begin{cor}[Margin-free error floor]
\label{cor:margin-free-floor}
Fix $q$ with $0<p(a^*\mid q)<1$, and let $\theta_+=-\log p_{\min}$, $c_2:=-\log\kappa_1$, and
$n_3$ be as above. Then for every $\tau\in[0,\tau_{\max}]$ with $\delta^*_\tau(q)>0$ and every
$n\ge n_3$,
\begin{equation}
1-V_\tau(n;q)\ \ge\ e^{-nI_\tau(q)-\theta_+\sqrt n-c_2} .
\label{eq:uniform-floor}
\end{equation}
\end{cor}

\begin{proof}[\pftitle{Proof of Corollary~\ref{cor:margin-free-floor}}]
Combine the tilted lower bound \eqref{eq:tilted-lb} with the tilt cap
$|\theta^\circ|\le\theta_+$ of Lemma~\ref{lm:rate-dichotomy}(i) and the window floor of
Lemma~\ref{lm:window-floor}.
\end{proof}

The constants in \eqref{eq:uniform-floor} are free of the consistency margin: the floor holds
right down to the consistency boundary, which is exactly the form the temperature choice in
Appendix~\ref{app:pop-closed-form} requires. Combining it with the Chernoff bound
\eqref{eq:chernoff-ub} gives a two-sided rate estimate, uniform over any closed sub-range of
consistent temperatures.

\begin{lm}[Uniform rate on a closed sub-range]
\label{lm:uniform}
Fix $q$ with $p(a^*\mid q)<1$ and a margin $\delta_0>0$. There are a threshold $n_1(\delta_0)<\infty$ and a
deterministic $\varepsilon_n(\delta_0)\downarrow0$, both independent of
$\tau\in\Theta_{\delta_0}:=\{\tau:\delta^*_\tau(q)\ge\delta_0\}$, with
\[
\Bigl|-\tfrac1n\log\bigl(1-V_\tau(n;q)\bigr)-I_\tau(q)\Bigr|\le\varepsilon_n(\delta_0)
\qquad\text{for all }\tau\in\Theta_{\delta_0},\ n\ge n_1(\delta_0).
\]
\end{lm}

\begin{proof}[\pftitle{Proof of Lemma~\ref{lm:uniform}}]
Every $\tau\in\Theta_{\delta_0}$ is consistent, so both one-sided bounds of this section apply, and their corrections are already
free of $\tau$: the Chernoff bound \eqref{eq:chernoff-ub} gives
$-\tfrac1n\log(1-V_\tau(n;q))\ge I_\tau(q)-\tfrac1n\log|\cA|$, while the margin-free floor
\eqref{eq:uniform-floor} gives
$-\tfrac1n\log(1-V_\tau(n;q))\le I_\tau(q)+\theta_+n^{-1/2}+c_2/n$ for $n\ge n_3$. Take
$n_1(\delta_0):=n_3$ and
$\varepsilon_n(\delta_0):=\theta_+n^{-1/2}+\tfrac1n\bigl(\log|\cA|+c_2\bigr)$, which happen
not to depend on $\delta_0$ at all.
\end{proof}

\subsubsection{The error floor at inconsistent temperatures}
\label{app:concavity-floor}

The rates above yield the fact about the reward curve $V_\tau(\cdot;q)$ that the
budgeted analysis consumes repeatedly, a floor: at an inconsistent temperature
the error never vanishes, however many rollouts are drawn. Beyond its role in the temperature
choice (Appendix~\ref{app:pop-closed-form}), this floor is what caps the ceiling of an
inconsistent temperature in the frontier-crossing construction
(Appendix~\ref{app:pop-dominance}).

\begin{lm}[Error floor at inconsistent temperatures]
\label{lm:inconsistent-floor}
Fix $q$ with $p(a^*\mid q)<1$. There is a constant $\kappa=\kappa(q)>0$, depending only on
$(p_{\min},\tau_{\max})$, such that
\begin{equation}
1-V_\tau(n;q)\ \ge\ \kappa
\qquad\text{for all }n\in\NN\text{ and all }\tau\in[0,\tau_{\max}]\text{ with }\delta^*_\tau(q)\le0 .
\label{eq:st-incons}
\end{equation}
In particular, $\sup_{n}V_\tau(n;q)\le1-\kappa<1$ at every inconsistent temperature.
\end{lm}

\begin{proof}[\pftitle{Proof of Lemma~\ref{lm:inconsistent-floor}}]
The reason is intuitive: if $\tau$ is inconsistent, some support competitor does not trail
$a^*$ in expected weight, so the vote keeps a constant chance of returning it however many
rollouts are drawn. Concretely, $\delta^*_\tau(q)\le0$ yields a competitor $a\in\cA_q$ whose
lead walk has non-positive drift $\mu:=\EE[X_1^{(a)}(\tau)]\le0$ by \eqref{eq:drift-neg},
bounded increments $|X_1^{(a)}|\le e^{\tau_{\max}}$, and second moment
$\EE[(X_1^{(a)})^2]\ge p_{\min}$ (the squared increment is $e^{2\tau\phi}\ge1$ on
$\{a_i=a\}$, an event of probability at least $p_{\min}$). Write $\sigma^2:=\Var(X_1^{(a)})$.

For small $n$, the unanimity floor \eqref{eq:st-unanimity} gives
$1-V_\tau(n;q)\ge p_{\min}^n$. For large $n$ we bound the strict event $\{S_n^{(a)}<0\}$, on
which the vote cannot return $a^*$ by Lemma~\ref{lm:win-event}. Two regimes cover every
$\mu\le0$.
\begin{itemize}[leftmargin=1.8em]
\item \emph{Case 1: $\mu\le-c_1$, where $c_1:=\sqrt{p_{\min}/2}$.} The mean $n\mu$ alone
carries the walk below the origin: the event $\{|S_n^{(a)}-n\mu|<n|\mu|\}$ is contained in
$\{S_n^{(a)}<0\}$, so Chebyshev's inequality, together with
$\sigma^2\le\EE[(X_1^{(a)})^2]\le e^{2\tau_{\max}}$ and $\mu^2\ge c_1^2=p_{\min}/2$, gives
\begin{equation}
\PP\bigl(S_n^{(a)}<0\bigr)\ \ge\ \PP\bigl(|S_n^{(a)}-n\mu|<n|\mu|\bigr)
\ \ge\ 1-\frac{\sigma^2}{n\mu^2}
\ \ge\ 1-\frac{2e^{2\tau_{\max}}}{n\,p_{\min}}
\ \ge\ \tfrac14
\label{eq:st-cheb}
\end{equation}
for $n\ge n_2:=\lceil 8e^{2\tau_{\max}}/(3p_{\min})\rceil$.
\item \emph{Case 2: $-c_1<\mu\le0$.} Here the variance carries a floor,
$\sigma^2=\EE[(X_1^{(a)})^2]-\mu^2\ge p_{\min}-p_{\min}/2=p_{\min}/2$. Standardize the walk as
$Z_n:=(S_n^{(a)}-n\mu)/(\sigma\sqrt n)$ and threshold at $-\sigma\sqrt n$, strictly below the
origin so as to avoid any atom of $S_n^{(a)}$ there, the non-positive drift only helping:
\begin{equation}
\PP\bigl(S_n^{(a)}<0\bigr)\ \ge\ \PP\bigl(S_n^{(a)}<-\sigma\sqrt n\bigr)
\ =\ \PP\Bigl(Z_n<-1-\tfrac{\sqrt n\,\mu}{\sigma}\Bigr)
\ \ge\ \PP(Z_n<-1),
\label{eq:st-standardize}
\end{equation}
the last step because $\mu\le0$. The increments are i.i.d.\ with third absolute moment
$\rho:=\EE|X_1^{(a)}-\mu|^3\le(2e^{\tau_{\max}})^3$, so the Berry--Esseen theorem (universal
constant $C_0$), applied to the standardized sum of the negated increments at the continuity
point $1$, with the variance floor $\sigma^2\ge p_{\min}/2$, gives
\begin{equation}
\PP(Z_n<-1)\ =\ \PP(-Z_n>1)\ \ge\ \bigl(1-\Phi(1)\bigr)-\frac{C_0\rho}{\sigma^3\sqrt n}
\ \ge\ \bigl(1-\Phi(1)\bigr)-\frac{8C_0\,e^{3\tau_{\max}}}{(p_{\min}/2)^{3/2}\sqrt n}
\ \ge\ \tfrac18
\label{eq:st-be}
\end{equation}
for all $n\ge n_2$, enlarging $n_2$ if needed, since $1-\Phi(1)>0.15$ and the correction
vanishes.
\end{itemize}
Both regimes give $\PP(S_n^{(a)}<0)\ge\tfrac18$ for $n\ge n_2$, with $n_2$ depending only on
$(p_{\min},\tau_{\max})$; combined with the unanimity floor \eqref{eq:st-unanimity} for
$n<n_2$, the choice $\kappa:=\min(p_{\min}^{n_2},\tfrac18)$ proves \eqref{eq:st-incons}.
\end{proof}

\subsection{Proofs for \S\ref{sec:dominance}: adaptivity dominates fixed temperatures}
\label{app:pop-dominance}

Throughout the proof appendices we abbreviate the population reward
\eqref{eq:reward} and the population MGF cost \eqref{eq:cost} of a policy
$\pi=(\pi_q)_{q}$ as
\[
R(\pi)\ :=\ \EE_{q\sim\cQ}\bigl[\EE[r^{\pi_q}\mid q]\bigr],
\qquad
C(\pi)\ :=\ \EE_{q\sim\cQ}\bigl[\EE[e^{\gamma\ell^{\pi_q}}\mid q]\bigr],
\]
so that the budget constraint reads $C(\pi)\le B$ with $B=e^{\gamma b}$.
To keep the two budget scales distinct, throughout the proof appendix define
\[
\overline R^\ad(B):=\sup\{R(\pi):C(\pi)\le B,\ \pi_q\in\Pi^\ad\}
=R^\ad(\gamma^{-1}\log B),
\qquad
\overline R(B;\tau):=R(\gamma^{-1}\log B;\tau).
\]

This section proves two complementary facts. The adaptive frontier dominates every fixed-temperature frontier at every budget
(Theorem~\ref{thm:dominance}), while among fixed temperatures there is no dominance at all: any two cross on a suitable population (Theorem~\ref{prop:frontiers-cross}).

\begin{proof}[\pftitle{Proof of Theorem~\ref{thm:dominance}}]

Fix $\tau$ and a feasible budget $B\geq \EE_{q\sim \cQ}\bigl[\EE[e^{\gamma\ell_1(q)}\mid q]\bigr]$. Every population policy $\pi$ with $\pi_q\in \Pi(\tau)$ for all $q$ also satisfies $\pi_q\in \Pi^{\ad}$, because $\Pi(\tau)\subseteq \Pi^{\ad}$ by definition. Hence the feasible set defining $\overline R(B;\tau)$,
\[
\left\{\pi: \;C(\pi)\leq B, \pi_q\in \Pi(\tau)\right\}\subseteq \left\{\pi:\; C(\pi)\leq B, \pi_q\in \Pi^{\ad}\right\},
\]
is a subset of the one defining $\overline R^{\ad}(B)$. Therefore, $\overline R^{\ad}(B)\geq \overline R(B;\tau)$, for every
$\tau\in[0,\tau_{\max}]$.
\end{proof}

\begin{proof}[\pftitle{Proof of Theorem~\ref{prop:frontiers-cross}}]

\noindent\textbf{\textit{Idea.}} Relabel the temperatures so that $\tau_1<\tau_2$. We construct two query types. Both temperatures are consistent on $q_A$, but the error decays faster at $\tau_1$. Only $\tau_2$ is consistent on $q_B$. Giving $q_A$ most of the population mass makes $\tau_1$ preferable at an intermediate budget; at sufficiently large budgets, the additional coverage of $q_B$ makes $\tau_2$ preferable. We prove that
\begin{itemize}[leftmargin=2em]
    \item At a large budget, the rescue tips the population toward $\tau_2$;
    \item At a smaller, finite budget, the advantage on $q_A$ outweighs the loss on $q_B$.
\end{itemize}

\noindent\textbf{\textit{Construction.}} We set $\tau_c:=\tfrac12(\tau_1+\tau_2)$, so $\tau_1<\tau_c<\tau_2$.
Let the query distribution $\cQ$ place mass $1-\varepsilon$ on a bulk query $q_A$ and mass $\varepsilon$ on a rescue query $q_B$, with $\varepsilon\in (0,1)$ to be fixed later. There are two answers $\cA=\{a^*, a\}$, and every rollout has the same deterministic length $\ell$, so the per-rollout cost MGF is a common constant $M:= e^{\gamma \ell}>1$ for both queries; the uniform policy drawing $n$ rollouts on every query has cost $B=M^n$. The score is two-valued, $\phi\in \{0,1\}$. Specifically, the distributions of bulk query $q_A$ and rescue query $q_B$ are constructed as follows:
\begin{itemize}[leftmargin=2em]
\item \emph{Bulk} $q_A$ (mass $1-\varepsilon$): it satisfies $p(a^*\mid q_A)=0.7$ and $p(a\mid q_A)=0.3$, with
$\PP(\phi=1\mid a^*, q_A)=0.3$ and $\PP(\phi=1\mid a, q_A)=0.7$. Then
\[
\begin{aligned}
    \delta^*_\tau(q_A)&=p(a^*\mid q_A)\left[\PP(\phi=0\mid a^*, q_A) + \PP(\phi=1\mid a^*, q_A) e^{\tau}\right] \\
    &\qquad - p(a\mid q_A)\left[\PP(\phi=0\mid a, q_A) + \PP(\phi=1\mid a, q_A) e^{\tau}\right]
    \\
    &=0.7\,(0.7+0.3e^\tau)-0.3\,(0.3+0.7e^\tau)=0.40>0\quad\text{for every }\tau,
\end{aligned}
\]
so by Theorem \ref{thm:consistency}, the bulk $q_A$ is consistent at every temperature, with the ceiling
\[
\sup_{n\in \NN} V_{\tau_1}(n;q_A) = \sup_{n\in \NN} V_{\tau_2}(n;q_A) = 1,
\]
where $V_\tau(\cdot; q)$ is the per-query reward curve defined in \eqref{eq:Vdef}.
\item \emph{Rescue} $q_B$ (mass $\varepsilon$):  with deterministic per-class
scores $\phi=1$ on $a^*$ and $\phi=0$ on $a$, and
$p_B:=p(a^*\mid q_B)=\tfrac{1}{1+e^{\tau_c}}<\tfrac12$. Then
\[
\delta^*_\tau(q_B) = p_B\,e^{\tau} - (1-p_B) > 0\quad \iff \quad e^{\tau}> \frac{1-p_B}{p_B}=e^{\tau_c}\quad \iff \quad \tau> \tau_c,
\]
so the rescue $q_B$ is consistent at $\tau_2$ but not at $\tau_1$ (recall that $\tau_c=\tfrac12(\tau_1+\tau_2)>0$ since
$\tau_2>\tau_1\ge0$), with ceilings
\[
s_B:=\sup_{n\in \NN} V_{\tau_1}(n;q_B) \le 1-\kappa_B< 1,\qquad \sup_{n\in \NN} V_{\tau_2}(n;q_B) = 1,
\]
the first by the error floor at inconsistent temperatures (Lemma~\ref{lm:inconsistent-floor},
with a constant $\kappa_B>0$), the second by Theorem~\ref{thm:consistency}.
\end{itemize}

\noindent\textbf{\textit{Two endpoints.}}
We first study the two endpoints of budget and compare the population reward on $\tau_1,\tau_2$.
\begin{itemize}[leftmargin=2em]
    \item \textit{One rollout ($B=M$).} The budget $B=M$ forces exactly one rollout on every
    query: any policy draws $T_q\ge1$ rollouts at cost $M^{T_q}\ge M$, so the constraint
    $\EE_q[M^{T_q}]\le M$ can hold only if $T_q\equiv1$. A single rollout commits its own
    answer $a_1\in\{a^*,a\}$ irrespective of the temperature, so for both $\tau\in\{\tau_1,\tau_2\}$
    \[
    \overline R(M;\tau)=\EE_{q\sim\cQ}\bigl[V_\tau(1;q)\bigr]=\EE_{q\sim\cQ}\bigl[p(a^*\mid q)\bigr]
    =(1-\varepsilon)\,0.7+\varepsilon\,p_B,
    \]
    so $\overline R(M;\tau_1)=\overline R(M;\tau_2)$.
    \item \textit{Large budget.}
    At a large budget, both types are consistent at $\tau_2$, so $\overline R(B;\tau_2)\to 1$ as $B\to\infty$, whereas at $\tau_1$ the inconsistent rescue caps the frontier: whatever (possibly random) count a feasible fixed-$\tau_1$ policy spends on the rescue, its accuracy there is at most $s_B$, so
    \[
    \overline R(B;\tau_1)\ \le\ (1-\varepsilon)\cdot1+\varepsilon\,s_B\ =\ 1-\varepsilon(1-s_B)\ <\ 1 .
    \]
    Choosing any $B_2$ large enough that $\overline R(B_2;\tau_2)>1-\varepsilon(1-s_B)$ gives
    $\overline R(B_2;\tau_1)<\overline R(B_2;\tau_2)$.
\end{itemize}

Therefore, the hotter temperature $\tau_2$ leads at $B_2$. It remains to find a budget $B_1<B_2$ at which the cooler temperature $\tau_1$ leads, such that $\overline R(B_1;\tau_1)> \overline R(B_1;\tau_2)$. We devote the four steps below to it.

\medskip
\textbf{\noindent\emph{Step 1: reduce the comparison to the bulk $q_A$.}} Fix a budget $B=M^n$, for $n\in \NN$. We lower-bound the $\tau_1$ reward and upper-bound the $\tau_2$ reward, and find that the comparison depends only on the bulk $q_A$.

For $\tau_1$, rolling
every query exactly $n$ times has a population cost $M^n$, hence it is affordable; dropping the nonnegative rescue contribution,
\begin{equation}
\overline R(M^n;\tau_1)\ \ge\ (1-\varepsilon)\,V_{\tau_1}(n;q_A)+\varepsilon\,V_{\tau_1}(n;q_B)
\ \ge\ (1-\varepsilon)\,V_{\tau_1}(n;q_A).
    \label{eq: R_n eta_1}
\end{equation}

For $\tau_2$, we need an upper bound valid for every feasible fixed-$\tau_2$ policy, including randomized ones.  Fix a feasible policy $\pi$, and let $T$ be its randomized committed count on $q_A$; randomization being independent of the rollouts, the bulk accuracy is the mixture $\EE_T[V_{\tau_2}(T;q_A)]$ and the bulk cost is $\EE_T[M^T]$. Bounding the rescue accuracy by $1$,
\begin{equation}
    R(\pi)\leq (1-\varepsilon) \EE_T[V_{\tau_2}(T;q_A)] + \varepsilon.
    \label{eq: R_n eta_2}
\end{equation}
Due to the budget constraint, the token cost for the bulk $q_A$ must be smaller than $M^n$:
\[
(1-\varepsilon) \EE_T[M^T] \leq M^n, \quad\implies \quad \EE_T[M^T]\leq \frac{M^n}{1-\varepsilon}.
\]
Choose the length $\ell$ large enough that $(1-\varepsilon)M = (1-\varepsilon)e^{\gamma \ell}>1$. Then running the bulk past $n$ rollouts is rare:
\[
\PP(T\geq n+1)=\PP(M^T\geq M^{n+1})\leq \frac{\EE[M^T]}{M^{n+1}}\leq \frac{M^n/(1-\varepsilon)}{M^{n+1}}= \frac{1}{(1-\varepsilon) M}.
\]
Now split the bulk accuracy according to whether the committed count exceeds $n$. On $\{T\leq n\}$, the vote uses at most $n$ rollouts, so $V_{\tau_2}(T;q_A)\leq \max_{1\leq t\leq n} V_{\tau_2}(t;q_A)$; on $\{T\geq n+1\}$, we bound the accuracy by $1$, an event of probability at most $\tfrac{1}{(1-\varepsilon)M}$. Hence
\[
\EE_T[V_{\tau_2}(T;q_A)]\leq \max_{1\leq t\leq n}V_{\tau_2}(t;q_A) + \frac{1}{(1-\varepsilon) M}.
\]
Substituting into \eqref{eq: R_n eta_2} and taking the supremum over feasible $\pi$, we obtain
\[
\overline R(M^n;\tau_2) \leq (1-\varepsilon) \max_{1\leq t\leq n} V_{\tau_2}(t;q_A) + \varepsilon + \frac{1}{M}.
\]

Subtracting this from \eqref{eq: R_n eta_1}, the cooler temperature $\tau_1$ leads at budget $M^n$ once the bulk advantage clears the rescue's $\varepsilon$ and $1/M$:
\begin{equation}
\boxed{(1-\varepsilon)\Bigl[\,V_{\tau_1}(n;q_A)-\max_{1\le t\le n}V_{\tau_2}(t;q_A)\,\Bigr]\ >\ \varepsilon+\tfrac1M}
\quad\Longrightarrow\quad \overline R(M^n;\tau_1)>\overline R(M^n;\tau_2).
\label{eq:fc-suffices}
\end{equation}
From here on, we aim to show the boxed inequality, where only the bulk $q_A$ appears; the rest of the proof secures it.

\medskip
\textbf{\noindent\emph{Step 2: the bulk vote is a biased walk, and the temperature only adds noise.}} On the
bulk $q_A$ there is a single support competitor $a$, so the pairwise decomposition of
\S\ref{app:walk-decomp} reduces to one lead walk \eqref{eq:Ya-def},
\[
S_t(\tau):=W_\tau(a^*,t;q_A)-W_\tau(a,t;q_A)=\sum_{i=1}^{t}X_i(\tau),
\quad\textrm{where  }
X_i(\tau):=e^{\tau\phi_i}\bigl({\bf1}\{a_i=a^*\}-{\bf1}\{a_i=a\}\bigr),
\]
and the vote returns the correct $a^*$ when the lead is positive and errs when it is negative
(Lemma~\ref{lm:win-event}). The increments $X_i(\tau)$ are i.i.d.; under $q_A$, classifying a
rollout by its answer and its score gives the increment's four-point law,
\[
X_i(\tau)=\begin{cases}
+1 & \text{with prob } 0.7\cdot0.7=0.49\quad(a_i=a^*,\ \phi_i=0),\\
+e^\tau & \text{with prob } 0.7\cdot0.3=0.21\quad(a_i=a^*,\ \phi_i=1),\\
-1 & \text{with prob } 0.3\cdot0.3=0.09\quad(a_i=a,\ \phi_i=0),\\
-e^\tau & \text{with prob } 0.3\cdot0.7=0.21\quad(a_i=a,\ \phi_i=1).
\end{cases}
\]
Reading off the first two moments,
\[
\EE[X_i(\tau)\mid q_A]=0.40\ \ (\text{every }\tau),
\qquad
\Var\bigl(X_i(\tau)\mid q_A\bigr)=0.42\,(1+e^{2\tau}).
\]
The drift toward $a^*$ is the temperature-free margin $\delta^*_\tau(q_A)=0.40$, while the variance grows with $\tau$.
The larger variance suggests slower error decay at $\tau_2$, but variance alone does not prove a comparison of error probabilities. Step 3 establishes the required comparison of exponential rates directly from the moment-generating functions.

\medskip
\textbf{\noindent\emph{Step 3: large-deviation bounds for the bulk error.}} The bulk error after $t$ rollouts is
$\psi_\tau(t):=1-V_\tau(t;q_A)$. Because $V_\tau=1-\psi_\tau$, the bulk advantage in the box \eqref{eq:fc-suffices} is
\begin{equation}
    V_{\tau_1}(n;q_A)-\max_{1\leq t\leq n} V_{\tau_2}(t;q_A) = \min_{1\leq t\leq n}\psi_{\tau_2}(t) - \psi_{\tau_1}(n),
    \label{eq: bulk adv rewrite}
\end{equation}
so we want an upper bound on $\psi_{\tau_1}(n)$ and a lower bound on $\min_{1\leq t\leq n}\psi_{\tau_2}(t)$.
Both come from the large-deviation bounds in \S\ref{app:rates}, instantiated at the bulk: the
walk $S_t(\tau)$ sums i.i.d.\ bounded increments of \emph{positive} mean $0.40$, so a
non-positive lead is a lower large deviation, governed by the log-MGF
$\Lambda_X(\theta;\tau):=\log\EE[e^{\theta X_1(\tau)}\mid q_A]$ and the rate \eqref{eq:Ia-pos}
of the single competitor,
\begin{equation}
I(\tau)\ :=\ I_\tau(q_A)\ =\ -\inf_{\theta\leq 0} \Lambda_X(\theta;\tau)\ >\ 0 ,
    \label{eq: cramer rate example}
\end{equation}
positive at every $\tau$ by the rate--drift dichotomy (Lemma~\ref{lm:rate-dichotomy}, the drift
being $0.40>0$), which also places the minimizing tilt of $\Lambda_X(\cdot;\tau)$ over $\RR$ at
a unique $\theta^*(\tau)<0$.

\emph{(i) Upper bound for $\psi_{\tau_1}(n)$.} With a single competitor, the Chernoff bound
\eqref{eq:chernoff-ub} reads
\begin{equation}
    \psi_{\tau_1}(n)\ \le\ \PP\bigl(S_n(\tau_1)\le0\mid q_A\bigr)\ \le\ e^{-n I(\tau_1)}.
    \label{eq: psi_1 bound}
\end{equation}

\emph{(ii) The hotter rate is smaller.} Grouping the four-point law by score, with $e^{\theta e^{\tau}}+ e^{-\theta e^{\tau}} = 2\cosh(\theta e^\tau)$,
\[
\begin{aligned}
    \EE\bigl[e^{\theta X_1(\tau)}\bigm|q_A\bigr]
&=0.49 e^\theta + 0.21 e^{\theta e^\tau} + 0.09 e^{-\theta} + 0.21 e^{-\theta e^\tau}
\\
&=\underbrace{0.49\,e^{\theta}+0.09\,e^{-\theta}}_{\phi=0:\ \tau\text{-free}}
\ +\ \underbrace{0.42\,\cosh(\theta e^{\tau})}_{\phi=1} .
\end{aligned}
\]
The temperature enters only through the term $\cosh(\theta e^\tau)$, which for each fixed $\theta\neq 0$ strictly increases in $\tau$ ($|\theta| e^\tau$ is strictly increasing and $\cosh$ is even and increasing in $|\cdot|$). Hence $\Lambda_X(\theta;\tau_1)< \Lambda_X(\theta;\tau_2)$ for every $\theta\neq 0$. Evaluating at the nonzero minimizer $\theta^*(\tau_2)$ of the hotter log-MGF,
\[
\inf_\theta \Lambda_X(\theta;\tau_1)\leq \Lambda_X(\theta^*(\tau_2);\tau_1) < \Lambda_X(\theta^*(\tau_2);\tau_2)=\inf_\theta \Lambda_X(\theta;\tau_2),
\]
that is $I(\tau_1)> I(\tau_2)>0$.
Fix any rate $\rho$ strictly between them, $I(\tau_2)<\rho<I(\tau_1)$.

\emph{(iii) Lower bound for $\min_{1\leq t\leq n}\psi_{\tau_2}(t)$.}
By the crude rate of Lemma~\ref{lm:crude-rate}(i), applied to the consistent pair $(q_A,\tau_2)$,
  $$\tfrac1t\log\psi_{\tau_2}(t)\ \longrightarrow\ -I(\tau_2)>-\rho,$$
so there is an integer threshold $t_0\ge2$ with
\[
\psi_{\tau_2}(t)\geq e^{-t\rho}\geq e^{-n\rho} \qquad (t_0\leq t\leq n),
\]
where the second inequality holds because $\rho>0$ and $t\leq n$ make $e^{-t\rho}$ decreasing in $t$. For the finitely many small counts $1\leq t\leq t_0$, the unanimity floor \eqref{eq:st-unanimity} already keeps the error positive:
$\psi_{\tau_2}(t)\geq p(a\mid q_A)^t = 0.3^t >0.$
Let $$p_0:=\min_{1\leq t<t_0}\psi_{\tau_2}(t)>0.$$ Because $e^{-n\rho}\to 0$ while $p_0$ is a fixed positive constant, for all $n$ large enough such that $e^{-n\rho}\leq p_0$, then 
\[
\psi_{\tau_2}(t)\geq p_0\geq e^{-n\rho} \qquad \forall 1\leq t<t_0.
\]
Combining the two ranges, we obtain that
for all $n$ large enough that $n\ge t_0$ and $e^{-n\rho}\le p_0$, 
\begin{equation}
\min_{1\le t\le n}\psi_{\tau_2}(t)\ \ge\ e^{-n\rho}.
\label{eq:fc-floor}
\end{equation}

\medskip
\textbf{\noindent\emph{Step 4: assemble.}} By \eqref{eq: bulk adv rewrite}, \eqref{eq: psi_1 bound}, and \eqref{eq:fc-floor}, the bulk advantage obeys
\[
V_{\tau_1}(n;q_A)-\max_{1\le t\le n}V_{\tau_2}(t;q_A)
=\min_{1\le t\le n}\psi_{\tau_2}(t)-\psi_{\tau_1}(n)
\ \ge\ e^{-n\rho}-e^{-n\,I(\tau_1)}.
\]
Since $\rho<I(\tau_1)$ the first term dominates: once
$n$ is large enough that $e^{-n(I(\tau_1)-\rho)}\le\tfrac12$, the advantage is at least
$\tfrac12e^{-n\rho}$. 

Let $n^\circ$ be any integer exceeding all three large-count thresholds at once: $n^\circ\ge t_0$ and $e^{-n^\circ \rho}\leq p_0$ in \eqref{eq:fc-floor}, and the threshold making $e^{-n^\circ(I(\tau_1)-\rho)}\leq \tfrac{1}{2}$. For this $n^\circ$, the bulk advantage at $n^\circ$ is at least
\[
V_{\tau_1}(n^\circ;q_A)-\max_{1\le t\le n^\circ}V_{\tau_2}(t;q_A) \geq \tfrac{1}{2}e^{-n^\circ \rho}=: c>0.
\]
The box \eqref{eq:fc-suffices} then asks only for $(1-\varepsilon)c>\varepsilon+1/M$.

Choose $\varepsilon\leq \min\{\tfrac{c}{4}, \tfrac{1}{2}\}$ and then the length $\ell$ (hence $M=e^{\gamma \ell}$) large enough that $\tfrac{1}{M}<\tfrac{c}{4}$ and $(1-\varepsilon)M>1$; then $(1-\varepsilon)c \geq \tfrac{1}{2}c$ while $\varepsilon+\tfrac{1}{M}< \tfrac{c}{4}+\tfrac{c}{4}=\tfrac{c}{2},$ so the box holds. For this $(\varepsilon, \ell)$, the budget $B_1:= M^{n^\circ}$ satisfies $\overline R(B_1;\tau_1)> \overline R(B_1;\tau_2)$.

\smallskip
Finally, $B_1=M^{n^\circ}$ is finite, so enlarging the large-budget $B_2$ above, if necessary, keeps
$B_1<B_2$. We have produced $B_1<B_2$ with $\overline R(B_1;\tau_1)>\overline R(B_1;\tau_2)$ and
$\overline R(B_2;\tau_1)<\overline R(B_2;\tau_2)$, so the frontiers $\cP(\tau_1)$ and $\cP(\tau_2)$ cross after the monotone change of variable $b=\gamma^{-1}\log B$. As $\tau_1\ne\tau_2$
were arbitrary, no fixed temperature dominates another across all query populations and budgets.

\end{proof}

\subsection{Proofs for \S\ref{sec:solving}: duality, the per-query inner problem}
\label{app:duality}

This section solves the budgeted problem over the adaptive class. The plan is classical:
dualize the single population budget so the problem decouples into independent per-query
problems (Proposition~\ref{prop:pareto-lagrangian-ad} and Lemma~\ref{lm:lagrangian}), then observe that each
per-query problem separates as in \eqref{eq:decouple} and that its maximum is attained
(Lemma~\ref{lm:attain}).

\subsubsection{Strong duality and decoupling}

\begin{proof}[\pftitle{Proof of Proposition~\ref{prop:pareto-lagrangian-ad}}]

Randomization makes the optimal reward concave in the MGF budget $B$. A supporting line to this value function supplies the dual price. We then justify optimizing separately for each query.

We first make the randomization explicit, since both later steps rest on it. A randomized
per-query policy is a probability measure $\mu_q$ on $\Pi^\ad=[0,\tau_{\max}]\times\NN$; an action is drawn from this measure independently of the rollouts.
The per-query reward and cost are the $\mu_q$-averages of the
pure values,
\begin{equation}
\EE[r^{\pi_q}\mid q]=\int_{\Pi^\ad}V_\tau(n;q)\,d\mu_q(\tau,n),
\qquad
\EE[e^{\gamma\ell^{\pi_q}}\mid q]=\int_{\Pi^\ad}M(q)^n\,d\mu_q(\tau,n),
\label{eq:affine-pieces}
\end{equation}
so that $R(\pi)=\EE_{q}\!\int V_\tau(n;q)\,d\mu_q$ and $C(\pi)=\EE_{q}\!\int M(q)^n\,d\mu_q$.
In the dual problem we restrict to finite-cost kernels, which include every policy feasible at a finite budget. Both reward and cost are \emph{linear} in the kernel: for kernels $\mu_q^0,\mu_q^1$ and $t\in[0,1]$, the mixed
kernel $\mu_q^t:=t\mu_q^1+(1-t)\mu_q^0$ has
\[
\int V_\tau(n;q)\,d\mu_q^t=t\!\int V_\tau(n;q)\,d\mu_q^1+(1-t)\!\int V_\tau(n;q)\,d\mu_q^0,
\]
and likewise for the cost integrand $M(q)^n$. Hence $R$ and $C$ are affine along kernel
mixtures, the fact used twice below.

\medskip
\textbf{\emph{Step 1 (Concavity of $\overline R^\ad$).}} The value $\overline R^\ad$ is non-decreasing, since enlarging $B$
enlarges the feasible set. For concavity fix budgets $B_0,B_1$ and $\epsilon>0$, and pick
policies $\pi_0,\pi_1$ with $C(\pi_j)\le B_j$ and $R(\pi_j)\ge \overline R^\ad(B_j)-\epsilon$. For
$t\in[0,1]$, the policy that runs $\pi_1$ with probability $t$ and $\pi_0$ otherwise,
independently per query, is admissible because the adaptive class allows exactly this
per-query randomization. By the affineness just shown, it has cost
$tC(\pi_1)+(1-t)C(\pi_0)\le tB_1+(1-t)B_0$ and reward $tR(\pi_1)+(1-t)R(\pi_0)$, so
\[
\overline R^\ad\bigl(tB_1+(1-t)B_0\bigr)\ \ge\ tR(\pi_1)+(1-t)R(\pi_0)\ \ge\ t \overline R^\ad(B_1)+(1-t)\overline R^\ad(B_0)-\epsilon.
\]
Letting $\epsilon\to0$ gives concavity.

\medskip
\textbf{\emph{Step 2 (Supporting line is the dual).}} The map $u\mapsto \overline R^\ad(B+u)$ is concave, finite
(as $\overline R^\ad\le1$), and, since $B>\EE_q[M(q)]$ is above the one-rollout cost, has $u=0$ in
the interior of its domain. A supporting line at $u=0$ provides a slope $\lambda^*\ge0$ with
$\overline R^\ad(B+u)-\lambda^*u\le \overline R^\ad(B)$ for all admissible $u$. Reading this at an arbitrary finite-cost policy
$\pi$ with $u=C(\pi)-B$ gives $R(\pi)-\lambda^*(C(\pi)-B)\le \overline R^\ad(B)$ for every such $\pi$, that is
$\sup_\pi\cL(\pi,\lambda^*)\le \overline R^\ad(B)$. The reverse inequality is weak duality, since
$\cL(\pi,\lambda)\ge R(\pi)$ whenever $C(\pi)\le B$. The two meet:
\[
\overline R^\ad(B)=\inf_{\lambda\ge0}\sup_\pi\cL(\pi,\lambda)
=\inf_{\lambda>0}\sup_\pi\cL(\pi,\lambda).
\]
The last equality follows by taking $\lambda\downarrow0$ if the supporting
slope is zero; the dual objective at positive $\lambda$ is at most its
$\lambda=0$ value plus $\lambda B$.

\medskip
\textbf{\emph{Step 3 (Decoupling).}}
We write the per-policy Lagrangian
\begin{equation}
L_q(\pi_q,\lambda)\ :=\ \EE[r^{\pi_q}\mid q]-\lambda\,\EE[e^{\gamma \ell^{\pi_q}}\mid q],
\label{eq:per-policy-lagrangian}
\end{equation}
so that $\cL(\pi,\lambda)=\EE_{q\sim\cQ}[L_q(\pi_q,\lambda)]+\lambda B$ has no term coupling distinct queries,
and the population policy acts on each query independently, so the supremum passes inside the
expectation,
\[
\sup_\pi\cL(\pi,\lambda)=\EE_q\Bigl[\sup_{\pi_q\in\Pi^\ad}L_q(\pi_q,\lambda)\Bigr]+\lambda B .
\]
For $\lambda>0$, the measurable $\epsilon$-maximizing selectors can be chosen with integrable cost. Indeed, comparison with the one-rollout action gives
\[
V_\tau(n;q)-\lambda M(q)^n\ge -\lambda M(q)-\epsilon,
\qquad M(q)^n\le M(q)+(1+\epsilon)/\lambda.
\]
Thus the selector has finite population cost, and its integrated value is within $\epsilon$ of the pointwise supremum. Letting $\epsilon\downarrow0$ proves the interchange. At $\lambda=0$, take a measurable $\epsilon$-maximizing action and replace it by a one-rollout action wherever its cost exceeds $K$. The resulting policy has cost at most $K+M(q)$, and its reward converges to that of the selector as $K\to\infty$ by dominated convergence. This proves the interchange at zero price as well. Lemma~\ref{lm:lagrangian} evaluates the pure-action objective, completing the proof.

\end{proof}

The decoupling leaves one object to evaluate, the per-query inner supremum. The next lemma
shows it is a plain joint supremum over pure pairs $(\tau,n)$: randomization, having only
convexified the population problem, adds nothing query by query.

\begin{lm}[Per-query inner problem as a joint supremum]
\label{lm:lagrangian}
For every $\lambda>0$ and every $q$,
\begin{equation}
\sup_{\pi_q\in\Pi^\ad}L_q(\pi_q,\lambda)
=\sup_{\tau\in[0,\tau_{\max}],\,n\in\NN}\bigl\{V_\tau(n;q)-\lambda\,M(q)^n\bigr\}.
    \label{eq:lagrangian-recap}
\end{equation}
\end{lm}

\begin{proof}[\pftitle{Proof of Lemma~\ref{lm:lagrangian}}]
\textbf{\emph{Pure pairs.}} For a pure pair $\pi_q=(\tau,n)$, the reward term is
$\EE[r^{\pi_q}\mid q]=V_\tau(n;q)$ by \eqref{eq:Vdef}, and the cost term is
$\EE[e^{\gamma\sum_{i\le n}\ell_i}\mid q]=M(q)^n$ because the lengths are i.i.d.\ conditional on
$q$. Hence $L_q((\tau,n),\lambda)=V_\tau(n;q)-\lambda M(q)^n$.

\textbf{\emph{Randomization adds nothing.}} A randomized $\pi_q$ draws $(\tau,n)$ from a measure
$\mu_q$ independent of the rollouts, so by \eqref{eq:affine-pieces} its Lagrangian value is the
$\mu_q$-mixture of the pure values,
$L_q(\pi_q,\lambda)=\int\bigl[V_\tau(n;q)-\lambda M(q)^n\bigr]d\mu_q(\tau,n)$. A mixture never
exceeds the supremum of the quantity it mixes, and the pure pairs are themselves admissible, so
the two suprema coincide:
\[
\sup_{\pi_q\in\Pi^\ad}L_q(\pi_q,\lambda)
=\sup_{\tau\in[0,\tau_{\max}],\,n\in\NN}\bigl\{V_\tau(n;q)-\lambda M(q)^n\bigr\}.\qedhere
\]
\end{proof}

\subsubsection{Recovering a constrained policy from a supporting price}
\label{app:primal-recovery}

The pure maximizers of a priced problem need not individually meet a requested budget. Let $B=e^{\gamma b}$, let $\lambda^*\ge0$ be a supporting price from the strong-duality proof, and write
\[
g_q(\lambda^*)=\sup_{\tau,n}\{V_\tau(n;q)-\lambda^*M(q)^n\}.
\]
Conditional on primal attainment, a finite-cost kernel $\mu^*$ is constrained-optimal if and only if it is supported on the priced maximizers for almost every query, is feasible, and satisfies complementary slackness:
\[
C(\mu^*)\le B,\qquad \lambda^*\bigl(C(\mu^*)-B\bigr)=0.
\]
Indeed, the duality gap for any feasible $\mu$ is the sum of two nonnegative terms,
\[
R^\ad(b)-R(\mu)=
\EE_q\!\left[g_q(\lambda^*)-
\int\bigl(V_\tau(n;q)-\lambda^*M(q)^n\bigr)\,d\mu_q\right]
+\lambda^*\bigl(B-C(\mu)\bigr).
\]
It vanishes exactly under these conditions. At $\lambda^*=0$ only reward is priced, and a slack budget is allowed; pointwise attainment at zero price is not asserted without primal attainment.

For two finite-cost policies supported on maximizers at the same price, with costs $C_-<C_+$ and $C_-\le B\le C_+$, choose the higher-cost policy independently before sampling with probability
\[
\theta=\frac{B-C_-}{C_+-C_-}.
\]
The resulting policy has cost $B$ and remains on the same supporting face, so it is constrained-optimal. Mixing arbitrary policies from a sampled price sweep also interpolates their costs and rewards, but does not establish this exact optimality condition.

\paragraph{Why mixing can be necessary.}
Consider one binary query with correct-answer probability $0.6$, unit rollout length, and $\gamma=\log2$, so $M=2$. Correct scores are uniform on $[0.75,1]$ and wrong scores on $[0,0.25]$. For any finite positive temperature, one rollout has accuracy $0.6$ and two have accuracy $0.84$, since any correct rollout wins the two-rollout vote. At $\lambda^*=0.12$, both priced values equal $0.36$; every $n\ge3$ has value at most $1-0.12(8)=0.04$. At MGF budget $B=3$, the one-rollout choice is feasible but suboptimal and the two-rollout choice is infeasible. Mixing them equally yields cost $3$ and reward $0.72$, exactly the dual bound $0.36+0.12(3)$. Thus, choosing a pure priced maximizer alone does not recover the constrained optimum.

\subsubsection{Attainment of the per-query maximum}
\label{app:attain}

The per-query problem separates as in \eqref{eq:decouple} because the cost $M(q)^n$ does not
depend on $\tau$: $\sup_{\tau,n}\{V_\tau(n;q)-\lambda M(q)^n\}=\sup_n\{\sup_\tau
V_\tau(n;q)-\lambda M(q)^n\}$. The following lemma shows that both suprema are maxima, so
that the per-query optimal policy $(\tau^\star(n^\star;q),n^\star(\lambda;q))$ of
\S\ref{sec:solving} is well defined. It is the one place where the $\tau=0$ tie-breaking
convention of Definition~\ref{def:wmv} is used.

\begin{lm}[Attainment of the per-query maximum]
\label{lm:attain}
Fix $q$ and $\lambda>0$, and let Assumption~\ref{ass:score-reg} hold.
\begin{enumerate}[leftmargin=2em,label=(\roman*)]
\item \emph{(Ties are null.)} For every $n\ge1$ and $\tau>0$, two distinct answers attain
$\max_aW_\tau(a,n;q)$ with probability zero; at $\tau=0$, two distinct answers attain the
maximal count with equal total scores with probability zero.
\item \emph{(Continuity in the temperature.)} For every $n\ge1$, $\tau\mapsto V_\tau(n;q)$ is
continuous on $[0,\tau_{\max}]$; hence $V^\star(n;q)=\max_{\tau}V_\tau(n;q)$ is attained.
\item \emph{(Finite search.)} Every maximizer of $n\mapsto V^\star(n;q)-\lambda M(q)^n$
satisfies $n\le N(\lambda,q):=\max\{n\in\NN:\ M(q)^n\le M(q)+1/\lambda\}$, and the maximum is
attained.
\end{enumerate}
\end{lm}

\begin{proof}[\pftitle{Proof of Lemma~\ref{lm:attain}}]
Write $N_a:=\sum_{i\le n}{\bf 1}\{a_i=a\}$ and $S_a:=\sum_{i\le n}\phi_i{\bf 1}\{a_i=a\}$ for
the count and the total score of answer $a$.

\textbf{\emph{(i).}} Condition on the answer pattern $(a_1,\dots,a_n)$; since the rollout
triples are i.i.d., the scores are then independent with $\phi_i\sim p(\cdot\mid a_i,q)$, each
atomless. Fix $a\ne a'$ and let $A:=\{i:a_i=a\}$, $A':=\{i:a_i=a'\}$. If $A=A'=\emptyset$ both
weights vanish while $\max_aW_\tau(a,n;q)>0$; if exactly one is empty the weights differ. If
both are nonempty, pick $i_0\in A$ and condition further on $(\phi_j)_{j\ne i_0}$: the tie
$\sum_{i\in A}e^{\tau\phi_i}=\sum_{i\in A'}e^{\tau\phi_i}$ pins $e^{\tau\phi_{i_0}}$, hence
$\phi_{i_0}$ (as $\tau>0$), to a single value, an event of probability zero by atomlessness.
At $\tau=0$, a tie at the maximal count forces $A,A'\ne\emptyset$, and $S_a=S_{a'}$ pins
$\phi_{i_0}$ to a single value likewise. Sum over the finitely many pairs and patterns.

\textbf{\emph{(ii).}} Fix $n$. We show $\hat a_\tau(n;q)\to\hat a_{\tau_0}(n;q)$ almost surely
as $\tau\to\tau_0$ within $[0,\tau_{\max}]$; dominated convergence of the bounded indicators
${\bf 1}\{\hat a_\tau(n;q)=a^*\}$ then gives continuity, and a continuous function on the
compact interval $[0,\tau_{\max}]$ attains its maximum. For $\tau_0>0$: by (i) the maximizer
$\hat a:=\hat a_{\tau_0}(n;q)$ is almost surely unique, the finitely many strict inequalities
$W_{\tau_0}(\hat a,n;q)>W_{\tau_0}(a,n;q)$ persist on a neighbourhood of $\tau_0$ by
continuity of $\tau\mapsto W_\tau(\cdot,n;q)$, and there $\hat a_\tau(n;q)=\hat a$. For
$\tau_0=0$: by (i) the lexicographic maximizer $\hat a$ of $(N_a,S_a)$, which is
$\hat a_0(n;q)$ under Definition~\ref{def:wmv}, is almost surely unique. Since $\phi_i\in[0,1]$,
$W_\tau(a,n;q)=N_a+\tau S_a+r_\tau(a)$ with $|r_\tau(a)|\le 2n\tau^2$ for $\tau\le1$. For
$a\ne\hat a$, either $N_a\le N_{\hat a}-1$, and then
$W_\tau(\hat a,n;q)-W_\tau(a,n;q)\ge1-n\tau-4n\tau^2>0$ for all small $\tau$, or
$N_a=N_{\hat a}$ and $S_a<S_{\hat a}$, and then the difference is at least
$\tau(S_{\hat a}-S_a)-4n\tau^2>0$ for all small $\tau$. Hence $\hat a_\tau(n;q)=\hat a_0(n;q)$
for all sufficiently small $\tau>0$. This is where the $\tau=0$ convention enters: an arbitrary count tie-break can make $V_0(n;q)$ differ from its right-hand limit, so compactness alone would no longer establish attainment.

\textbf{\emph{(iii).}} For every $n$, $V^\star(n;q)-\lambda M(q)^n\le1-\lambda M(q)^n$, while
at $n=1$ the objective is at least $-\lambda M(q)$. If $M(q)^n>M(q)+1/\lambda$ then
$1-\lambda M(q)^n<-\lambda M(q)$, so such $n$ are strictly dominated by $n=1$. The supremum is
therefore a maximum over the finite set $\{1,\dots,N(\lambda,q)\}$, and $N(\lambda,q)\ge1$.
\end{proof}

\paragraph{The unlimited-budget ceiling.}
The expression in \eqref{eq:R-infinity} is indeed the limit of the budgeted value. It is an upper bound for every policy. Conversely, choose a measurable $\epsilon$-maximizing action for $\sup_{\tau,n}V_\tau(n;q)$ and replace it by one rollout wherever its MGF cost exceeds $K$. The modified policy has finite population cost at most $K+\EE_q[M(q)]$. As $K\to\infty$, its reward converges by dominated convergence to within $\epsilon$ of $R^{\infty,\ad}$. Letting $\epsilon\downarrow0$ proves $R^\ad(b)\to R^{\infty,\ad}$. This argument requires neither finite-count attainment of every per-query ceiling nor the stronger rate assumptions below.

\subsection{Proofs for \S\ref{sec:closed-form}: the asymptotic adaptive frontier}
\label{app:pop-closed-form}

We prove the large-budget law in three steps: solve the per-query problem at a fixed temperature, optimize the temperature, and aggregate over queries. The ceiling is $R^{\infty,\ad}=\EE_q[\sup_{\tau,n}V_\tau(n;q)]$. By strong duality,
\begin{equation}
\overline R^\ad(B)=\inf_{\lambda>0}\Bigl\{\EE_q\bigl[\sup_{\tau,n}(V_\tau(n;q)-\lambda M(q)^n)\bigr]+\lambda B\Bigr\}.
\label{eq:roadmap-duality}
\end{equation}
The per-query estimates concern $\lambda\downarrow0$. Turning them into a population statement requires additional assumptions, stated explicitly in Assumption~\ref{ass:laplace}; in particular, pointwise asymptotics do not by themselves justify averaging over queries.

\subsubsection{Per-query large-budget optimum at a fixed temperature}
\label{sec:fixed-eta}

We start at the innermost layer of \eqref{eq:roadmap-duality}: the per-query inner problem
$\sup_n\{V_\tau(n;q)-\lambda M(q)^n\}$ at a single query $q$ and a single temperature $\tau$, in
the vanishing-price limit; the temperature itself is optimized in \S\ref{sec:choose-eta}.
Throughout this section, write the log inverse price and the fixed-temperature price exponent
\[
\zeta:=\log(1/\lambda)\ \longrightarrow\ \infty,
\qquad
\alpha_\tau(q):=\frac{I_\tau(q)}{I_\tau(q)+\log M(q)}\in(0,1)\quad\text{for }\delta^*_\tau(q)>0 ,
\]
where $I_\tau(q)$ is the slowest Cram\'er rate for the query $q$ defined in \eqref{eq:min-rate}. For non-perfect queries we extend $\alpha_\tau(q)$ to all temperatures by the same ratio, so it is zero at inconsistent temperatures; for perfect queries we set $\alpha_\tau(q)=1$.

Fix a temperature $\tau$ with $\delta^*_\tau(q)>0$. Writing the reward as one minus its gap, the
inner objective at this $\tau$ is $V_\tau(n;q)-\lambda M(q)^n=1-h_\tau(n)$, where
\begin{equation}
h_\tau(n):=\bigl(1-V_\tau(n;q)\bigr)+\lambda M(q)^n
\label{eq:net-decomp}
\end{equation}
is the sum of the reward gap and the cost; maximizing the net value over $n$ is the same as
minimizing $h_\tau$. On the exponential scale each term is governed by a single rate. The reward
gap falls at rate $I_\tau(q)$ by the recalled Cram\'er rate in Lemma \ref{lm:crude-rate}, while the cost
rises at rate $\log M(q)$, since $\lambda M(q)^n=e^{-\zeta+n\log M(q)}$. Hence
\begin{equation}
h_\tau(n)=
\underbrace{e^{-nI_\tau(q)(1+o(1))}}_{\text{falls, rate }I_\tau(q)}
+\underbrace{e^{-\zeta+n\log M(q)}}_{\text{rises, rate }\log M(q)} .
\label{eq:two-exponentials}
\end{equation}
At leading exponential order, the optimum balances the decreasing error term against the increasing cost term. This argument does not require the finite-count reward curve to be monotone. Equating the two exponents suggests
\[
n^*I_\tau(q)=\zeta-n^*\log M(q)
\quad\Longleftrightarrow\quad
n^*=\frac{\zeta}{I_\tau(q)+\log M(q)},
\]
and the common exponent there is $n^*I_\tau(q)=\alpha_\tau(q)\zeta$. So each term of
$h_\tau(n^*)$ is about $e^{-\alpha_\tau(q)\zeta}$. The next lemma proves this balance and the resulting count asymptotics.

\begin{lm}[Fixed-temperature inner value]
\label{lm:fixed-eta}
Fix $q$ with $p(a^*\mid q)<1$ and $\tau$ with $\delta^*_\tau(q)>0$. Let $n_\tau(\lambda;q)$ be any integer minimizer of $h_\tau$. As $\lambda\to0_+$, it satisfies
\begin{equation}
n_\tau(\lambda;q)=\frac{\zeta}{I_\tau(q)+\log M(q)}\,(1+o(1)),
\label{eq:fixed-eta-count}
\end{equation}
and the resulting inner value is
\begin{equation}
\sup_{n\in\NN}\bigl[V_\tau(n;q)-\lambda M(q)^n\bigr]=1-e^{-\alpha_\tau(q)\,\zeta(1+o(1))}.
\label{eq:fixed-eta}
\end{equation}
\end{lm}

\begin{proof}[\pftitle{Proof of Lemma~\ref{lm:fixed-eta}}]

Abbreviate $I:=I_\tau(q)$ and $\alpha:=\alpha_\tau(q)=I/(I+\log M(q))\in(0,1)$. By Lemma \ref{lm:crude-rate}, there is a deterministic
sequence $\delta_n\to0$ with $1-V_\tau(n;q)=e^{-n(I+\delta_n)}$. With the exact cost, the two
terms of \eqref{eq:net-decomp} are
\begin{equation}
1-V_\tau(n;q)=e^{-n(I+\delta_n)},
\qquad
\lambda M(q)^n=e^{-\zeta+n\log M(q)} ,
\label{eq:two-terms}
\end{equation}
so $h_\tau(n)=e^{-n(I+\delta_n)}+e^{-\zeta+n\log M(q)}$. Since the net value is $1-h_\tau$, the
value claim \eqref{eq:fixed-eta} is equivalent to
\begin{equation}
\min_{n\in\NN}h_\tau(n)=e^{-\alpha\zeta(1+o(1))},
\label{eq:min-claim}
\end{equation}
which we prove by two matching inequalities.

\textbf{\emph{Step 1 (upper bound).}} Evaluate $h_\tau$ at the balance count rounded upward,
\begin{equation}
n^*:=\Bigl\lceil\tfrac{\zeta}{I+\log M(q)}\Bigr\rceil=\frac{\zeta}{I+\log M(q)}+O(1).
\label{eq:nstar}
\end{equation}
As $\lambda\to0_+$ we have $\zeta\to\infty$, hence $n^*\to\infty$ and $\delta_{n^*}\to0$. The
two exponents at $n^*$ in \eqref{eq:two-terms} are then both $\alpha\zeta(1+o(1))$: for the reward term,
\[
n^*(I+\delta_{n^*})=\frac{\zeta I}{I+\log M(q)}+o(\zeta)=\alpha\zeta(1+o(1)),
\]
and for the cost term, using $1-\tfrac{\log M(q)}{I+\log M(q)}=\alpha$,
\[
\zeta-n^*\log M(q)=\zeta\Bigl(1-\tfrac{\log M(q)}{I+\log M(q)}\Bigr)+O(1)=\alpha\zeta(1+o(1)).
\]
Substituting into \eqref{eq:two-terms},
\[
\min_n h_\tau(n)\le h_\tau(n^*)=e^{-\alpha\zeta(1+o(1))}+e^{-\alpha\zeta(1+o(1))}=e^{-\alpha\zeta(1+o(1))},
\]
the factor of two absorbed into the $(1+o(1))$ in the exponent.

\textbf{\emph{Step 2 (lower bound).}} We show no count pushes $h_\tau$ below $e^{-\alpha\zeta(1+o(1))}$, i.e, $\min_n h_\tau(n)\geq e^{-\alpha \zeta (1+o(1))}$.
Fix a level $s>0$ and suppose some $n$ achieves $h_\tau(n)=e^{-s\zeta}$. Since $h_\tau(n)$
is a sum of two nonnegative terms, \emph{each} term is at most $e^{-s\zeta}$, which by
\eqref{eq:two-terms} reads
\begin{align}
\text{(reward)}\quad e^{-n(I+\delta_n)}\le e^{-s\zeta}
&\ \Longrightarrow\ n(I+\delta_n)\ge s\zeta,
\label{eq:lb-reward}\\[2pt]
\text{(cost)}\quad e^{-\zeta+n\log M(q)}\le e^{-s\zeta}
&\ \Longrightarrow\ n\log M(q)\le(1-s)\zeta .
\label{eq:lb-cost}
\end{align}
Then \eqref{eq:lb-cost} forces $1-s>0$. Dividing \eqref{eq:lb-reward} by
\eqref{eq:lb-cost} cancels $n$:
\[
\frac{I+\delta_n}{\log M(q)}\ \ge\ \frac{s\zeta}{(1-s)\zeta}=\frac{s}{1-s} .
\]
Cross-multiplying (both sides positive) and gathering the $s$ terms,
\begin{align*}
(I+\delta_n)(1-s)\ge s\log M(q)
&\ \Longleftrightarrow\
s\bigl(I+\log M(q)+\delta_n\bigr)\le I+\delta_n\\
&\ \Longleftrightarrow\
s\le\frac{I+\delta_n}{I+\log M(q)+\delta_n}.
\end{align*}
It remains to read the right-hand side as $\alpha+o(1)$, uniformly over the counts that can
attain a level. A count below any fixed $N$ cannot: the unanimity floor \eqref{eq:st-unanimity}
keeps $h_\tau(n)\ge p_{\min}^{N}$ for $n\le N$, so such counts only attain levels
$s=O(1/\zeta)$. For $n\ge N$, the map $\delta\mapsto(I+\delta)/(I+\log M(q)+\delta)$ is
increasing, so $s\le(I+\bar\delta_N)/(I+\log M(q)+\bar\delta_N)$ with
$\bar\delta_N:=\sup_{m\ge N}\delta_m\to0$ as $N\to\infty$. Sending $\zeta\to\infty$ and then
$N\to\infty$, every level attained by some $n$ satisfies
$s\le\alpha+o(1)$, such that $h_\tau(n)\geq e^{-(\alpha+o(1))\zeta}$ for every $n$. Consequently, $\min_n h_\tau(n)\ge e^{-\alpha\zeta(1+o(1))}$.

\textbf{\emph{Conclusion.}} Steps 1 and 2 give \eqref{eq:min-claim}, hence \eqref{eq:fixed-eta} as
$V_\tau(n;q)-\lambda M(q)^n = 1-h_\tau$. To show the expression of the balance count $n_\tau(\lambda;q)$ in \eqref{eq:fixed-eta-count}, let $n_\tau(\lambda;q)$ minimize $h_\tau$. By \eqref{eq:min-claim},
\[
h_\tau(n_\tau(\lambda;q))=e^{-\alpha\zeta(1+o(1))},
\]
therefore
\[
s:= -\frac{1}{\zeta}\log h_\tau(n_\tau(\lambda;q)) = \alpha+o(1).
\]
In particular $h_\tau(n_\tau(\lambda;q))\to0$, while the unanimity floor
\eqref{eq:st-unanimity} bounds $h_\tau$ away from zero on any bounded range of counts, so
$n_\tau(\lambda;q)\to\infty$ and $\delta_{n_\tau(\lambda;q)}\to0$. Applying
\eqref{eq:lb-reward}--\eqref{eq:lb-cost} at this level pins 
\[
n_\tau(\lambda;q)\cdot (I+o(1))\ge(\alpha+o(1))\zeta,\qquad n_\tau(\lambda;q)\cdot \log M(q)\le(1-\alpha+o(1))\zeta.
\]
Since $\alpha = I/(I+\log M(q))$, the above inequalities imply
$n_\tau(\lambda;q)=\zeta/(I+\log M(q))\,(1+o(1))$.
\end{proof}

\subsubsection{Choosing the temperature}
\label{sec:choose-eta}

Fix $q\in\Cad$ with $0<p(a^*\mid q)<1$. With the fixed-temperature value of \S\ref{sec:fixed-eta} in hand, we now let the temperature vary, the second layer of \eqref{eq:roadmap-duality}. By Lemma~\ref{lm:fixed-eta} the inner value
at temperature $\tau$ is $1-e^{-\alpha_\tau(q)\zeta(1+o(1))}$. Its leading exponential behavior improves as the exponent
$\alpha_\tau(q)=\tfrac{I_\tau(q)}{I_\tau(q)+\log M(q)}$ increases. This exponent is increasing in $I_\tau(q)$, so a temperature maximizing $I_\tau(q)$ is a natural candidate for leading-order optimality. Lemma~\ref{lm:interior} below justifies the maxima in the notation
\begin{equation}
\begin{aligned}
\tau^\star(q)&\in\arg\max_{\tau:\,\delta^*_\tau(q)>0}I_\tau(q),\quad \textrm{a selected rate maximizer},\\
I^\ad(q)&:=\max_{\tau:\,\delta^*_\tau(q)>0}I_\tau(q),\quad\textrm{with the largest price exponent}\\
\alpha^\ad(q)&:=\frac{I^\ad(q)}{I^\ad(q)+\log M(q)} .
\end{aligned}
\label{eq:etastar}
\end{equation}
The difficulty in the proof is that the supremum over $\tau$ and the large-$\zeta$
limit must commute, which needs the per-$\tau$ error term in Lemma~\ref{lm:fixed-eta} controlled
uniformly in $\tau$. The uniform bounds of \S\ref{app:uniform} supply exactly that control, and
this subsection deploys them in two results, proved in order.
\begin{itemize}[leftmargin=1.8em]
    \item First, the rate-maximizer $\tau^\star(q)$ exists and sits at a strictly positive consistency margin: the temperatures that matter form a compact band away from the boundary (Lemma~\ref{lm:interior}), on which the two-sided uniform rate of Lemma~\ref{lm:uniform} applies.
    \item Second, the margin-free floor of Corollary~\ref{cor:margin-free-floor} excludes
every other temperature, including those near the consistency boundary the band does not reach,
which shows that a rate-maximizing temperature is asymptotically sufficient (Proposition~\ref{prop:single-temp}).
\end{itemize}

We start with the first result.
\begin{lm}[The rate-maximizer stays away from the consistency boundary]
\label{lm:interior}
For every $q\in\Cad$ there is a margin $\delta_0(q)>0$ such that the maximizer $\tau^\star(q)$
lies in the closed band $\Theta_{\delta_0(q)}:=\{\tau:\delta^*_\tau(q)\ge\delta_0(q)\}$, and the
restriction does not lower the supremum:
$\alpha^\ad(q)=\sup_{\tau\in\Theta_{\delta_0(q)}}\alpha_\tau(q)$.
\end{lm}

\begin{proof}[\pftitle{Proof of Lemma~\ref{lm:interior}}]
Since $q\in\Cad$, some temperature is consistent, so the best adaptive rate and its exponent are
strictly positive: $I^\ad(q)>0$ and $\alpha^\ad(q)=I^\ad(q)/(I^\ad(q)+\log M(q))>0$. If
$p(a^*\mid q)=1$ the claim is immediate: every temperature is consistent with margin
$\delta^*_\tau(q)=\omega_\tau(a^*;q)\ge1$, continuous and positive on the compact
$[0,\tau_{\max}]$, so $\delta_0(q):=\min_\tau\delta^*_\tau(q)>0$ gives
$\Theta_{\delta_0(q)}=[0,\tau_{\max}]$, and under the convention $I_\tau(q)=\infty$ of
\eqref{eq:min-rate} every exponent equals $\alpha_\tau(q)=1=\alpha^\ad(q)$. So assume
$p(a^*\mid q)<1$; then Lemma~\ref{lm:rate-dichotomy} applies to every competitor.

\textbf{\emph{Step 1 (positive rate iff positive margin).}} By the rate--drift dichotomy of
Lemma~\ref{lm:rate-dichotomy} and the drift identity \eqref{eq:drift-neg}, the vote rate
$I_\tau(q)=\min_{a\in\cA_q}I_a(\tau)$ of \eqref{eq:min-rate} is positive if and only if every
lead walk drifts strictly upward, that is if and only if $\delta^*_\tau(q)>0$. Since $M(q)>1$,
the exponent $\alpha_\tau(q)=\tfrac{I_\tau(q)}{I_\tau(q)+\log M(q)}$ is positive exactly when the
rate is, so
\begin{equation}
\alpha_\tau(q)>0\ \Longleftrightarrow\ I_\tau(q)>0\ \Longleftrightarrow\ \delta^*_\tau(q)>0 .
\label{eq:int-equiv}
\end{equation}

\textbf{\emph{Step 2 (continuity in the temperature).}} By Lemma~\ref{lm:rate-dichotomy}(iii),
each competitor rate $\tau\mapsto I_a(\tau)$ is continuous on $[0,\tau_{\max}]$; hence the vote
rate $I_\tau(q)=\min_{a\in\cA_q}I_a(\tau)$ and the exponent $\alpha_\tau(q)$ are continuous on
$[0,\tau_{\max}]$.

\textbf{\emph{Step 3 (a compact band inside the consistent set).}} Consider the superlevel set of the
exponent at half its maximum,
\[
S:=\bigl\{\tau\in[0,\tau_{\max}]:\ \alpha_\tau(q)\ge\tfrac12\alpha^\ad(q)\bigr\}.
\]
By Step 2 it is closed, hence compact. It is non-empty, since some consistent temperature has
exponent within $\tfrac12\alpha^\ad(q)$ of the positive supremum. And it lies strictly inside the
consistent set: for $\tau \in S$ the exponent $\alpha_\tau(q) \ge\tfrac12\alpha^\ad(q)>0$, so the margin is positive there
by \eqref{eq:int-equiv}. The margin being continuous and positive on the compact $S$, it attains
a positive minimum, and we set $\delta_0(q):=\min_{\tau\in S}\delta^*_\tau(q)>0$, so that
$S\subseteq\Theta_{\delta_0(q)}$.

\textbf{\emph{Step 4 (the maximizer lies in the band).}} Off $S$ the exponent is $\alpha_\tau(q) <\tfrac12\alpha^\ad(q)$,
strictly below the supremum, so the supremum over all consistent temperatures equals the
supremum over $S$. Being continuous on the compact $S$, the exponent attains its maximum there at
some $\tau^\star(q)\in S\subseteq\Theta_{\delta_0(q)}$ with $\alpha_{\tau^\star(q)}(q)=\alpha^\ad(q)$.
Restricting to $\Theta_{\delta_0(q)}$ therefore moves neither the maximizer nor the supremum,
$\alpha^\ad(q)=\sup_{\tau\in\Theta_{\delta_0(q)}}\alpha_\tau(q)$.
\end{proof}

Lemma~\ref{lm:interior} delivers a compact band $\Theta_{\delta_0(q)}$ that contains a
rate-maximizer, and on any such band the two-sided uniform rate estimate of
Lemma~\ref{lm:uniform} (\S\ref{app:uniform}) applies: the pointwise convergence of
Lemma~\ref{lm:crude-rate} holds at a single deterministic error bound across the whole band, the form
that Assumption~\ref{ass:laplace} builds on in \S\ref{sec:population}. In particular the
maximizer exists, and applying Lemma~\ref{lm:fixed-eta} at it delivers the achievability half
of the per-query optimum below. It remains to rule out every other temperature, including those near the consistency
boundary that the band does not reach; doing so shows that the single temperature
$\tau^\star(q)$ attains the per-query optimum to leading exponential order (asymptotic
sufficiency, not uniqueness or exact finite-price optimality).

\begin{prop}[Explicit per-query policy as the price vanishes]
\label{prop:single-temp}
Fix $q\in\Cad$ with $p(a^*\mid q)<1$. As $\lambda\to0_+$,
\begin{equation}
\sup_{\pi_q\in\Pi^\ad}L_q(\pi_q,\lambda)=1-e^{-\alpha^\ad(q)\,\zeta(1+o(1))},
\label{eq:single-value}
\end{equation}
realized to exponential precision by the single temperature $\tau^\star(q)$ of
\eqref{eq:etastar} and the rollout count
\begin{equation}
n_\lambda(q):=n_{\tau^\star(q)}(\lambda;q)=\frac{\zeta}{I^\ad(q)+\log M(q)}\,(1+o(1)).
\label{eq:nlambda}
\end{equation}
\end{prop}

\begin{rem}
On a perfect query, $p(a^*\mid q)=1$, where $I^\ad(q)=\infty$, $\alpha^\ad(q)=1$, and
\eqref{eq:nlambda} is undefined, the conclusion \eqref{eq:single-value} holds directly:
$V_\tau(n;q)\equiv1$, so the supremum equals $1-\lambda M(q)=1-e^{-\zeta(1+O(1/\zeta))}$,
realized at a single rollout, and we set $n_\lambda(q):=1$.
\end{rem}

\begin{proof}[\pftitle{Proof of Proposition~\ref{prop:single-temp}}]
By \eqref{eq:lagrangian-recap} and the decomposition
$V_\tau(n;q)-\lambda M(q)^n=1-h_\tau(n)$ of \eqref{eq:net-decomp}, the per-query supremum is
\begin{equation}
\sup_{\pi_q\in\Pi^\ad}L_q(\pi_q,\lambda)=1-\inf_{\tau\in[0,\tau_{\max}]}\min_{n\in\NN}h_\tau(n).
\label{eq:st-reduce}
\end{equation}
So to achieve \eqref{eq:single-value}, it suffices to show
$$\inf_{\tau\in [0,\tau_{\max}]}\min_{n\in \NN} h_\tau(n)=e^{-\alpha^\ad(q)\zeta(1+o(1))}.$$
By Lemma~\ref{lm:interior}, there exists a rate-maximizer $\tau^\star(q)\in\arg\max_{\tau: \delta^*_\tau(q)>0}I_\tau(q)$ that attains the best exponent $\alpha_{\tau^\star(q)}(q)=\alpha^{\ad}(q).$ Using Lemma~\ref{lm:fixed-eta}, we establish that
\[
\min_n h_{\tau^\star(q)}(n)=e^{-\alpha^\ad(q)\zeta(1+o(1))}
\]
with the minimizer count in \eqref{eq:nlambda}.
Therefore, we have shown one direction that
\[
\inf_{\tau\in [0,\tau_{\max}]}\min_{n\in \NN} h_\tau(n) \leq e^{-\alpha^{\ad}(q)\zeta(1+o(1))}.
\]
The rest of the proof is to show the reverse inequality.

The reverse inequality requires a bound uniform in $\tau$: the optimizer can change with $\lambda$, so pointwise convergence at each fixed temperature is insufficient. We first exclude inconsistent temperatures, then apply the margin-free error bound to all remaining temperatures.

\medskip
\textbf{\emph{Step 1 (inconsistent temperatures stay far from the ceiling).}} By the error floor at
inconsistent temperatures (Lemma~\ref{lm:inconsistent-floor}), there is a constant
$\kappa=\kappa(q)>0$, depending only on $(p_{\min},\tau_{\max})$, such that
$1-V_\tau(n;q)\ge\kappa$ for all $n\in\NN$ and all inconsistent $\tau$ (those with
$\delta^*_\tau(q)\le0$), which is \eqref{eq:st-incons}.

On one hand,
\eqref{eq:st-incons} and $h_\tau(n)=(1-V_\tau(n;q))+\lambda M(q)^n\ge 1-V_\tau(n;q)$ force every
inconsistent $\tau$ to keep
\begin{equation}
\min_n h_\tau(n)\ \ge\ \min_n\bigl(1-V_\tau(n;q)\bigr)\ \ge\ \kappa>0 .
\label{eq:st-incons-h}
\end{equation}
On the other hand, $q\in\Cad$ supplies the consistent rate-maximizer $\tau^\star(q)$, at which
Lemma~\ref{lm:fixed-eta} gives
\begin{equation}
\min_n h_{\tau^\star(q)}(n)\ =\ e^{-\alpha^\ad(q)\zeta(1+o(1))}\ \xrightarrow{\ \lambda\to0_+\ }\ 0 ,
\label{eq:st-cons-h}
\end{equation}
equivalently $\sup_n[V_{\tau^\star(q)}(n;q)-\lambda M(q)^n]=1-e^{-\alpha^\ad(q)\zeta(1+o(1))}\to1$.
Hence for all $\zeta$ large enough that $e^{-\alpha^\ad(q)\zeta(1+o(1))}<\kappa$, the infimum is
unaffected by discarding inconsistent temperatures:
\begin{equation}
\inf_{\tau\in[0,\tau_{\max}]}\min_n h_\tau(n)=\inf_{\tau:\,\delta^*_\tau(q)>0}\min_n h_\tau(n).
\label{eq:st-restrict}
\end{equation}

\medskip
\textbf{\emph{Step 2 (a reward-gap floor, uniform over all consistent temperatures).}} From here on we work
only with the consistent temperatures $\{\tau:\delta^*_\tau(q)>0\}$ left by Step~1. On this set the
vote rate $I_\tau(q)$ is positive but may be arbitrarily small near the consistency boundary, so
any estimate whose constants degrade with the margin is useless there. This is exactly what the
margin-free floor of Corollary~\ref{cor:margin-free-floor} was built for: with
$\theta_+=-\log p_{\min}$ and constants $c_2<\infty$, $n_3\in\NN$ depending only on
$(p_{\min},\tau_{\max})$,
\[
1-V_\tau(n;q)\ \ge\ e^{-nI_\tau(q)-\theta_+\sqrt n-c_2}
\]
for every consistent $\tau$ and every $n\ge n_3$, which is \eqref{eq:uniform-floor}.

\medskip
\textbf{\emph{Step 3 (bound every achievable exponent).}} It remains to bound, uniformly over the
consistent temperatures left by Step~1, how small $h_\tau(n)$ can be. We measure each value on the
log inverse price scale: for a consistent $\tau$ and a count $n$, let
\begin{equation}
s\ :=\ -\frac1\zeta\log h_\tau(n)
\label{eq:st-level}
\end{equation}
be the exponential rate $h_\tau(n)=e^{-s\zeta}$ it attains, so that bounding $\min_n h_\tau(n)$
from below is the same as bounding this rate $s$ from above. Every attained level obeys $s<1$, since
$h_\tau(n)\ge\lambda M(q)^n>\lambda=e^{-\zeta}$ (as $M(q)>1$); we may also take $s\ge0$,
since a negative level makes the bound \eqref{eq:st-share-bound} below trivial.

If $n<n_3$, the unanimity floor \eqref{eq:st-unanimity} gives $h_\tau(n)\ge p_{\min}^{n_3}$, so
$s=O(\zeta^{-1})$. If $n\ge n_3$, then $h_\tau(n)=e^{-s\zeta}$ forces each of its two nonnegative
terms below $e^{-s\zeta}$. The cost term gives
\begin{equation}
\lambda M(q)^n=e^{-\zeta+n\log M(q)}\le e^{-s\zeta}
\ \Longrightarrow\
n\log M(q)\le(1-s)\zeta,
\quad\text{hence}\quad \sqrt n\le\sqrt{\zeta/\log M(q)} ,
\label{eq:st-cost}
\end{equation}
while the reward term, bounded below by the margin-free floor \eqref{eq:uniform-floor}, gives
\begin{equation}
e^{-nI_\tau(q)-\theta_+\sqrt n-c_2}\le 1-V_\tau(n;q)\le e^{-s\zeta}
\ \Longrightarrow\
nI_\tau(q)\ge s\zeta-\theta_+\sqrt n-c_2\ \ge\ s\zeta-C'\sqrt\zeta ,
\label{eq:st-reward}
\end{equation}
where $C':=\theta_+/\sqrt{\log M(q)}+c_2$ for $\zeta\ge1$, the bound on $\sqrt n$ from
\eqref{eq:st-cost} absorbing the $\theta_+\sqrt n$ term. Dividing the reward bound
\eqref{eq:st-reward} by the cost bound \eqref{eq:st-cost} cancels the unknown count $n$ (the bound
is trivial if $s\zeta\le C'\sqrt\zeta$),
\[
\frac{I_\tau(q)}{\log M(q)}\ =\ \frac{nI_\tau(q)}{n\log M(q)}
\ \ge\ \frac{s\zeta-C'\sqrt\zeta}{(1-s)\zeta}
\ =\ \frac{s-C'\zeta^{-1/2}}{1-s} ,
\]
and cross-multiplying (both sides positive) then solving for $s$ yields
\begin{equation}
s\ \le\ \frac{I_\tau(q)+C'\zeta^{-1/2}\log M(q)}{I_\tau(q)+\log M(q)}
\ \le\ \alpha_\tau(q)+C'\zeta^{-1/2} ,
\label{eq:st-share-bound}
\end{equation}
with $C'$ independent of $\tau$ and $n$.

The exponent increases with the rate, and $I^\ad(q)=\max_{\tau:\,\delta^*_\tau(q)>0}I_\tau(q)$ is the
largest rate, so $\alpha_\tau(q)\le\alpha^\ad(q)$ for every consistent $\tau$; together with the
small-$n$ case this gives $s\le\alpha^\ad(q)+C'\zeta^{-1/2}$ in both cases, uniformly in
consistent $\tau$. Equivalently $\min_n h_\tau(n)\ge e^{-\alpha^\ad(q)\zeta(1+o(1))}$ for every
consistent $\tau$, so with \eqref{eq:st-restrict},
\[
\inf_{\tau\in[0,\tau_{\max}]}\min_n h_\tau(n)\ \ge\ e^{-\alpha^\ad(q)\zeta(1+o(1))} .
\]
Together with the achievability shown at the start, this proves
$\inf_\tau\min_n h_\tau(n)=e^{-\alpha^\ad(q)\zeta(1+o(1))}$, hence \eqref{eq:single-value} via
\eqref{eq:st-reduce}, realized by the temperature $\tau^\star(q)$ and the count \eqref{eq:nlambda}.
\end{proof}

\subsubsection{Aggregating over the population}
\label{sec:population}

For a measurable query set $E$, write $\EE_{q\in E}[f(q)]:=\EE_q[\mathbf1\{q\in E\}f(q)]$; this is an unnormalized restricted expectation. Essential infima over $E$ are taken with respect to the restricted query distribution. The previous two subsections give each query's optimal value; the outer layers of
\eqref{eq:roadmap-duality} remain, the population average $\EE_q$ and the price-to-budget trade.
The single tool is the Laplace principle, that an exponential average is dominated by the extreme
value of its exponent; we state it (Lemma~\ref{lm:laplace}), record the regularity it needs
(Assumption~\ref{ass:laplace}), and then eliminate $\lambda$ through a primal--dual sandwich
(Theorem~\ref{thm:pop-pareto-ad-formal}).

\begin{lm}[Laplace principle]
\label{lm:laplace}
Let $\nu$ be a probability measure and $X$ a bounded measurable function with essential supremum
$\bar X$ and essential infimum $\underline X$. As $A\to\infty$,
\[
\tfrac1A\log\!\int e^{AX}\,d\nu\ \to\ \bar X,
\qquad
\tfrac1A\log\!\int e^{-AX}\,d\nu\ \to\ -\underline X .
\]
\end{lm}

\begin{proof}[\pftitle{Proof of Lemma~\ref{lm:laplace}}]
Since $X\le\bar X$ a.s., $\int e^{AX}d\nu\le e^{A\bar X}$, the upper bound. For the lower bound,
$E_\epsilon:=\{X>\bar X-\epsilon\}$ has $\nu(E_\epsilon)>0$ by definition of $\bar X$, so
$\int e^{AX}d\nu\ge\nu(E_\epsilon)e^{A(\bar X-\epsilon)}$ and
$\tfrac1A\log\int e^{AX}d\nu\ge\bar X-\epsilon+\tfrac1A\log\nu(E_\epsilon)$; send $A\to\infty$,
then $\epsilon\downarrow0$. The second claim is the first applied to $-X$.
\end{proof}

Proposition~\ref{prop:single-temp} describes what happens for each query as the price
$\lambda=e^{-\zeta}$ tends to zero. To obtain a population frontier, we need these estimates
to remain valid after averaging over queries. The conditions below explain when this step is
justified. We use the same temperature $\tau^\star(q)$ and integer count $n_\lambda(q)$ as in
Proposition~\ref{prop:single-temp}; no new policy is introduced here.

All query-dependent policy choices are measurable, following
the convention in Appendix~\ref{app:prep}. Recall that
$\alpha^\ad(q)=I^\ad(q)/(I^\ad(q)+\log M(q))$, with $\alpha^\ad(q)=1$ on perfect queries, and
write
\begin{equation}
\alpha^\ad_{\min}:=\essinf_{q\in\Cad}\alpha^\ad(q).
\label{eq:alpha-min}
\end{equation}

\begin{assume}[Laplace regularity]
\label{ass:laplace}
\begin{itemize}[leftmargin=2.4em]
\item[\rm(L1)] \emph{Bounded per-rollout cost.} There exist $1<m_-\le m_+<\infty$ such that
$m_-\le M(q)\le m_+$ for $\cQ$-a.e.\ $q$.
\item[\rm(L2)] \emph{Positive minimum error-decay rate.}
$\essinf_{q\in\Cad}I^\ad(q)>0$.
\item[\rm(L3)] \emph{Finite-cost attainment on unsolvable queries.} For $\cQ$-a.e.\
$q\notin\Cad$, a pair $(\hat\tau_q,\hat n_q)$ with finite count attains
$\sup_{\tau,n}V_\tau(n;q)$, and
\[
K^-:=\EE_q\!\left[M(q)^{\hat n_q}\mathbf1\{q\notin\Cad\}\right]<\infty.
\]
\item[\rm(L4)] \emph{Uniform per-query asymptotics.} There is a deterministic
$\epsilon_\zeta\to0$, independent of $q$, such that for all sufficiently large $\zeta$,
with $\lambda=e^{-\zeta}$ and for $\cQ$-a.e.\ $q\in\Cad$:
\begin{itemize}[leftmargin=1.8em]
\item[\rm(a)] The optimal priced value satisfies
\[
\sup_{\pi_q\in\Pi^\ad}L_q(\pi_q,\lambda)
=1-e^{-\alpha^\ad(q)\zeta(1+u_q(\zeta))},
\qquad |u_q(\zeta)|\le\epsilon_\zeta.
\]
\item[\rm(b)] For a non-perfect query, the temperature $\tau^\star(q)$ and count
$n_\lambda(q)$ of Proposition~\ref{prop:single-temp} satisfy the separate error and cost bounds
\[
\begin{split}
\left|\frac{1}{\zeta}\log\bigl(1-V_{\tau^\star(q)}(n_\lambda(q);q)\bigr)
+\alpha^\ad(q)\right|&\le\epsilon_\zeta,\\
\left|\frac{n_\lambda(q)\log M(q)}{\zeta}-(1-\alpha^\ad(q))\right|
&\le\epsilon_\zeta.
\end{split}
\]
\end{itemize}
\end{itemize}
\end{assume}

Next, we explain each condition in order. First, (L1) bounds the cost MGF uniformly over queries. A natural way to satisfy it is to
cap the number of tokens in each rollout: if $1\le\ell_1\le\ell_{\max}$ for a common token cap
$\ell_{\max}$, then $e^\gamma\le M(q)\le e^{\gamma\ell_{\max}}$ for every query. The lower bound
simply says that every rollout consumes tokens. Condition (L2) says that even the slowest
solvable query has a positive error-decay rate. This is automatic for a finite query population:
each non-perfect query in $\Cad$ has $I^\ad(q)>0$, and the minimum of finitely many positive
rates is positive. For an infinite population, positive rates can approach zero, so a uniform
lower bound must be required separately.

For (L3), consider a query outside $\Cad$, which cannot reach accuracy one by increasing its
rollout count. This condition asks that its best attainable accuracy instead be reached at some finite count
$\hat n_q$. These queries can then be assigned their best actions at a fixed aggregate cost;
only the solvable queries determine how quickly the population approaches its ceiling as the
budget grows.

The finite-count requirement holds, for example, if $\delta^*_\tau(q)<0$ for \emph{every}
$\tau\in[0,\tau_{\max}]$. At every temperature, an incorrect answer then has a larger expected
voting weight than the correct answer. Since the margin is continuous on this compact
interval, it is bounded away from zero on the negative side. The bounded lead increments
therefore give $\sup_\tau V_\tau(n;q)\to0$ as $n\to\infty$ (a variance bound on the sample
mean suffices, uniformly in $\tau$). If the correct answer has positive sampling probability,
one rollout already has positive accuracy, so the maximum must occur among finitely many
counts. Continuity in $\tau$, from Lemma~\ref{lm:attain}, then gives a maximizing temperature
at one of those counts. If the correct answer is never sampled, the ceiling is zero and is
already attained at one rollout. Thus strict negativity at all temperatures is a sufficient
condition for finite-count attainment; merely having $\delta^*_\tau(q)\le0$ is not the same
condition. For a finite query population, the aggregate cost of these finite-count actions
is automatically finite. For an infinite population, (L3) also requires this cost to be
integrable.

Finally, (L4) asks that the approximation errors in the preceding per-query asymptotic
formulas vanish uniformly over queries, so that we can use
these formulas inside the population averages. Without uniform control, queries whose
approximations converge increasingly slowly could change the aggregate rate.

Part (a) controls the optimal priced value. Its deficit from one includes both the voting
error and the priced cost: for a fixed action $(\tau,n)$,
\[
1-\bigl[V_\tau(n;q)-\lambda M(q)^n\bigr]
=\bigl[1-V_\tau(n;q)\bigr]+\lambda M(q)^n.
\]
This value estimate yields the dual bound on population accuracy. To construct a policy that
meets a given budget, we also need its actual error and its cost separately. This is the role
of part (b): under the policy of Proposition~\ref{prop:single-temp}, the error decays with
exponent $\alpha^\ad(q)$, while the MGF cost grows with exponent $1-\alpha^\ad(q)$, both on
the scale $\zeta=\log(1/\lambda)$. The cost estimate tells us how small the price can be while
meeting the budget; the error estimate then tells us the accuracy achieved at that price.
The two exponents follow from the count balance
$n_\lambda(q)=\zeta/(I^\ad(q)+\log M(q))(1+o(1))$ and the error rate
$1-V_{\tau^\star(q)}(n;q)=e^{-nI^\ad(q)(1+o(1))}$.

For a finite query population, both parts of (L4) follow from the per-query results: take the
largest approximation error over the finitely many queries. Each error tends to zero, so
their maximum does too. Thus (L4)(b) does not add a new per-query asymptotic claim; it requires
uniformity of the error and cost estimates already derived. Perfect queries need only one
rollout, have zero voting error, and contribute bounded cost under (L1). Their priced value
is exactly $1-\lambda M(q)$, so they satisfy part (a) directly and are excluded from the
log-error expression in part (b).

Together, (L1) and (L2) ensure $\alpha^\ad_{\min}>0$. The additional condition
$\alpha^\ad_{\min}<1$ in the theorem below ensures that non-perfect solvable queries remain;
their error decay determines the frontier rate.

We can now state and prove the MGF-scale form of the asymptotic frontier.

\begin{thm}[Asymptotic adaptive Pareto frontier, MGF scale]
\label{thm:pop-pareto-ad-formal}
Assume $\PP_q[\Cad]>0$, Assumption~\ref{ass:laplace}, and $\alpha^\ad_{\min}<1$. Then, as
$B\to\infty$,
\begin{equation}
R^{\infty,\ad}-\overline R^\ad(B)\ =\ B^{-\,\alpha^\ad_{\min}/(1-\alpha^\ad_{\min})\,+\,o(1)} .
\label{eq:pop-pareto-ad-formal}
\end{equation}
\end{thm}

\begin{rem}
Using $\overline R^\ad(e^{\gamma b})=R^\ad(b)$ gives
$R^{\infty,\ad}-R^\ad(b)=e^{-r^\ad b(1+o(1))}$ with
$r^\ad:=\gamma\,\alpha^\ad_{\min}/(1-\alpha^\ad_{\min})$. This is the worst-case exchange rate:
with risk-adjusted rollout length $\ell_\gamma(q):=\gamma^{-1}\log M(q)$,
\[
\gamma\,\frac{\alpha^\ad(q)}{1-\alpha^\ad(q)}=\gamma\,\frac{I^\ad(q)}{\log M(q)}=\frac{I^\ad(q)}{\ell_\gamma(q)},
\]
and since $x\mapsto x/(1-x)$ is increasing, taking essential infima over $q\in\Cad$ gives
$r^\ad=\essinf_{q\in\Cad}I^\ad(q)/\ell_\gamma(q)$. The endpoint $\alpha^\ad_{\min}=1$ is
degenerate, forcing $\cQ$-a.e.\ query in $\Cad$ to be perfect, where a single rollout already
attains the ceiling; the hypothesis $\alpha^\ad_{\min}<1$ excludes it.
\end{rem}

\begin{proof}[\pftitle{Proof of Theorem~\ref{thm:pop-pareto-ad} (main text)}]
Theorem~\ref{thm:pop-pareto-ad-formal} gives
$R^{\infty,\ad}-\overline R^\ad(B)=B^{-\alpha^\ad_{\min}/(1-\alpha^\ad_{\min})+o(1)}$ as $B\to\infty$.
Substituting the token-budget relation $B=e^{\gamma b}$ and the identification
$r^\ad=\gamma\,\alpha^\ad_{\min}/(1-\alpha^\ad_{\min})=\essinf_{q\in\Cad}I^\ad(q)/\ell_\gamma(q)$
of the preceding remark yields
$R^{\infty,\ad}-R^\ad(b)=e^{-r^\ad b(1+o(1))}$ as $b\to\infty$, which is
\eqref{eq:pop-pareto-ad}.
\end{proof}

\begin{proof}[\pftitle{Proof of Theorem~\ref{thm:pop-pareto-ad-formal}}]
Throughout, the reward gap and the cost are aggregated by the Laplace principle over the
\emph{non-perfect consistent queries} $\{q\in\Cad:p(a^*\mid q)<1\}$, on which the per-query
exponents are genuine; perfect queries ($p(a^*\mid q)=1$) and inconsistent queries ($q\notin\Cad$)
are carried separately and shown not to affect the rate.

\medskip
\textbf{\emph{The $\lambda$-policy and its per-query asymptotics.}} For $\lambda=e^{-\zeta}$, let the
$\lambda$-policy $\pi_\lambda$ commit the per-query pair
\begin{equation}
\pi_\lambda(q):=
\begin{cases}
(\tau^\star(q),\,n_\lambda(q)), & q\in\Cad,\ p(a^*\mid q)<1\quad\text{(Proposition~\ref{prop:single-temp})},\\[2pt]
(0,\,1), & q\in\Cad,\ p(a^*\mid q)=1,\\[2pt]
(\hat\tau_q,\,\hat n_q), & q\notin\Cad\quad\text{(clause (L3))}.
\end{cases}
\label{eq:lambda-policy}
\end{equation}
The first case uses the policy of Proposition~\ref{prop:single-temp}, and the third uses the finite-count action in (L3). In particular, $n_\lambda(q)$ is the integer count defined in that proposition, not a rounded version of its leading-order approximation. Multiplying
the balance count \eqref{eq:nlambda} by $I^\ad(q)$ and by $\log M(q)$ separates the two exponents,
\[
n_\lambda(q)\,I^\ad(q)=\alpha^\ad(q)\zeta(1+o(1)),
\qquad
n_\lambda(q)\log M(q)=(1-\alpha^\ad(q))\zeta(1+o(1)),
\]
so that, by the rate Lemma~\ref{lm:crude-rate} in the $q$-uniform form of (L4)(b), every
non-perfect consistent query obeys
\begin{equation}
1-V_{\tau^\star(q)}(n_\lambda(q);q)=e^{-\alpha^\ad(q)\zeta+\eta_q(\zeta)\zeta},
\qquad
M(q)^{n_\lambda(q)}=e^{(1-\alpha^\ad(q))\zeta+\eta_q'(\zeta)\zeta},
\label{eq:identities}
\end{equation}
with $|\eta_q(\zeta)|,|\eta_q'(\zeta)|\le\epsilon_\zeta\to0$ uniformly over
$\{q\in\Cad:p(a^*\mid q)<1\}$; a perfect query contributes zero reward gap and cost
$M(q)\le m_+=e^{o(\zeta)}$.

This uniformity is what licenses every Laplace step below. For any bounded exponent $X_q\in[0,1]$
and any error $|\eta_q(\zeta)|\le\epsilon_\zeta$, the sandwich
\[
e^{X_q\zeta-\epsilon_\zeta\zeta}\ \le\ e^{X_q\zeta+\eta_q(\zeta)\zeta}\ \le\ e^{X_q\zeta+\epsilon_\zeta\zeta}
\]
shifts $\tfrac1\zeta\log$ of any average by at most $\epsilon_\zeta\to0$, so
Lemma~\ref{lm:laplace} applies as if the exponents were exact; the additive form of the
error is all the argument uses.

\medskip
\textbf{\emph{Step 1 (cost and reward of the $\lambda$-policy).}} Split the cost over $\Cad$ and its
complement. The complement contributes at most the constant $K^-$ by (L3). On $\Cad$ the exponent
$1-\alpha^\ad(q)\in[0,1]$ is bounded, so Lemma~\ref{lm:laplace} applied to the conditional law
$\cQ(\cdot\mid\Cad)$ with $X=1-\alpha^\ad$ gives
\[
\frac1\zeta\log\EE_{q\in\Cad}\bigl[M(q)^{n_\lambda(q)}\bigr]
\ \longrightarrow\ \esssup_{q\in\Cad}\bigl(1-\alpha^\ad(q)\bigr)=1-\alpha^\ad_{\min}>0 ,
\]
the restriction and the conditioning differing only by the constant mass factor $\PP_q[\Cad]>0$,
immaterial on this scale. The $\Cad$ term grows exponentially while the complement adds a constant,
so the total cost is
\begin{equation}
C(\pi_\lambda)=e^{(1-\alpha^\ad_{\min})\zeta+o(\zeta)} .
\label{eq:cost-in-Lambda}
\end{equation}
On the reward side, $\pi_\lambda$ attains the ceiling exactly on $q\notin\Cad$ and on perfect
queries, so the shortfall is supported on the non-perfect consistent queries, where the summand is
$e^{-\alpha^\ad(q)\zeta+\eta_q(\zeta)\zeta}$ by \eqref{eq:identities}. Applying Lemma~\ref{lm:laplace} to $-X$
with $X=\alpha^\ad$, whose essential infimum over that set is $\alpha^\ad_{\min}$ by
\eqref{eq:alpha-min}, gives
\begin{equation}
R^{\infty,\ad}-R(\pi_\lambda)
=\EE_{q\in\Cad}\bigl[1-V_{\tau^\star(q)}(n_\lambda(q);q)\bigr]
=e^{-\alpha^\ad_{\min}\zeta(1+o(1))}.
\label{eq:gap-in-Lambda}
\end{equation}

\medskip
\textbf{\emph{Step 2 (primal direction: the gap is at most the power law).}} Fix $\epsilon\in(0,1)$ and run
the $\lambda$-policy at
\[
\zeta_B:=\frac{(1-\epsilon)\log B}{1-\alpha^\ad_{\min}} .
\]
By the cost \eqref{eq:cost-in-Lambda}, $C(\pi_\lambda)=B^{(1-\epsilon)(1+o(1))}\le B$ for all large
$B$, so $\pi_\lambda$ is feasible and $\overline R^\ad(B)\ge R(\pi_\lambda)$. The gap \eqref{eq:gap-in-Lambda}
at $\zeta_B$ is then
\[
R^{\infty,\ad}-\overline R^\ad(B)\ \le\ e^{-\alpha^\ad_{\min}\zeta_B(1+o(1))}
\ =\ B^{-(1-\epsilon)\,\alpha^\ad_{\min}/(1-\alpha^\ad_{\min})\,(1+o(1))}.
\]
Since $\epsilon\in(0,1)$ was arbitrary,
\begin{equation}
\limsup_{B\to\infty}\frac{\log(R^{\infty,\ad}-\overline R^\ad(B))}{\log B}\ \le\ -\frac{\alpha^\ad_{\min}}{1-\alpha^\ad_{\min}} .
\label{eq:primal-rate}
\end{equation}

\medskip
\textbf{\emph{Step 3 (dual direction: the gap is at least the power law).}} The matching lower bound comes
from weak duality, which we record directly. For any feasible $\pi$ (so $C(\pi)\le B$) and any
$\lambda\ge0$, the per-query Lagrangian $L_q$ of \eqref{eq:per-policy-lagrangian} averages to
$\EE_q[L_q(\pi_q,\lambda)]=R(\pi)-\lambda C(\pi)$, hence
\begin{equation}
R(\pi)\ =\ \EE_q[L_q(\pi_q,\lambda)]+\lambda C(\pi)
\ \le\ \EE_q\Bigl[\sup_{\pi_q\in\Pi^\ad}L_q(\pi_q,\lambda)\Bigr]+\lambda B ,
\label{eq:weak-duality}
\end{equation}
the last step using $\lambda\ge0$ and $C(\pi)\le B$. The right-hand side of \eqref{eq:weak-duality}
does not depend on $\pi$, so taking the supremum over all feasible $\pi$ on the left, and recalling
$\overline R^\ad(B)=\sup\{R(\pi):C(\pi)\le B\}$, gives for every $\lambda\ge0$ the dual bound
\begin{equation}
\overline R^\ad(B)\ \le\ \EE_q\Bigl[\sup_{\pi_q\in\Pi^\ad}L_q(\pi_q,\lambda)\Bigr]+\lambda B .
\label{eq:dual-bound}
\end{equation}
We identify the per-query optimum in \eqref{eq:dual-bound} at $\lambda=e^{-\zeta}$, region by region.
Writing $L_q(\pi_q,\lambda)=V_\tau(n;q)-\lambda M(q)^n$ for the pair $(\tau,n)$ that defines $\pi_q$, the
supremum is $\sup_{\pi_q\in\Pi^\ad}L_q(\pi_q,\lambda)=\sup_{n,\tau}\bigl(V_\tau(n;q)-\lambda M(q)^n\bigr)$.
On the non-perfect consistent set, clause (L4)(a) evaluates it to
$1-e^{-\alpha^\ad(q)\zeta(1+u_q(\zeta))}$ with $|u_q(\zeta)|\le\epsilon_\zeta$. On a perfect query a
single rollout already reaches the ceiling, so the supremum is attained at $n=1$ and equals
$1-\lambda M(q)$; using $\alpha^\ad(q)=1$ and $0<\log M(q)\le\log m_+$,
\[
1-\sup_{\pi_q\in\Pi^\ad}L_q(\pi_q,\lambda)=\lambda M(q)=e^{-\zeta(1-\log M(q)/\zeta)}
=e^{-\alpha^\ad(q)\zeta(1+o(1))},
\]
the same leading exponent as the non-perfect case at $\alpha^\ad(q)=1$. On $q\notin\Cad$ the priced cost
$\lambda M(q)^n\ge0$ makes $\sup_{\pi_q\in\Pi^\ad}L_q(\pi_q,\lambda)\le\sup_{n,\tau}V_\tau(n;q)$.

Because $R^{\infty,\ad}=\EE_q[\sup_{n,\tau}V_\tau(n;q)]$ and the leading term of \eqref{eq:dual-bound} are
the same $\cQ$-average over $q$, subtracting \eqref{eq:dual-bound} from $R^{\infty,\ad}$ combines them
into one expectation,
\begin{equation}
R^{\infty,\ad}-\overline R^\ad(B)\ \ge\
\EE_q\Bigl[\sup_{n,\tau}V_\tau(n;q)-\sup_{\pi_q\in\Pi^\ad}L_q(\pi_q,\lambda)\Bigr]-\lambda B ,
\label{eq:dual-diff}
\end{equation}
whose integrand the three evaluations above make nonnegative everywhere: on the non-perfect consistent
set $\sup_{n,\tau}V_\tau=1$, so it equals $e^{-\alpha^\ad(q)\zeta(1+u_q(\zeta))}$; on a perfect query it
equals $\lambda M(q)=e^{-\alpha^\ad(q)\zeta(1+o(1))}$; and on $q\notin\Cad$ it is nonnegative. Discarding
the nonnegative inconsistent part $q\notin\Cad$ preserves the inequality and leaves the average over
$\Cad$, on which the integrand is $e^{-\alpha^\ad(q)\zeta(1+o(1))}$ with relative error at most
$\max(\epsilon_\zeta,\log m_+/\zeta)\to0$ uniformly in $q$. Lemma~\ref{lm:laplace} then evaluates this
average exactly as it did the primal gap \eqref{eq:gap-in-Lambda} in Step~1: applied to $-X$ with
$X=\alpha^\ad$, whose essential infimum over $\Cad$ is $\alpha^\ad_{\min}$ by \eqref{eq:alpha-min}, it
gives
\begin{equation}
R^{\infty,\ad}-\overline R^\ad(B)
\ \ge\ \EE_{q\in\Cad}\bigl[e^{-\alpha^\ad(q)\zeta(1+o(1))}\bigr]-\lambda B
\ =\ e^{-\alpha^\ad_{\min}\zeta(1+o(1))}-e^{-\zeta}B .
\label{eq:dual-lb}
\end{equation}
Choose
\[
\zeta:=\frac{(1+\epsilon)\log B}{1-\alpha^\ad_{\min}} ,
\qquad\text{so that}\qquad
e^{-\zeta}B=B^{-(\alpha^\ad_{\min}+\epsilon)/(1-\alpha^\ad_{\min})} ,
\]
while the first term of \eqref{eq:dual-lb} is
$B^{-(1+\epsilon)\,\alpha^\ad_{\min}/(1-\alpha^\ad_{\min})\,(1+o(1))}$. Since $\alpha^\ad_{\min}<1$
gives $(1+\epsilon)\alpha^\ad_{\min}<\alpha^\ad_{\min}+\epsilon$, the first term dominates, so for
all large $B$
\[
R^{\infty,\ad}-\overline R^\ad(B)\ \ge\ \tfrac12\,B^{-(1+\epsilon)\,\alpha^\ad_{\min}/(1-\alpha^\ad_{\min})\,(1+o(1))}.
\]
Letting $\epsilon\downarrow0$,
\begin{equation}
\liminf_{B\to\infty}\frac{\log(R^{\infty,\ad}-\overline R^\ad(B))}{\log B}\ \ge\ -\frac{\alpha^\ad_{\min}}{1-\alpha^\ad_{\min}} .
\label{eq:dual-rate}
\end{equation}
The matching bounds \eqref{eq:primal-rate} and \eqref{eq:dual-rate} are
\eqref{eq:pop-pareto-ad-formal}.
\end{proof}

\paragraph{A budget-feasible asymptotically optimal policy.}
\label{app:budget-policy}
We justify the budget-indexed allocation \eqref{eq:budget-allocation-main} and the gap law \eqref{eq:policy-gap} of Proposition~\ref{prop:asymptotic-policy}, whose policy $\pi^\dagger_b$ is the $\lambda_b$-policy defined in \eqref{eq:lambda-policy}. Set $\kappa:=1-\alpha^\ad_{\min}>0$ and $t_b:=\gamma b/\kappa$. Equation~\eqref{eq:cost-in-Lambda} gives $\log C(\pi_{e^{-\zeta}})=\kappa\zeta+o(\zeta)$. Consequently, there is a deterministic sequence $\epsilon_b\to0$ such that the choice
\[
\zeta_b=(1-\epsilon_b)t_b,\qquad \lambda_b=e^{-\zeta_b}
\]
is feasible for every sufficiently large $b$. To see this without assuming cost monotonicity, let
\[
 d_b:=\sup_{\zeta\ge t_b/2}
 \left|\frac{\log C(\pi_{e^{-\zeta}})}{\kappa\zeta}-1\right|\longrightarrow0
\]
and take $\epsilon_b=2d_b+t_b^{-1/2}$ for large $b$. Then $\epsilon_b<1/2$, $\zeta_b\ge t_b/2$, and
\[
 \log C(\pi_{\lambda_b})
 \le\kappa\zeta_b(1+d_b)
 \le\kappa t_b=\gamma b.
\]
The subleading reduction in $\zeta_b$ ensures feasibility while preserving its leading order. Since $\gamma/\kappa=\gamma+r^\ad$, substituting $\zeta_b=(\gamma+r^\ad)b(1+o(1))$ into \eqref{eq:nlambda} gives \eqref{eq:budget-allocation-main}. With the perfect and residual queries handled as in \eqref{eq:lambda-policy}, equation~\eqref{eq:gap-in-Lambda} yields
\[
 R^{\infty,\ad}-R(\pi_{\lambda_b})
 =e^{-\alpha^\ad_{\min}\zeta_b(1+o(1))}
 =e^{-r^\ad b(1+o(1))}.
\]
Thus this family of feasible policies attains the same leading exponential rate as the optimal frontier. Here $n_{\lambda_b}(q)$ is the integer minimizer at the selected rate-maximizing temperature, as defined in Lemma~\ref{lm:fixed-eta}. Thus no separate rounding rule is needed. The leading count formula alone does not certify finite-budget feasibility; the price choice above specifies the required subleading adjustment.

\end{document}